\documentclass[11pt]{article}
\usepackage[T1]{fontenc}
\usepackage{lmodern,amsmath,amssymb,amsthm,mathtools,booktabs,microtype}
\usepackage{mathrsfs,xcolor,tikz}
\usepackage[margin=1in]{geometry}
\usepackage[colorlinks=true,linkcolor=blue!55!black,citecolor=blue!55!black,urlcolor=blue!55!black]{hyperref}
\newtheorem{theorem}{Theorem}[section]
\newtheorem*{parameterbound}{Lemma (dependence of the mixing bound)}
\newtheorem{lemma}[theorem]{Lemma}
\newtheorem{corollary}[theorem]{Corollary}
\newtheorem{proposition}[theorem]{Proposition}
\theoremstyle{definition}
\newtheorem{definition}[theorem]{Definition}
\newtheorem*{pairingdefinition}{Definition}
\theoremstyle{plain}
\newcommand{\F}{\mathbb{F}}
\newcommand{\CP}{\mathbb{CP}}
\newcommand{\Sym}{\operatorname{Sym}}
\newcommand{\fP}{\mathfrak{P}}
\newcommand{\cupone}{\cup_1}
\newcommand{\Rb}{\overline{R}}
\newcommand{\Xb}{\overline{X}}
\newcommand{\Zb}{\overline{Z}}

\newcommand{\ket}[1]{\lvert#1\rangle}
\newcommand{\bra}[1]{\langle#1\rvert}
\newcommand{\sC}{\mathsf{C}}
\newcommand{\St}{\operatorname{St}}
\newcommand{\cF}{\mathcal{F}}

\newcommand{\cW}{\mathcal{W}}
\newcommand{\GR}{\mathrm{GR}}

\newcommand{\CCZ}{\mathrm{CCZ}}

\newcommand{\Z}{\mathbb Z}
\newcommand{\supp}{\operatorname{supp}}

\newcommand{\im}{\operatorname{im}}

\newcommand{\CS}{\mathrm{CS}}

\newcommand{\Tr}{\operatorname{Tr}}
\newcommand{\W}{\mathrm W}
\newcommand{\SL}{\mathrm{SL}}
\newcommand{\J}{\mathcal J}
\newcommand{\B}{\mathcal B}

\title{\fontsize{16}{20}\selectfont Addressable transversal gates from the diagonal Clifford hierarchy\\[3pt]on asymptotically good projective quantum LDPC codes}
\author{%
  Po-Shen Hsin\textsuperscript{1} and Guanyu Zhu\textsuperscript{2}\thanks{The authors are listed in alphabetical order.}\\[6pt]
  \small\textsuperscript{1}Department of Mathematics, King's College London, Strand, London WC2R 2LS, UK\\
  \small\textsuperscript{2}IBM Research, T.J. Watson Research Center, Yorktown Heights, NY 10598 USA}
\hypersetup{pdftitle={Addressable transversal gates from the diagonal Clifford hierarchy on asymptotically good projective quantum LDPC codes},pdfauthor={Po-Shen Hsin and Guanyu Zhu}}
\date{}
\begin{document}
\maketitle
\begin{abstract}
\normalsize
Generalizing the higher Pontryagin power and self-intersection mechanism on complex projective space in Ref.~\cite{hkz}, we construct asymptotically good projective quantum low-density parity-check (qLDPC) codes on six-dimensional arithmetic cubical complexes with a linear number of individually addressable transversal \(T\), \(\CS\), and \(\CCZ\) gates on a single code block. The protected logical qubits are arranged in triples. Within each triple, we can apply \(T\) to any qubit, \(\CS\) to any pair, and \(\CCZ\) to the entire triple. 

More generally, for every fixed level \(h\geq3\) of the Clifford hierarchy, we construct asymptotically good qLDPC codes on \(2h\)-dimensional arithmetic complexes admitting linearly many addressable logical phase rotations \(R_h\) through angle \(2\pi/2^h\) and multi-controlled phase rotations \(C^m R_r\) for all \(m,r\geq1\) satisfying \(m+r=h\). Arbitrary combinations of these gates can be implemented within designated groups of \(h\) logical qubits. These codes are also quantum locally testable with constant soundness.

While the higher Pontryagin power in Ref.~\cite{hkz} realizes \(R_h\) via a constant-depth circuit on \(\CP^{2^{h-1}}\), of real dimension \(2^h\), we introduce a \emph{twisted Pontryagin power} that circumvents this exponential growth by pairing two degree-\(h\) cocycles, each defined modulo \(2^h\). The resulting operation acts on a single dynamical two-form gauge field and detects the self-intersection of one logical class in space dimension \(2h\). This linear scaling matches that of the Bravyi--K\"onig bound for topological stabilizer codes. The physical rotation step is \(2\pi/2^h\), avoiding doubly exponentially small rotation angles. Allowing constant-depth circuits at fixed \(h\), we further obtain stabilizer generators of weight at most six independently of \(h\). This opens up the possibility of implementing \emph{algorithmically efficient logical gates}, including native fine controlled rotations that can simplify the compilation of quantum Fourier transforms and phase estimation.
\end{abstract}
\clearpage
{\renewcommand{\baselinestretch}{0.97}\small\tableofcontents}
\clearpage

% =============================================================================

\section{Introduction}\label{sec:intro}
% =============================================================================

A quantum memory that encodes many logical qubits in a single code block raises a basic question for fault-tolerant quantum computation. Can we implement individually addressable logical gates by transversal physical operations? In particular, can we apply a non-Clifford gate to a single logical qubit or an entangling gate to a designated pair while leaving the remaining logical data qubits unaffected? With the encoding fixed, can we simultaneously implement different logical gates on different subsets of logical qubits within the same block?

The algorithm also dictates which gates we need. The inverse quantum Fourier transform in quantum phase estimation uses controlled phase rotations through successively smaller angles~\cite{qftcompile}. Quantum simulation can likewise require fine angular resolution~\cite{leethc,ivanovchem}. Can we design codes with \emph{algorithmically efficient logical gates} that implement these fine rotations and their controlled versions directly, avoiding the cost of synthesizing each one from Clifford and \(T\) gates?

These questions are particularly relevant for quantum low-density parity-check (qLDPC) codes. Hypergraph products give codes of constant rate and distance of order \(\sqrt N\)~\cite{tz}. Balanced and lifted products, followed by the construction of asymptotically good qLDPC codes, established that a block of \(N\) physical qubits can encode \(\Theta(N)\) logical qubits at distance \(\Theta(N)\) with checks of bounded weight and bounded participation~\cite{be,pk,lz,dhlv}. Such codes make it possible to protect many qubits with constant space overhead~\cite{gottesman}. Using that capacity for computation requires a way to choose which logical qubits participate in a gate. A layer that always acts on the same set of qubits can have a large gate count even when it provides only one choice.

Transversal gates are especially attractive because an error on one physical qubit cannot spread to another qubit of the same block during the gate. The Eastin--Knill theorem rules out a universal transversal gate set on a code that detects arbitrary single-site errors~\cite{ek}. A natural objective is therefore to identify useful sets of transversal non-Clifford gates. In many architectures, preparing magic states for these gates accounts for much of the overhead~\cite{bkdist,bh}. The diagonal gates of the Clifford hierarchy~\cite{gc,cgk} provide a concrete setting for this problem. The third level includes \(T\), controlled-\(S\) (\(\CS\)) and controlled-controlled-\(Z\) (\(\CCZ\)). In units of \(\pi/4\), they are
\[
 \underbrace{x}_{T_x},\qquad
 \underbrace{2xy}_{\CS_{x,y}},\qquad
 \underbrace{4xyz}_{\CCZ_{x,y,z}},\qquad x,y,z\in\{0,1\}.
\]
All three gates commute, including when their supports overlap. The difficulty is to realize their coefficients independently using physical operations that preserve the same quantum code.

In this work we construct asymptotically good binary qLDPC codes with individually addressable \(T\), \(\CS\) and \(\CCZ\) gates on a linear number of disjoint logical triples. Within each triple, we can apply \(T\) to any qubit, \(\CS\) to any pair and \(\CCZ\) to the entire triple. More generally, for each fixed level \(h\ge3\), we obtain a linear number of disjoint groups of \(h\) logical qubits. Within each group we can independently select a fine phase rotation \(R_h\) through \(2\pi/2^h\) on any qubit, a controlled rotation \(CR_{h-1}\) on any pair, and a multi-controlled rotation \(C^mR_{h-m}\) on any subset of \(m+1\) qubits for \(2\le m<h\). A single layer of physical single-qubit rotations implements all selected gates, even when their supports overlap. The gates act on a protected data register, and the action on the auxiliary register is independent of the data.

\subsection{From intersection to a logical rotation}\label{sec:intro-geometry}

One way to understand a transversal gate is to ask which intersection number it measures. In topological stabilizer codes, the spatial dimension constrains the level of a gate implemented by a geometrically local circuit of bounded depth~\cite{bk}. Color codes exhibit a close relation between dimension and transversal phase rotations~\cite{bombin,kubica,yoshida}. The cohomological description relates the logical \(\CCZ\) phase to the triple cup product
\[
 (-1)^{\int_X\hat a^{(1)}\cup\hat a^{(2)}\cup\hat a^{(3)}} .
\]
Here \(\hat a^{(j)}\) are diagonal operators whose eigenvalues are cocycles, and the degrees add to the dimension of \(X\). For three selected logical classes, the exponent counts the common intersections of their dual membranes modulo two. An odd intersection contributes a logical \(\CCZ\) on these three labels. On a manifold this description makes the dependence of the logical gate on topology particularly transparent~\cite{zsc,zhutop}. Cup products and their extensions also define gates on much more general CSS complexes~\cite{cups,lin,cups2}.

How can an intersection give the phase \(e^{\pi i/4}\) of a single logical \(T\)? Two ingredients enter. We need to evaluate the operation on repeated copies of the \emph{same} class, and we need to retain the value of the operation modulo eight. Higher Pontryagin powers supply precisely such a refinement~\cite{hkz}. In general, a local cohomology operation \(\Omega\) with values modulo \(M\) defines a diagonal unitary by pairing it with an integration cycle \(\eta\),
\begin{equation}\label{eq:master-gate}
 U_{\Omega,\eta}=\exp\!\left(\frac{2\pi i}{M}
       \left\langle\Omega(\hat a),\eta\right\rangle\right)
 =\exp\!\left(\frac{2\pi i}{M}\int_\eta\Omega(\hat a)\right).
\end{equation}
The brackets \(\langle c,\eta\rangle\) denote the \emph{cycle--cocycle pairing},
which evaluates a \(k\)-cocycle \(c\) on a \(k\)-cycle \(\eta\).
For scalar coefficients, writing \(\eta=\sum_\sigma\eta_\sigma\,\sigma\)
in the oriented cellular basis gives
\[
 \langle c,\eta\rangle=\int_\eta c
 =\sum_{\sigma\in X(k)}c(\sigma)\,\eta_\sigma
 =\mathbf c^{\mathsf T}\boldsymbol\eta\pmod M .
\]
This is the standard coordinate inner product (dot product) reduced modulo \(M\).
When \(\eta\) is the fundamental cycle of \(X\), we write \(\int_X c\). The operation determines the phase precision and the type of intersection. The cycle determines which logical coefficients are detected.

In Ref.~\cite{hkz} we obtained a logical \(R_h\) on a single copy of the two-form code on \(\CP^{2^{h-1}}\). The geometric input is the unit self-intersection
\[
 \int_{\CP^{2^{h-1}}}\omega^{\,2^{h-1}}=1
\]
of the integral hyperplane class \(\omega\). The higher Pontryagin power turns this intersection number into a phase of order \(2^h\). In the language of our classification of transversal gates~\cite{companion}, projective space is the topological primitive for the higher Pontryagin power. Its description as a symmetric product led to symmetric product codes and their balanced variants.

Our construction realizes the same \(R_h\) with a different topological
primitive, the \emph{twisted \(2h\)-torus} (Sec.~\ref{sec:torus-power},
Table~\ref{tab:gate-primitives}). The twist lies in the coefficients of
the two-form gauge field. Transport around a circle permutes the internal
labels of the field. At \(h=3\), write \(T^6=T^2\times T^2\times T^2\).
Fixing one factor at a time gives three four-dimensional subtori that meet
at a single point. Their duals are distinct ordinary cohomology classes,
yet all three are projections of a single twisted logical class
(Fig.~\ref{fig:torus-power}). The twisted cocycle condition forces these projections to read the
same logical bit. On both the torus and the arithmetic complex, cup
products detect self-intersection independently of the logical phase
(Propositions~\ref{pr:torus-code} and~\ref{pr:arithmetic-code}).
We obtain the phase on the arithmetic complex by adapting the universal
cocycle of the torus construction to the coefficient sheaf.

To compare the two realizations of \(R_h\), let \(F\) be a logical phase exponent with \(F(0)=0\), valued in \(\Z/2^h\), and let \(\Delta_v F(x)=F(x+v)-F(x)\). For a binary class \(v\), translation by \(v\) squares to the identity. Hence
\[
       \Delta_v^h F(0)=(-2)^{h-1}F(v)\pmod{2^h}.
\]
An odd value of \(F(v)\) detects a nonzero diagonal entry of the \(h\)-linear intersection form when \(F\) has additive degree at most \(h\). We call qLDPC codes admitting such a self-intersection \emph{projective qLDPC codes} (Sec.~\ref{sec:projective-criterion}). The symmetric product codes of Ref.~\cite{companion} realize the intersection geometrically. We call the family constructed here \emph{arithmetic projective qLDPC codes} because it realizes the intersection on arithmetic covers by means of twisted coefficients.

\begin{figure}[!t]
\centering
\scalebox{0.91}{%
\begin{tikzpicture}[x=1cm,y=1cm,font=\small,>=stealth,
    membrane/.style={line width=1.4pt,line cap=round},
    push/.style={line width=1.15pt,dash pattern=on 3pt off 2pt,line cap=round},
    lab/.style={inner sep=1.6pt},
    head/.style={font=\small\bfseries,inner sep=1pt},
    sub/.style={font=\footnotesize,inner sep=1pt},
    arg/.style={circle,draw=memBlue,fill=memBlue!6,text=memBlue!80!black,
                line width=.75pt,inner sep=0pt,minimum size=.51cm}]
\definecolor{memBlue}{HTML}{215BCC}
\definecolor{memOrange}{HTML}{C74A0A}
\definecolor{memGreen}{HTML}{0C8444}
\begin{scope}
  \node[head] at (0,2.05) {(a) Triple mutual intersection};
  \draw[membrane,memBlue] (192:1.50)--(12:1.50)
    node[lab,right] {\(\Sigma_x\)};
  \draw[membrane,memOrange] (256:1.27)--(76:1.27)
    node[lab,above] {\(\Sigma_y\)};
  \draw[membrane,memGreen] (319:1.51)--(139:1.51)
    node[lab,above left] {\(\Sigma_z\)};
  \fill (0,0) circle (2.4pt);
  \node[sub] at (0,-1.70) {Three distinct logical classes};
  \node at (0,-2.30) {\(\ket{xyz}\ \xmapsto{\ \CCZ\ }\ (-1)^{xyz}\ket{xyz}\)};
\end{scope}
\begin{scope}[xshift=5.50cm]
  \node[head] at (0,2.05) {(b) Fourfold self-intersection};
  \draw[membrane,memBlue] (200:1.55)--(20:1.55)
     node[lab,right] {\(h_1\)};
  \draw[push,memBlue] (246:1.35)--(66:1.35)
     node[lab,above] {\(h_2\)};
  \draw[push,memBlue] (294:1.35)--(114:1.35)
     node[lab,above] {\(h_3\)};
  \draw[push,memBlue] (340:1.55)--(160:1.55)
     node[lab,left] {\(h_4\)};
  \fill (0,0) circle (2.4pt);
  \node[sub] at (0,-1.70) {\(\CP^4\), real dimension \(8\)};
  \node at (0,-2.30) {\(\ket{x}\ \xmapsto{\ T\ }\ e^{\pi\mathrm i x/4}\ket{x}\)};
\end{scope}
\begin{scope}[xshift=11cm]
  \node[head] at (0,2.05) {(c) Twisted self-intersection};
  \node[circle,draw=black!75,line width=.8pt,inner sep=0pt,minimum size=.98cm]
       (form) at (0,0) {\(\mathcal I_F\)};
  \node[arg] (vtop) at (0,1.31) {\(v\)};
  \node[arg] (vleft) at (-1.36,-.89) {\(v\)};
  \node[arg] (vright) at (1.36,-.89) {\(v\)};
  \foreach \p in {vtop,vleft,vright}
    \draw[->,memBlue,line width=1.25pt,shorten >=1.5pt,shorten <=1.5pt]
       (\p)--(form);
  \node[sub] at (0,-1.70) {Arithmetic complex, dimension \(6\)};
  \node at (0,-2.30) {\(\ket{x}\ \xmapsto{\ T\ }\ e^{\pi\mathrm i x/4}\ket{x}\)};
\end{scope}
\end{tikzpicture}}
\caption{Intersections at level three.
(a) Three distinct logical \(X\) membranes have odd mutual intersection.
(b) Four generic hyperplanes \(h_i\cong\CP^3\) represent the same membrane
class in \(\CP^4\). Three meet along a projective line and the fourth
cuts it at one point, giving \(\int_{\CP^4}\omega^4=1\).
(c) In the arithmetic construction the same twisted logical class \(v\)
occupies all three slots of the logical pairing, \(\mathcal I_F(v,v,v)=1\).
The twisted six-torus is the topological primitive for the arithmetic construction. The arrows denote inputs to the pairing.}
\label{fig:mutual-self}
\end{figure}
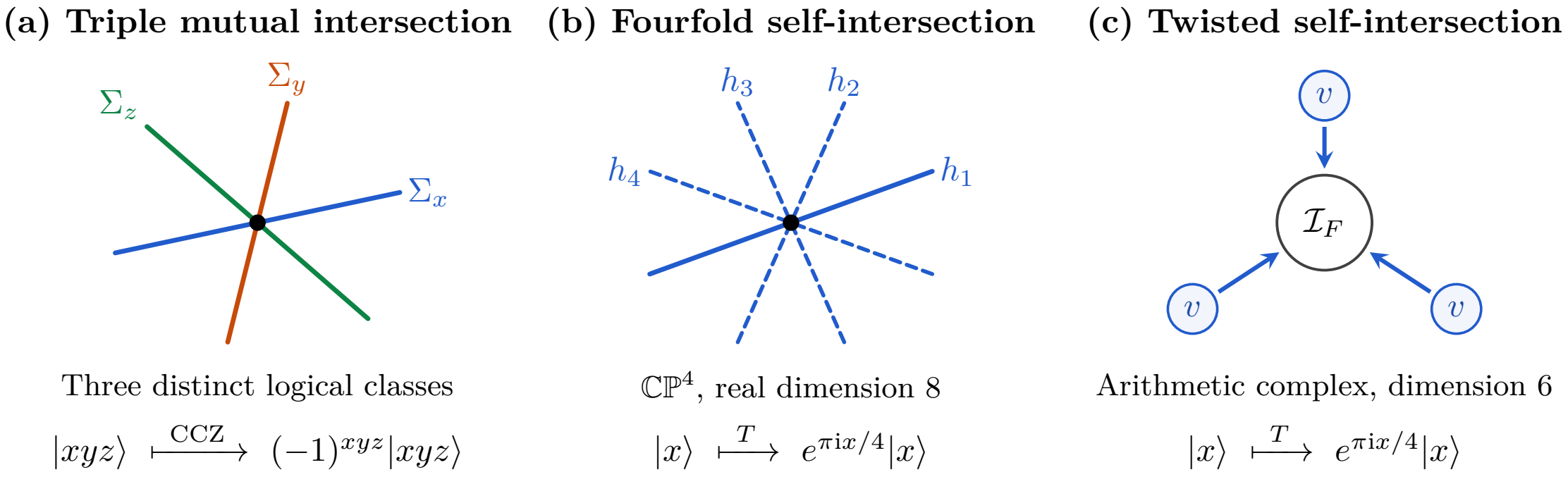

Figure~\ref{fig:mutual-self} compares \(\CCZ\) with two realizations of \(T\).
In units of \(\pi/4\), the phase exponents of \(\CCZ\) and \(T\) are \(4xyz\)
and \(x\). Taking the third difference in three distinct bit directions for
\(\CCZ\) or in the same direction three times for \(T\) gives \(4\bmod 8\).
Dividing by four gives a unit mixed entry for \(\CCZ\) and a unit diagonal
entry for \(T\) in the trilinear form of Sec.~\ref{sec:projective-criterion}.
Both realizations of \(T\) have this same diagonal entry. The four hyperplanes
in Fig.~\ref{fig:mutual-self}(b) enter the geometric evaluation
\(\int_{\CP^4}\omega^4\), while the three arrows in Fig.~\ref{fig:mutual-self}(c)
represent the three logical differences.

\paragraph{Why the dimension grows linearly.}
Each Pontryagin squaring doubles the degree and gains one bit of precision. Thus \(h-1\) squarings take degree two to \(2^h\) in Eq.~\eqref{eq:cp-gate}.

Our \emph{twisted Pontryagin power}\footnote{The higher twisted Pontryagin powers in ~\cite[Prop.~4.10 and Sec.~7]{cups2} closely follow the higher Pontryagin power construction of Hsin, Kobayashi, and Zhu~\cite{hkz}. For liftable classes, the twist simply replaces repeated copies of the lifted cocycle in the cup product with its images under code automorphisms. Our construction differs substantially from both. Background translations twist the coefficient system, and we pair binary linear functionals before evaluating them on a single two-form field.} pairs two degree-\(h\) cocycles modulo \(2^h\) with distinct arithmetic backgrounds (Theorem~\ref{th:seed} and Sec.~\ref{sec:paired}). The resulting phase in Eq.~\eqref{eq:tp-gate} detects the self-intersection of a single dynamical two-form gauge field in dimension \(2h\).

This linear scaling parallels the Bravyi--K\"onig bound \(D\ge h\) for local bounded-depth circuits on topological stabilizer codes~\cite{bk}. Color codes realize \(R_h\) transversally in spatial dimension \(D=h\)~\cite{bombin,kubica}. Our dimension \(2h\) counts cubical directions without assuming Euclidean locality.

\paragraph{Strict transversality on a single block.}
The projective-space construction of Ref.~\cite[Secs.~2.4 and~3.4]{hkz} implements the higher Pontryagin power by a constant-depth circuit of local multi-qubit phase gates. In our construction the \(\diamond\)-pairing of Sec.~\ref{sec:paired} ensures that the phase exponent remains a weighted sum of binary parities. A parity can involve several field qubits. We therefore store the required parities on physical qubits of the code itself and enforce their values by \(Z\) checks. Each term in the sum then calls for a rotation of just one qubit. Even for a logical \(\CS\) or \(\CCZ\), the full physical operation is a tensor product of single-qubit rotations in one layer (Sec.~\ref{sec:tp}). The same encoding serves every choice of logical gates.

\subsection{Addressability and the main results}\label{sec:introresults}

We use \(R_h=\operatorname{diag}(1,e^{2\pi i/2^h})\), so \(R_1=Z\), \(R_2=S\) and \(R_3=T\). The gate \(C^m R_r\) applies the phase \(e^{2\pi i/2^r}\) when all \(m+1\) selected bits are one. It belongs to level \(h=m+r\) of the Clifford hierarchy~\cite{cgk}. We use bars for logical operators when needed to distinguish them from physical operators.

We fix a tensor decomposition \(\mathcal H_{\rm log}=\mathcal H_{\rm data}\otimes\mathcal H_{\rm aux}\) once for the code. A \emph{rotation exponent vector} \(a\in(\Z/2^h)^N\) specifies the transversal diagonal operator \(U(a)=\bigotimes_{s=1}^N R_h^{a_s}\). When \(U(a)\) preserves the code space, its restriction defines a logical gate. At level three, \(U(a)=\bigotimes_s T^{a_s}\). A \emph{protected address} for a gate \(G\) on selected data qubits satisfies
\begin{equation}\label{eq:protected-address}
 U(a)\big|_{\mathcal H_{\rm log}}=(G\otimes I_{\rm other\ data})\otimes C_a ,
\end{equation}
where \(C_a\) is a specified Clifford operator on the auxiliary factor. Since this is an operator identity, the auxiliary qubits can be in arbitrary states, including states entangled with the data.

We call an address \emph{strong} if the gate acts as the identity on all non-targeted logical qubits, including the auxiliary qubits, in a fixed Pauli logical basis. In our construction the data labels are linear CSS coordinates. For each data string \(x\), the change to the protected tensor decomposition relabels the original auxiliary string \(y\) by a permutation \(y\mapsto\pi_x(y)\) that can depend nonlinearly on \(x\) (Sec.~\ref{sec:finite-h}).

\begin{figure}[!htb]
\centering
\begin{tikzpicture}[x=1cm,y=1cm,font=\small,>=stealth,
  dot/.style={circle,inner sep=0pt,minimum size=4.5pt,fill=auxink},
  gate/.style={minimum width=1.65cm,minimum height=6.6mm,line width=.8pt},
  heading/.style={font=\small\bfseries}]
\definecolor{dataink}{HTML}{185894}
\definecolor{auxink}{HTML}{107567}
\node[heading] at (2.25,2.52) {(a) Relabeling at fixed \(x\)};
\node at (.86,1.93) {\(y\)};
\node at (3.64,1.93) {\(\pi_x(y)\)};
\foreach \i/\j in {0/2,1/0,2/3,3/1}{
  \draw[auxink,line width=.85pt] (.86,1.45-.46*\i)--(3.64,1.45-.46*\j);
}
\foreach \i/\bits in {0/00,1/01,2/10,3/11}{
  \node[dot,label={[label distance=1pt]left:\(\bits\)}] at (.86,1.45-.46*\i) {};
  \node[dot,label={[label distance=1pt]right:\(\bits\)}] at (3.64,1.45-.46*\i) {};
}
\draw[black!25] (4.98,-.13)--(4.98,2.72);
\node[heading] at (10.32,2.52) {(b) Logical action of one transversal layer \(U(a)\)};
\draw[dashed,black!50,rounded corners=3pt] (9.30,-.12) rectangle (11.52,2.03);
\foreach \y/\name/\ink/\op in {1.49/Data/dataink/{G\otimes I},.42/Auxiliary/auxink/{C_a}}{
  \node[anchor=west,text=\ink,font=\small\bfseries] at (5.13,\y) {\name};
  \draw[->,\ink,line width=.9pt] (8.72,\y)--(12.32,\y);
  \node[gate,draw=\ink,fill=\ink!7] at (10.41,\y) {\(\op\)};
}
\node at (7.92,1.49) {\(\ket{\psi}\)};
\node at (7.92,.42) {\(\ket{+}^{\otimes n_{\rm aux}}\)};
\node[anchor=west] at (12.4,1.49) {\((G\otimes I)\ket{\psi}\)};
\node[anchor=west] at (12.4,.42) {\(C_a\ket{+}^{\otimes n_{\rm aux}}\)};
\end{tikzpicture}
\caption{(a) Relabeling the four equal amplitudes of \(\ket{+}^{\otimes 2}\) leaves the state unchanged for every \(x\). (b) The two logical actions inside the dashed box occur in one physical layer.}\label{fig:protected-input}
\end{figure}
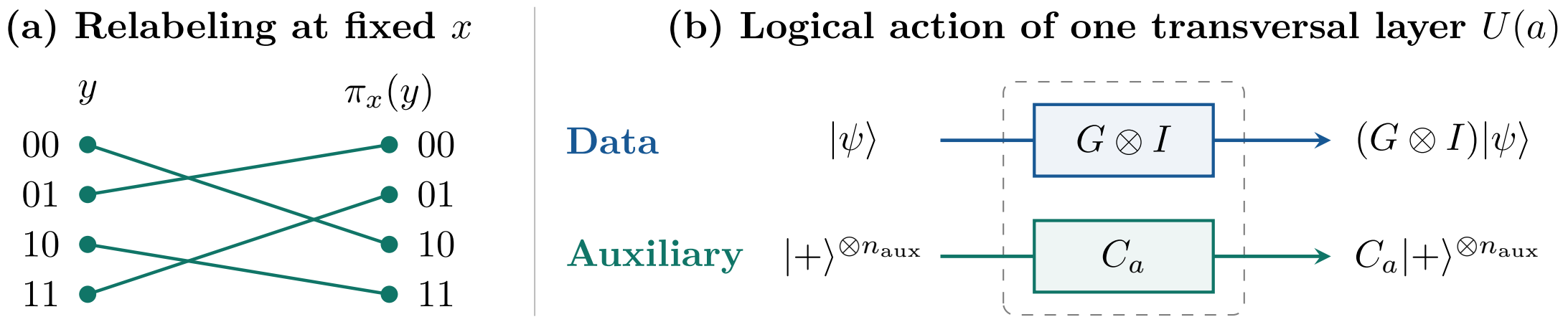

\paragraph{Initializing the protected data.}
To load an arbitrary data state, it suffices to prepare each of the \(n_{\rm aux}\) remaining logical qubits in the ordinary CSS logical state \(\ket{+}\). For every \(x\), the permutation \(\pi_x\) preserves the uniform superposition with no relative phase. Thus the same physical state has the two descriptions
\[
 \frac{1}{\sqrt{2^{n_{\rm aux}}}}\sum_{x,y}\alpha_x\ket{x,y}_{\rm CSS}
 =\left(\sum_x\alpha_x\ket{x}_{\rm data}\right)
   \otimes\ket{+}_{\rm aux}^{\otimes n_{\rm aux}} .
\]
Figure~\ref{fig:protected-input} illustrates why this preparation requires no data-dependent operation. By Eq.~\eqref{eq:protected-address}, the auxiliary state may evolve under \(C_a\), but it remains disentangled from the data throughout any sequence of the addressable gates. There is no need to reset the auxiliary qubits between gates.

At level three, each \(C_a\) is a product of single-qubit powers of \(S\) and \(Z\). The auxiliary computational basis is therefore a common eigenbasis, and every \(C_a\) fixes the all-zero state \(\ket{0}_{\rm aux}\) exactly. In particular,
\[
 U(a)\bigl(\ket{\psi}_{\rm data}\otimes\ket{0}_{\rm aux}\bigr)
 =\bigl((G\otimes I_{\rm other\ data})\ket{\psi}_{\rm data}\bigr)\otimes\ket{0}_{\rm aux}.
\]
The same conclusion holds at higher levels because the auxiliary rotations are powers of \(R_{h-1},\ldots,R_1\), each of which fixes \(\ket{0}\). Here \(\ket{0}_{\rm aux}\) refers to the protected tensor decomposition. Setting \(y=0\) in the original CSS coordinates gives the auxiliary label \(\pi_x(0)\), which can vary with the data string \(x\).

\begin{theorem}[Linear protected addressability]\label{th:linear-address}
There is a family of arithmetic projective qLDPC codes of CSS type of length \(N\) with bounded check weight and qubit participation and
\[
 K=\Theta(N),\qquad d_X=\Theta(N),\qquad d_Z=\Theta(N).
\]
For some \(M=\Theta(N)\), a fixed data factor consists of \(3M\) logical qubits arranged in disjoint triples \((x_i,y_i,z_i)\), \(1\le i\le M\). The available gates on this fixed encoding are listed below.
\begin{center}
\normalfont\begin{tabular}{@{}llr@{}}
\toprule
Gate & Targets in triple \(i\) & Number of addresses\\
\midrule
\(T\) & \(x_i,\ y_i,\ z_i\) & \(3M\)\\
\(\CS\) & \((x_i,y_i),\ (x_i,z_i),\ (y_i,z_i)\) & \(3M\)\\
\(\CCZ\) & \((x_i,y_i,z_i)\) & \(M\)\\
\bottomrule
\end{tabular}
\end{center}
Any subset of the \(7M\) addresses can be selected independently and applied in one physical layer. The resulting action on the auxiliary factor is a product of single-qubit \(S\) and \(Z\) powers in fixed tensor coordinates.
\end{theorem}

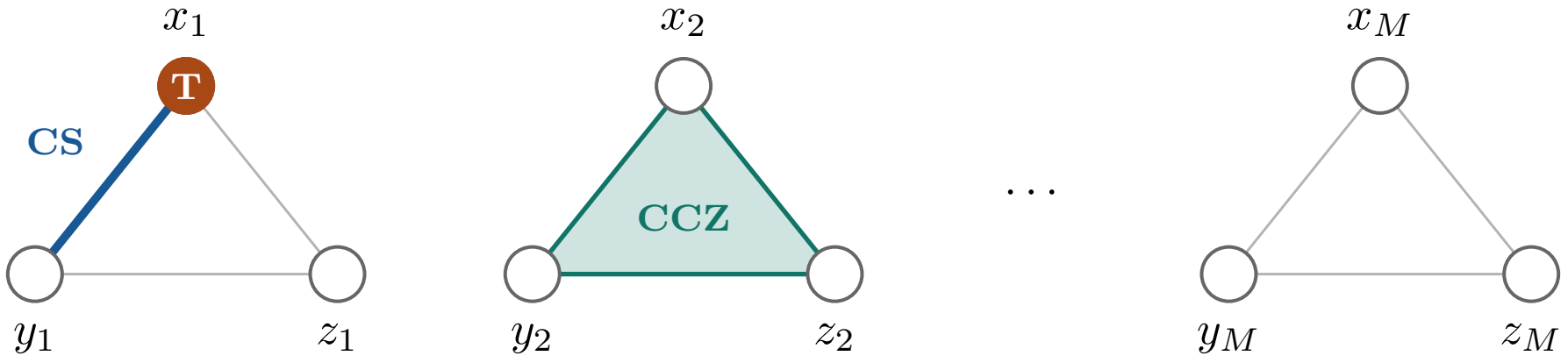
\begin{figure}[!htbp]
\centering
\begin{tikzpicture}[x=1cm,y=1cm,font=\small,
  site/.style={circle,inner sep=0pt,minimum size=4.1mm,fill=white,draw=black!60,line width=.75pt}]
\definecolor{gateT}{HTML}{A74815}
\definecolor{gatePair}{HTML}{185894}
\definecolor{gateTriple}{HTML}{107567}
\foreach \off/\idx in {0/1,3.75/2,9/M}{
 \begin{scope}[xshift=\off cm]
 \coordinate (X) at (0,1.42);
 \coordinate (Y) at (-1.14,0);
 \coordinate (Z) at (1.14,0);
 \draw[gray!60,line width=.55pt] (X)--(Y)--(Z)--cycle;
 \ifdim\off pt=3.75pt
  \filldraw[fill=gateTriple!20,draw=gateTriple,line width=1pt] (X)--(Y)--(Z)--cycle;
  \node[text=gateTriple,font=\scriptsize\bfseries] at (0,.43) {CCZ};
 \fi
 \ifdim\off pt=0pt
  \draw[gatePair,line width=1.8pt] (X)--(Y) node[midway,above left=1pt,font=\scriptsize\bfseries] {CS};
 \fi
 \node[site] at (X) {};
 \node[site] at (Y) {};
 \node[site] at (Z) {};
 \ifdim\off pt=0pt
  \node[site,draw=gateT,fill=gateT,text=white,font=\scriptsize\bfseries] at (X) {T};
 \fi
 \node[above=2.4mm] at (X) {\(x_{\idx}\)};
 \node[below=2.4mm] at (Y) {\(y_{\idx}\)};
 \node[below=2.4mm] at (Z) {\(z_{\idx}\)};
 \end{scope}}
\node at (6.37,.61) {\(\cdots\)};
\end{tikzpicture}
\caption{One simultaneous choice of gates. The filled vertex and the bold edge in the first triple share \(x_1\). The shaded triangle selects a \(\CCZ\) in the second triple. All the other triples are idle. Changing the selection changes only the powers of \(T\) applied at the physical sites.}\label{fig:addresses}
\end{figure}

Figure~\ref{fig:addresses} shows how the selected gates can overlap. The same checks and logical coordinates serve all selections. This construction gives direct interactions only within each triple.

At higher levels we use the same definition of a protected address and replace \(C_a\) in Eq.~\eqref{eq:protected-address} by the data-independent operator \(A_a\) specified below. The extra Clifford property in Eq.~\eqref{eq:protected-address} is special to level three.

\begin{theorem}[Protected rotations and all their controls]\label{th:all-linear}
Fix \(h\ge3\). There is a family of arithmetic projective qLDPC codes of CSS type based on \(2h\) cubical directions, with bounded check weight and participation and
\[
 K,d_X,d_Z=\Theta_h(N).
\]
For \(M=\Theta_h(N)\), a fixed data factor consists of \(M\) disjoint groups of \(h\) qubits. Within every group one can select a gate on each nonempty subset. The numbers of addresses on this encoding are
\begin{equation}\label{eq:h-counts}
 \# R_h=hM,\qquad
 \#(C^m R_{h-m})=\binom h{m+1}M\quad(1\le m<h).
\end{equation}
Any subset of the \((2^h-1)M\) addresses, including overlapping targets, can be applied in one layer of physical single-qubit \(R_h\) powers. The action on all other data qubits is identity. For every joint input the auxiliary action is a specified product of single-qubit powers of \(R_{h-1},\ldots,R_1\), independent of the data. It is Clifford in these coordinates for \(h=3\) and can be non-Clifford for \(h\ge4\).
\end{theorem}

The first count is the case \(m=0\), with \(C^0R_h=R_h\). Taking powers also gives gates of lower precision on the same supports. The notation \(\Theta_h(N)\) means that we fix \(h\) before increasing \(N\). The distances refer to the full CSS code, including the auxiliary factor.

Figure~\ref{fig:gate-levels} organizes the gates of Theorem~\ref{th:all-linear} by level. Along a diagonal, each step adds one control and doubles the phase angle, keeping \(h=m+r\) fixed. For instance, at level four each group of four qubits admits four \(R_4\) gates, six controlled-\(T\) gates, four doubly controlled-\(S\) gates and one triply controlled-\(Z\) gate.

\begin{figure}[!t]
\centering
\begin{tikzpicture}[scale=.84,transform shape,x=1cm,y=1cm,font=\small,>=stealth,
  slot/.style={rounded corners=1.5pt,minimum width=1.12cm,minimum height=.60cm,
               inner sep=0pt,line width=.65pt,draw=#1,fill=#1!9},
  tick/.style={font=\footnotesize,text=black!78,inner sep=1pt}]
\definecolor{lvlThree}{HTML}{215BCC}
\definecolor{lvlFour}{HTML}{CA500D}
\definecolor{lvlFive}{HTML}{793BAA}
\colorlet{lvlBase}{black!48}
% A column counts all participating qubits, including the target.
\foreach \q/\r/\gate/\col in {
 1/1/Z/lvlBase,1/2/S/lvlBase,2/1/{CZ}/lvlBase,
 1/3/T/lvlThree,2/2/{\CS}/lvlThree,3/1/{\CCZ}/lvlThree,
 1/4/{R_4}/lvlFour,2/3/{CT}/lvlFour,3/2/{C^2S}/lvlFour,4/1/{C^3Z}/lvlFour,
 1/5/{R_5}/lvlFive,2/4/{CR_4}/lvlFive,3/3/{C^2T}/lvlFive,4/2/{C^3S}/lvlFive,5/1/{C^4Z}/lvlFive}{
 \node[slot=\col] (gate\q\r) at (1.41*\q-.68,.92*\r-.40) {\(\gate\)};
}
\foreach \from/\to/\col in {12/21/lvlBase,13/22/lvlThree,22/31/lvlThree,
  14/23/lvlFour,23/32/lvlFour,32/41/lvlFour,
  15/24/lvlFive,24/33/lvlFive,33/42/lvlFive,42/51/lvlFive}{
 \draw[->,draw=\col,line width=.65pt] (gate\from.south east)--(gate\to.north west);
}
\draw[->,black!60] (0,0)--(7.27,0);
\draw[->,black!60] (0,0)--(0,4.76);
\foreach \q in {1,...,5} \node[tick] at (1.41*\q-.68,-.21) {\(\q\)};
\foreach \r/\angletext in {1/{\pi},2/{\pi/2},3/{\pi/4},4/{\pi/8},5/{\pi/16}}
 \node[tick,anchor=east] at (-.09,.92*\r-.40) {\(\angletext\)};
\node[font=\small] at (3.57,-.65) {Logical qubits \(m+1\)};
\node[anchor=west,font=\small,inner sep=0pt] at (.12,4.87) {Phase angle \(2\pi/2^r\)};
% Match the color of each antidiagonal to the corresponding count.
\begin{scope}[shift={(7.90,0)}]
\node[font=\small\bfseries] at (3.24,4.45) {Addresses per group of \(h\) qubits};
\node[font=\footnotesize] at (3.24,3.90) {Number of qubits acted on};
\draw[black!60,line width=.55pt] (0,3.59)--(6.48,3.59);
\node at (.64,3.28) {\(h\)};
\foreach \q in {1,...,5} \node at (1.04+.82*\q,3.28) {\(\q\)};
\node[font=\footnotesize] at (5.99,3.28) {Total};
\draw[black!40] (0,3.0)--(6.48,3.0);
\foreach \lev/\col/\row/\total/\values in {
 3/lvlThree/2.64/7/{3,3,1,--,--},
 4/lvlFour/1.97/15/{4,6,4,1,--},
 5/lvlFive/1.30/31/{5,10,10,5,1}}{
 \node[rounded corners=1pt,draw=\col,fill=\col!9,inner sep=0pt,minimum width=.74cm,minimum height=.47cm,text=\col] at (.64,\row) {\(\lev\)};
 \foreach \val [count=\q] in \values
   \node at (1.04+.82*\q,\row) {\val};
 \node[font=\small\bfseries] at (5.99,\row) {\total};
}
\draw[black!60,line width=.55pt] (0,.94)--(6.48,.94);
\node at (3.24,.39) {\(\displaystyle\binom{h}{m+1}\) choices for \(C^m R_{h-m}\)};
\end{scope}
\end{tikzpicture}
\caption{Addressable gates in the diagonal Clifford hierarchy.  Each colored diagonal lists the gates \(C^m R_r\) at fixed \(h=m+r\). Gray cells mark levels one and two. The matching row of the table counts the addresses by subset size within one group of \(h\) logical qubits. Multiplying by the number \(M\) of groups gives Eq.~\eqref{eq:h-counts}.}
\label{fig:gate-levels}
\end{figure}

\paragraph{Algorithmically efficient logical gates.}
We use this term for logical gates that directly implement operations required by an algorithm. Consider a controlled rotation through \(2\pi/2^r\) in the quantum Fourier transform~\cite{qftcompile}. On any pair within a group, Theorem~\ref{th:all-linear} implements \(CR_r\) at level \(h=r+1\) without synthesizing it from Clifford and \(T\) gates. To illustrate the angular resolution of interest in quantum simulation, resource estimates for two FeMoco Hamiltonians use 16 and 20 bits for rotation angles~\cite[Tables IV and V]{leethc}. Interpreting these precisions as \(r\) bits per full turn gives \(h=17\) and \(21\), respectively, for direct controlled rotations. These levels serve as benchmarks for the angular resolution. Both the FeMoco study and a recent simulation study using 16-bit angles~\cite{ivanovchem} implement rotations via phase-gradient states.

Finer native rotations can also simplify the compilation of angles between grid points. For example, one can randomly choose between the two adjacent powers of \(CR_r\) with probabilities that give the desired mean angle~\cite{smallangle}. The first-order errors then cancel, so the diamond-norm error of the averaged channel is \(O(\Delta^2)\) per gate for angular spacing \(\Delta=2\pi/2^r\). Each realization uses at most one transversal layer.

\paragraph{Physical resources and logical coordinates.} The physical angular step is \(2\pi/2^h\). The added parity \(Z\) checks have weight at most \(h+1\), while the bounds on the full check matrices depend on \(h\) and the arithmetic parameters. Indeed, for the transversal diagonal operators considered here, Proposition~\ref{pr:level-weight} shows that some \(X\) generator must have weight at least \(2^h\) when \(d_Z\ge2\) and the \(h\)-fold phase difference is nonzero. The density of addresses can be very small.

The tensor decomposition also matters operationally. A computational measurement of a data bit is a logical Pauli \(Z\) measurement. Flipping the bit while holding the new auxiliary coordinates fixed can require a nonlinear permutation in the original basis.

To reduce the weight of both types of checks, we allow a reversible change of coordinates before the rotations and undo it afterwards.

\begin{theorem}[Uniformly bounded checks for constant-depth gates]\label{th:low-main}
For every fixed \(h\ge3\) there is a second family of binary CSS codes obtained from the arithmetic projective family of length \(N'\) with \(K,d_X,d_Z=\Theta_h(N')\). It admits \(X\)- and \(Z\)-stabilizer generators of weight at most six, with each qubit in at most six generators in total. The number six is independent of \(h\).

All the addresses of Theorem~\ref{th:all-linear}, with the same simultaneous choices and the same logical action on arbitrary inputs, are realized on this family. In particular \(M=\Theta_h(N')\) in Eq.~\eqref{eq:h-counts}. For every selection the physical circuit has the form
\[
                    P^\dagger\Big(\bigotimes_j R_h^{a_j}\Big)P ,
\]
where the CNOT circuit \(P\) is fixed for the block and only the exponents \(a_j\) depend on the selection. The depth is \(O_h(1)\).
\end{theorem}

Theorem~\ref{th:low-main} exchanges strict transversality for a uniform bound on both check weights. Theorem~\ref{th:low-finite} gives the depth in terms of the original \(X\) checks. The new length and depth can depend strongly on \(h\).

\subsection{How one obtains independent addresses}\label{sec:intro-method}

We separate the construction into two steps. First we show how to isolate a gate from each of a set of independent phase parities. Then we construct a good code carrying a linear number of these parities.

\paragraph{From phase parities to gates.}
Why does a transversal non-Clifford gate pose an addressability problem? Consider a code-preserving product of powers of physical \(T\) gates with logical action
\[
 U\ket{x}_L=e^{\pi i F(x)/4}\ket{x}_L,\qquad F(x)\in\Z/8.
\]
The least significant bit \(p(x)=F(x)\bmod 2\) records the parity of the phase exponent. Subtracting this bit leaves an even integer, so we can write
\[
 F(x)=p(x)+2q(x)\pmod 8,\qquad q(x)\in\Z/4.
\]
The two parts contribute distinct phases,
\[
 e^{\pi i F(x)/4}
 =\underbrace{e^{\pi i p(x)/4}}_{\text{desired logical }T\text{ phase}}\,
  \underbrace{e^{\pi i q(x)/2}}_{\text{additional logical phase}}.
\]
The physical exponent is a weighted sum of bits, so its parity is linear over \(\F_2\). Whenever \(p\ne0\), we can therefore choose \(p(x)\) as one logical bit. The first factor applies \(T\) to that bit. The second can couple it to other logical qubits through the nonlinear dependence of \(q(x)\) on \(x\).

To isolate the \(T\) gate, we add two copies of the memory with logical labels \(y,z\) and apply \(U^2\) and \(U^4\) to them. The combined exponent
\[
 F(x)+2F(y)+4F(z)=p(x)+2Q\pmod 8
\]
has the same parity. The two bits of \(Q\) can now serve as independent auxiliary coordinates in place of \(p(y)\) and \(p(z)\). In these coordinates the additional phase acts entirely on the auxiliary factor, as in Eq.~\eqref{eq:protected-address} and Fig.~\ref{fig:protected-input}.

We now pass from a single operator \(U\) to a family \(U_1,\ldots,U_M\) of code-preserving transversal operators generated by single-qubit \(R_h\) gates. For each \(i=1,\ldots,M\), we decompose the logical phase exponent \(F_i\) of \(U_i\) as
\[
 F_i(x)=p_i(x)+2q_i(x)\pmod{2^h},\qquad p_i(x)=F_i(x)\bmod 2.
\]
If the parities \(p_1,\ldots,p_M\) are linearly independent, we can take them as \(M\) data coordinates. Doubling the rotation exponents on successive copies supplies one auxiliary bit per higher digit for each address. A single triangular change of coordinates separates all the additional phases simultaneously. To obtain controlled rotations, we apply this construction to each nonempty subset sum of \(h\) data registers. Theorem~\ref{th:finite-h} proves that \(h-1\) auxiliary copies per sum suffice for all addresses together.

\paragraph{From one odd period to many independent parities.}
We start with a fixed complex obtained from an arithmetic quotient of a product of trees. The local codes are organized into a sheaf. On a common face of two or more top-dimensional cubes, the local descriptions of a gauge transformation have to agree. We arrange that the sum of the resulting phase changes vanishes modulo \(2^h\) around each codimension-one face. This is the local condition that makes the diagonal operation well defined on the code space. Detecting one odd value then requires a different calculation, carried out modulo two.

Pulling back both the field and the operation through an even cover kills the period modulo two, since all lifts of a top-dimensional cube contribute equally. We instead weight the top-dimensional cubes so that summing over the fiber recovers the prescribed density downstairs. A second such sum, or \emph{transfer}, to an intermediate cover detects the independence of the translates of one phase parity. The translating group has bounded index in the deck group, giving the linear count.

Finally, the same local codes must control both logical \(X\) and logical \(Z\) errors. We filter the coefficient system so that the successive quotients admit the expansion and filling estimates of Gay and Jeronimo~\cite{gj}. The filtration has fixed length and is reversed for the dual complex. These estimates also give constant soundness at fixed \(h\).
Every attainable syndrome can be produced by a Pauli error of weight
at most a constant times the number of violated checks.
This bound survives the addition of the parity and subset registers
(Appendix~\ref{app:soundness}). The transversal codes of
Theorems~\ref{th:linear-address} and~\ref{th:all-linear} are therefore
asymptotically good quantum locally testable codes (qLTCs).

\subsection{Relation to previous work}\label{sec:intro-prior}

\emph{Addressability.}
A transversal gate on a code with many logical qubits can be useful even if it always acts on all of them, as in magic state distillation based on triorthogonal codes~\cite{bh}. The question of selecting the target is different. In Refs.~\cite{zsc} and \cite{hkz}, addressable transversal gates (including Clifford and non-Clifford) in the form of cohomology operation were first formulated as higher-form ($k$-form) symmetries in the form of $U_{\Omega,\eta_{D-k}}
 =\exp\!\left(\frac{2\pi i}{M}\int_{\eta_{D-k}}\Omega(\hat a)\right)$, where the transversal operators are supported on a co-dimension-$k$ submanifold/subcomplex equivalent to a $(D-k)$-cycle $\eta_{D-k}$ where $D$ is the total space dimension.
Addressability is also possible for \(k=0\). References~\cite{zkhsub,sheafref} realize addressable transversal logical \(\mathrm{CZ}\) gates on two-dimensional product codes as \emph{0-form subcomplex symmetries}. A top-dimensional cycle \(\eta_D\) can be supported on a proper subcomplex, so choosing the cycle selects the logical action even at codimension zero.

He, Vaikuntanathan, Wills and Zhang developed addressable non-Clifford gates and obtained asymptotically good codes supporting a logical \(\CCZ\) on a chosen triple~\cite{hv1,hv2}. Related progress on transversal non-Clifford gates in good codes includes Refs.~\cite{ggates,lwc,meib,wlc}. In particular, Lin, Wu and Cheng~\cite{lwc} realize arbitrary products of logical \(T\) powers on asymptotically good binary CSS codes. Meiburg~\cite{meib} studies both full addressability and the tradeoffs that arise when one also requires sparse checks. In comparing such statements it matters whether the target can be chosen arbitrarily, whether many choices can be made simultaneously, and what happens to the remaining logical qubits. Our result imposes bounded-weight Pauli checks and allows simultaneous selection on a prescribed family of groups. It gives a tensor-product action on arbitrary joint inputs in the logical coordinates of Sec.~\ref{sec:introresults}, , and is realized as a 0-form symmetry supported on a chosen top-dimensional cycle $\eta_D$.

\emph{Cup products on qLDPC codes.}
The cup product formalism for logical CCZ was first developed in \cite{twiststrings}, which physically corresponds to higher symmetries in topological quantum field theories, and is then adapted to high-rate homological qLDPC code in \cite{zsc,twiststrings}.  It was than further extented to qLDPC complexes beyond manifold cellulation~\cite{lin,gololin, cups, zhutop}. This approach has yielded increasingly good parameters for multicontrolled \(Z\) gates~\cite{zhusys,lllprior}, and almost-linear addressable CCZ gates \cite{gtz}, as well as addressable gates within one code~\cite{cups2}. Tan and Zhu~\cite{tzgate} obtain at least \(N^{1-\epsilon}\) addressable \(\CCZ\) gates at distance \(\Omega_\epsilon(N/\log^2 N)\). Reference~\cite{llhl} obtains linearly many addressable multicontrolled \(Z\) gates on good qLDPC codes. 
A binary cup product yields a sign. For \(T\) and \(\CS\), the local constraints must preserve the full phase under changes of representative, even though its parity suffices to detect self-intersection.

\emph{Sheaf codes and expansion.}
Sheaves encode the relations between local degrees of freedom on incident cells~\cite{pksh,lin,sheafref}. The cubical complexes of Dinur, Lin and Vidick~\cite{dlv} underlie recent progress on quantum locally testable codes~\cite{gj,bln,chlt}. Ref.~\cite{bln} assumes product expansion. We use the expansion estimates of Gay and Jeronimo~\cite[Theorems~8.2, 9.1 and 13.1]{gj} on the graded pieces of our sheaf. For the nonzero intersection, Appendix~\ref{app:balance} adapts the determinant formulas in the first version of Ref.~\cite[Sec.~4]{lll} to arithmetic slices. We cite the third version~\cite{llhl} for addressability.

\emph{Transversal \(T\) gates without the LDPC constraint.}
Bravyi and Haah~\cite{bh} introduced triorthogonal codes for magic state distillation, in which a transversal \(T\) layer followed by a Clifford correction implements \(T\) on all logical qubits. Using punctured decreasing monomial codes, Wills~\cite{willst} obtained constant rate and growing, subpolynomial distance with no correction. San-Jos\'e~\cite{sanjoset} used algebraic geometry codes to construct asymptotically good binary triorthogonal codes and a second family with constant rate and linear distance that requires no correction. Full addressability is also compatible with these asymptotic parameters~\cite{lwc,meib}. Wu, Lin and Cheng~\cite{wlc} further improved the rate and relative-distance bounds for addressable phase gates at every fixed level \(h\geq 3\) using a cyclic encoding. The additional requirement in our setting is to keep both the stabilizer weight and the number of checks incident on each qubit bounded as \(N\) grows.

\begin{figure}[!htbp]
\centering
\begin{tikzpicture}[x=1cm,y=1cm,font=\footnotesize,>=stealth,
  box/.style={draw=black!55,rounded corners=2pt,align=center,inner sep=3.5pt,text width=4.05cm,fill=white},
  wide/.style={box,text width=13.3cm},
  res/.style={box,draw=black,line width=.9pt,fill=black!7},
  arr/.style={->,line width=.6pt,draw=black!70}]
\node[wide] (bg) at (0,0) {\textbf{Self-intersection and coboundary invariance} \(\cdot\) Secs.~\ref{sec:cpn}--\ref{sec:sheaf}\\
Cancellation on codimension-one faces makes the phase independent of the representative.};
\node[box,text width=3.4cm,minimum height=1.65cm] (seed) at (-4.95,-1.9) {\textbf{Arithmetic covers}\\
Nonzero period and two transfers\\Sec.~\ref{s:inputs}, Apps.~\ref{app:charts}--\ref{sec:jets}};
\node[box,text width=4.82cm,minimum height=1.65cm] (phase) at (-.35,-1.9) {\textbf{Twisted Pontryagin power}\\
Two degree-\(h\) cocycles on one two-form field\\Sec.~\ref{sec:higher-proof}, Apps.~\ref{s:cert}--\ref{app:project}};
\node[box,text width=4.08cm,minimum height=1.65cm] (dist) at (4.61,-1.9) {\textbf{Expansion and distance}\\
Linear \(X\)- and \(Z\)-distances via the graded pieces\\Appendix~\ref{s:metric}};
\node[wide] (weak) at (0,-3.8) {\textbf{Independent logical phase parities} \(\cdot\) Theorem~\ref{th:h-weak}\\
The deck group generates \(\Theta_h(n)\) independent parities on a code with \(k,d_X,d_Z=\Theta_h(n)\).};
\node[wide] (red) at (0,-5.38) {\textbf{From phase parities to addressable gates} \(\cdot\) Theorem~\ref{th:finite-h}\\
Subset parities select the targets. Auxiliary registers encode the higher phase digits.};
\node[res,text width=6.17cm] (t1) at (-3.47,-7.05) {Theorem~\ref{th:linear-address} \(\cdot\) \(h=3\)\\
\(T\), \(\CS\) and \(\CCZ\) within each triple};
\node[res,text width=6.17cm] (t2) at (3.47,-7.05) {Theorem~\ref{th:all-linear} \(\cdot\) \(h\ge3\)\\
\(C^m R_{h-m}\) within each group of \(h\) qubits};
\node[res,text width=13.3cm,fill=teal!8] (low) at (0,-8.75) {\textbf{Reduction to weight-six checks} \(\cdot\) Theorem~\ref{th:low-main}, Sec.~\ref{sec:low} and Appendix~\ref{app:low}\\
The same gates have constant depth at fixed \(h\), with both check weights and participation at most six.};
\foreach \a in {seed,phase,dist}{
 \draw[arr] (bg.south -| \a.north)--(\a.north);
 \draw[arr] (\a.south)--(weak.north -| \a.south);}
\draw[arr] (weak)--(red);
\foreach \a in {t1,t2}{
 \draw[arr] (red.south -| \a.north)--(\a.north);
 \draw[arr] (\a.south)--(low.north -| \a.south);}
\end{tikzpicture}
\caption{Structure of the proof. Section~\ref{sec:all-linear} combines the arithmetic construction with the logical reduction of Sec.~\ref{sec:action}. The two branches give the third-level gates and the general statement by the same argument. The last step changes the encoding while preserving the logical action.}\label{fig:proof-map}
\end{figure}
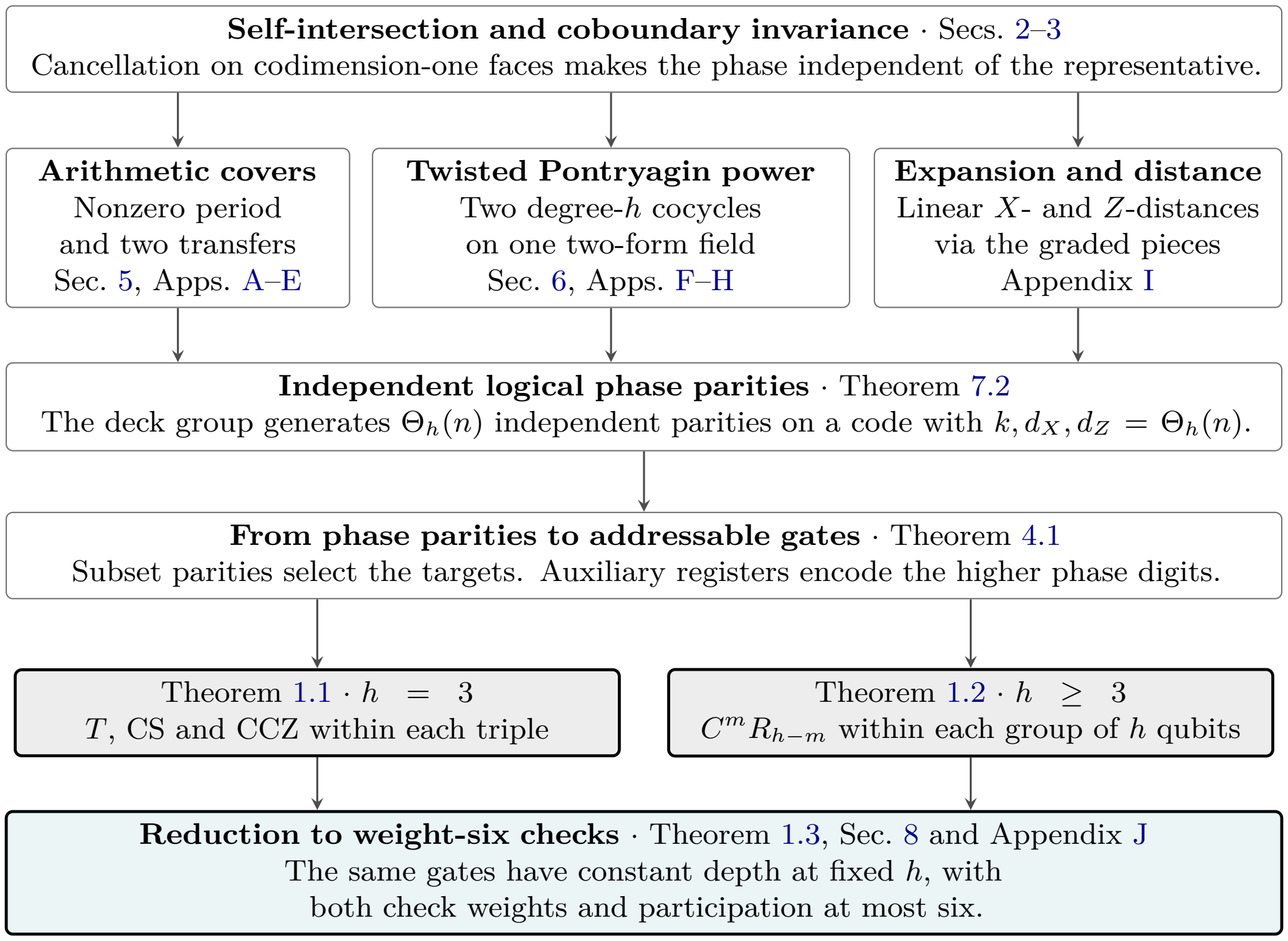

\paragraph{Organization.}
Figure~\ref{fig:proof-map} shows how the logical reduction in Sec.~\ref{sec:action} and the arithmetic construction in Secs.~\ref{s:inputs}--\ref{sec:all-linear} combine to prove the main results.

\clearpage
\phantomsection\label{sec:note-added}
\noindent\textbf{Note added---}\,Around time we posted this manuscript, Li, Li, Han, Zheng and Liu~\cite{llhzl} announced an independent construction of asymptotically good qLDPC codes and quantum locally testable codes with linearly many addressable \(R_h\) gates, with partial overlapping with our gates in the diagonal Clifford hierarchy.

Their construction carries the projective-space self-intersection and higher Pontryagin power mechanism of Ref.~\cite{hkz} into an arithmetic code. In the terminology of Ref.~\cite{companion}, the topological primitive is \(\CP^{2^{h-1}}\). Li et al.~\cite[Secs.~3 and 4]{llhzl} construct a compact cubical Bott tower \(F\) and a map \(\varphi:F\to\CP^{2^{h-1}}\) for which the pullback of the hyperplane class satisfies
$ \left\langle(\varphi^*\omega)^{2^{h-1}},[F]\right\rangle
 =1\pmod{2^h}.$
They couple \(F\) to an arithmetic base by a fiber product over the standard cube. Their iterated Pontryagin square with Witt coefficients retains degree \(2^h\)~\cite[Eqs.~(1.4) and (4.35)]{llhzl}, and the fiber product has this same dimension.  It hence has an exponential growth $2^h$ of the cubical complex dimension and exponentially small physical rotation \(2\pi/2^{h+2^{h-1}-1}\) inherited from the \(\CP^{2^{h-1}}\) construction in Ref.~\cite{hkz}.

Both constructions use sheaves and Witt coefficients. The difference in dimension comes from the operation that produces the phase. Our twisted Pontryagin power pairs two cocycles of degree \(h\), each already defined modulo \(2^h\). It therefore realizes the self-intersection in degree \(2h\), without introducing an internal fiber to supply the intersection. The table compares the transversal implementations of logical gate $R_h$ for \(h\ge3\).
\begin{center}
\begin{tabular}{@{}lcc@{}}
\toprule
Quantity & This work & Ref.~\cite{llhzl}\\
\midrule
Dimension of the cubical complex & \(2h\) & \(2^h\)\\
Physical rotation level \(L\) & \(h\) & \(h+2^{h-1}-1\)\\
Physical angular step & \(2\pi/2^h\) & \(2\pi/2^{h+2^{h-1}-1}\)\\
\(Z\)-stabilizer weight for parity encoding & \(\le h+1\) & \(\le 2^{h-1}+1\)\\
\bottomrule
\end{tabular}
\end{center}
The rotation and check bounds follow from the conversion to binary parities. Equation~\eqref{eq:xor} introduces a denominator \(2^{j-1}\) for a degree-\(j\) monomial. Li et al.~\cite[p.~51, Eqs.~(5.59)--(5.60)]{llhzl} allow \(j\le 2^{h-1}\), giving the physical level \(L\) above. In our construction the coefficient is divisible by \(2^{j-1}\), so the denominator cancels and terms with \(j>h\) vanish. Each added check acts on the inputs and one parity bit. With a fixed CNOT circuit and its inverse, our second encoding bounds both check weights and participation by six (Theorem~\ref{th:low-main}).

\section{Pontryagin power gates on complex projective space}\label{sec:cpn}
We begin by explaining the operator \(\hat a\) in Eq.~\eqref{eq:master-gate}. We then specialize to a two-form field on \(\CP^n\), where the self-intersection of a logical membrane determines the phase of a logical rotation.

\paragraph{Operator-valued cochains and gauge fields.}
We follow the cochain description of CSS codes in Refs.~\cite{hkz,zsc,zhutop,companion}. Let \(X\) be a finite cell complex with one qubit on each \(q\)-cell. The relevant part of its binary cochain complex is
\begin{equation}\label{eq:field-complex}
 C^{q-1}(X;\Z_2)\xrightarrow{\ d^{q-1}\ }
 C^q(X;\Z_2)\xrightarrow{\ d^q\ }C^{q+1}(X;\Z_2).
\end{equation}
The middle term labels computational basis states \(\ket a\). The bit \(a(\sigma)\) records the state of the qubit on the \(q\)-cell \(\sigma\). The two maps specify the \(X\) and \(Z\) checks, respectively. We write \(d\) for the coboundary when its degree is clear.

The \emph{operator-valued \(q\)-cochain} \(\hat a\) assigns to each \(\sigma\) the projector onto the state \(\ket 1\) of that qubit. In terms of the physical Pauli \(Z_\sigma\),
\begin{equation}\label{eq:field-pauli}
 \hat a(\sigma)=\frac{I-Z_\sigma}{2},\qquad
 (-1)^{\hat a(\sigma)}=Z_\sigma .
\end{equation}
These projectors commute. Their joint eigenvalues form the classical cochain \(a\), and the spectral decomposition reads
\begin{equation}\label{eq:field-spectral}
 \hat a(\sigma)\ket a=a(\sigma)\ket a,\qquad
 \hat a(\sigma)=\sum_{a\in C^q(X;\Z_2)}
 a(\sigma)\ket a\!\bra a .
\end{equation}
The hat distinguishes the field operator \(\hat a\) from a classical configuration \(a\). For any function \(F\) on cochains, \(F(\hat a)\) is diagonal with \(F(\hat a)\ket a=F(a)\ket a\). We perform cochain operations on the eigenvalues, using the indicated coefficient group. In particular, \((d\hat a)(\tau)\) measures the parity of the field on the boundary of a \((q+1)\)-cell \(\tau\).

\paragraph{Flatness and coboundary invariance.}
Physically, \(\hat a\) is a dynamical \(\Z_2\) \(q\)-form gauge field and \(d\hat a\) is its flux. The \(Z\) check \(B_\tau=(-1)^{(d\hat a)(\tau)}\) has eigenvalue \(+1\) on \(\ket a\) exactly when \((da)(\tau)=0\). Requiring zero flux on every \((q+1)\)-cell gives \(da=0\). Thus \emph{the flatness condition is equivalent to the cocycle condition}. The common \(+1\) eigenspace of the \(Z\) checks is spanned by \(\ket a\) with \(a\in Z^q(X;\Z_2)=\ker d^q\). On this subspace \(\hat a\) is an operator-valued cocycle.

Let \(\bar{\sigma}\) denote the indicator cochain of a cell \(\sigma\). A Pauli \(X_\sigma\) flips the corresponding field bit, so
\begin{equation}\label{eq:field-shift}
 X_\sigma\ket a=\ket{a+\bar{\sigma}},\qquad
 X_\sigma F(\hat a)X_\sigma=F(\hat a+\bar{\sigma}).
\end{equation}
For a \((q-1)\)-cell \(\rho\), the \(X\) check \(A_\rho=\prod_{\sigma\in X(q)}X_\sigma^{(d\bar{\rho})(\sigma)}\) shifts \(a\) by \(d\bar{\rho}\). Here \(X(q)\) denotes the set of \(q\)-cells. Since \(d^q d^{q-1}=0\), this shift preserves flatness. The \(X\) checks impose Gauss's law by requiring equal amplitudes on all configurations \(a+d\lambda\) with \(\lambda\in C^{q-1}(X;\Z_2)\). Writing \(B^q=\im d^{q-1}\), we obtain one logical basis state for each class \([a]\in H^q(X;\Z_2)=\ker d^q/B^q\).

A diagonal unitary \(U=u(\hat a)\) preserves these equal amplitudes exactly when \(u(a+d\lambda)=u(a)\) for every flat \(a\) and every \(\lambda\). In that case
\[
 U\ket{[a]}_L
 =\frac{1}{\sqrt{|B^q|}}\sum_{b\in B^q}u(a+b)\ket{a+b}
 =u(a)\ket{[a]}_L .
\]
Thus Eq.~\eqref{eq:master-gate} defines a logical gate precisely when the integrated exponent is invariant modulo \(M\) under addition of a coboundary on flat configurations.

\subsection{A logical membrane and its self-intersections}
Identify \(S^2\) with the complex projective line \(\CP^1\). To an unordered collection of \(n\) points on the sphere, counted with multiplicity, associate the homogeneous polynomial whose zeros are those points. Its coefficients are defined up to a common nonzero scalar. This gives a continuous map
\[
 \Sym^n(S^2)\longrightarrow\CP^n,\qquad
 \{[u_i:v_i]\}_{i=1}^n\longmapsto
 \Big[\prod_i(v_i X-u_iY)\Big].
\]
Factorization gives the inverse as a map of sets. Since the domain is compact and the target Hausdorff, this is a homeomorphism. Requiring the polynomial to vanish at \(p\) gives one linear equation on its coefficients. Thus the configurations containing \(p\) form a hyperplane \(H_p\). For distinct \(p_1,\ldots,p_j\), their intersection is the space of the \(n-j\) remaining roots, a copy of \(\CP^{n-j}\). At \(j=n\) the intersection is one positively oriented point.

Let \(\omega\in H^2(\CP^n;\Z)\) be Poincar\'e dual to \(H_p\). A projective line \(\ell\) is obtained by fixing \(n-1\) roots and letting the last one move. In the complex orientation,
\begin{equation}\label{eq:unit-intersection}
 H^\bullet(\CP^n;\Z)=\Z[\omega]/(\omega^{n+1}),\qquad
 \int_\ell\omega=1,\qquad \int_{\CP^n}\omega^n=1.
\end{equation}
The last integral is a self-intersection because the \(n\) hyperplanes represent the same homology class.

\subsection{The two-form code}
Set \(q=2\) in Eq.~\eqref{eq:field-complex} and take an ordered triangulation \(X\) of \(\CP^n\). Each triangle \(f\) carries a qubit with \(Z_f=(-1)^{\hat a(f)}\) by Eq.~\eqref{eq:field-pauli}. The stabilizers at an edge \(e\) and a tetrahedron \(t\) are
\[
 A_e=\prod_{f\supset e}X_f,\qquad B_t=\prod_{f\subset\partial t} Z_f .
\]
The tetrahedron checks enforce flatness by requiring \(a\) to be a \(2\)-cocycle, \(da=0\). For the edge checks, Eq.~\eqref{eq:field-shift} gives \(A_e\ket a=\ket{a+d\bar{e}}\). Fix an integral cocycle \(\widetilde\omega\) for \(\omega\). The normalized states and one choice of logical Paulis are
\begin{align*}
 \ket b_L&=|B^2|^{-1/2}\sum_{\lambda\in B^2(X;\Z_2)}
       \ket{b\widetilde\omega+\lambda\bmod 2},\qquad b=0,1,\\
 \Zb&=(-1)^{\int_\ell\hat a},\qquad
 \Xb=\prod_f X_f^{\widetilde\omega(f)\bmod 2}.
\end{align*}
Here \(B^2=\im d^1\) and a cellular cycle represents \(\ell\). The pairing in Eq.~\eqref{eq:unit-intersection} gives the anticommutation sign. The two orbits correspond to \(b=0,1\). A logical phase gate assigns a phase to each orbit.

\subsection{Refining the cup power}
For an even-degree cocycle \(u\) modulo \(2^j\), choose an integral cochain lift \(\widetilde u\). The Pontryagin square in our convention is~\cite{hkz}
\begin{equation}\label{eq:pontryagin-square}
 P(u)=\widetilde u\cup\widetilde u+
       \widetilde u\cupone d\widetilde u \pmod{2^{j+1}} .
\end{equation}
The cup uses the front and back faces meeting at one vertex. For cochains of degrees \(p,q\), the cup-one convention is
\begin{align*}
 (\alpha\cupone\beta)(v_0\ldots v_{p+q-1})
 &=\sum_{i=0}^{p-1}(-1)^{(p-i)(q+1)}
 \alpha(v_0\ldots v_i v_{i+q}\ldots v_{p+q-1})\\[-2pt]
 &\hspace{30mm}\cdot\beta(v_i\ldots v_{i+q}).
\end{align*}
The cup-one identity gives a cocycle modulo \(2^{j+1}\) whose cohomology class is independent of the lift and the representative. The correction in Eq.~\eqref{eq:pontryagin-square} accounts for the integer coboundary, a multiple of \(2^j\). If the class lifts to an integral cocycle, we may choose that lift and its differential vanishes. Iteration therefore gives
\[
 \fP_k=P^{\circ k}:H^2(X;\Z_2)\longrightarrow H^{2^{k+1}}(X;\Z_{2^{k+1}}),
 \qquad \fP_k([\widetilde a\bmod2])=[\widetilde a^{\,2^k}\bmod 2^{k+1}]
\]
for \(d\widetilde a=0\), with \(\fP_0=\mathrm{id}\). Superscripts on cochains denote cup powers here.

For \(n=2^k\), Eqs.~\eqref{eq:unit-intersection} and~\eqref{eq:pontryagin-square} imply
\begin{equation}\label{eq:cp-gate}
 \exp\!\left(\frac{2\pi i}{2^{k+1}}\int_{\CP^{2^k}}\fP_k(\hat a)\right)\ket b_L
 =\exp\!\left(\frac{2\pi i\,b^{2^k}}{2^{k+1}}\right)\ket b_L
 =\Rb_{k+1}\ket b_L .
\end{equation}
\subsection{Projective qLDPC codes}\label{sec:projective-criterion}
The defining feature of projective space for our purposes is the nonzero self-intersection of a single class. For example, \(n\) generic hyperplanes in \(\CP^n\) represent the same class \(\omega\) and \(\int_{\CP^n}\omega^n=1\). We distinguish this property of a code from the choice of a logical gate that exploits it.

\paragraph{Definition (projective qLDPC code).}
Let \(\mathcal L=V/B\) be the binary space of logical computational labels, where \(V\) consists of the legal words and \(B\) is generated by the \(X\) checks. We call a binary CSS qLDPC code \emph{projective} if its cochain description admits a local intersection pairing \(\mathcal I:\mathcal L^{\times k}\to\F_2\), multilinear for some \(k\ge2\), with
\[
                  \mathcal I(v,\ldots,v)=1
                  \quad\text{for some }v\in\mathcal L .
\]
Changing any representative by a coboundary must leave the pairing unchanged. Locality means that the pairing on representatives is computed by summing terms of bounded support and bounded participation at fixed \(k\), with a fixed normalization of the sum if needed. We illustrate this definition first with a cup product and then with a cohomological phase.

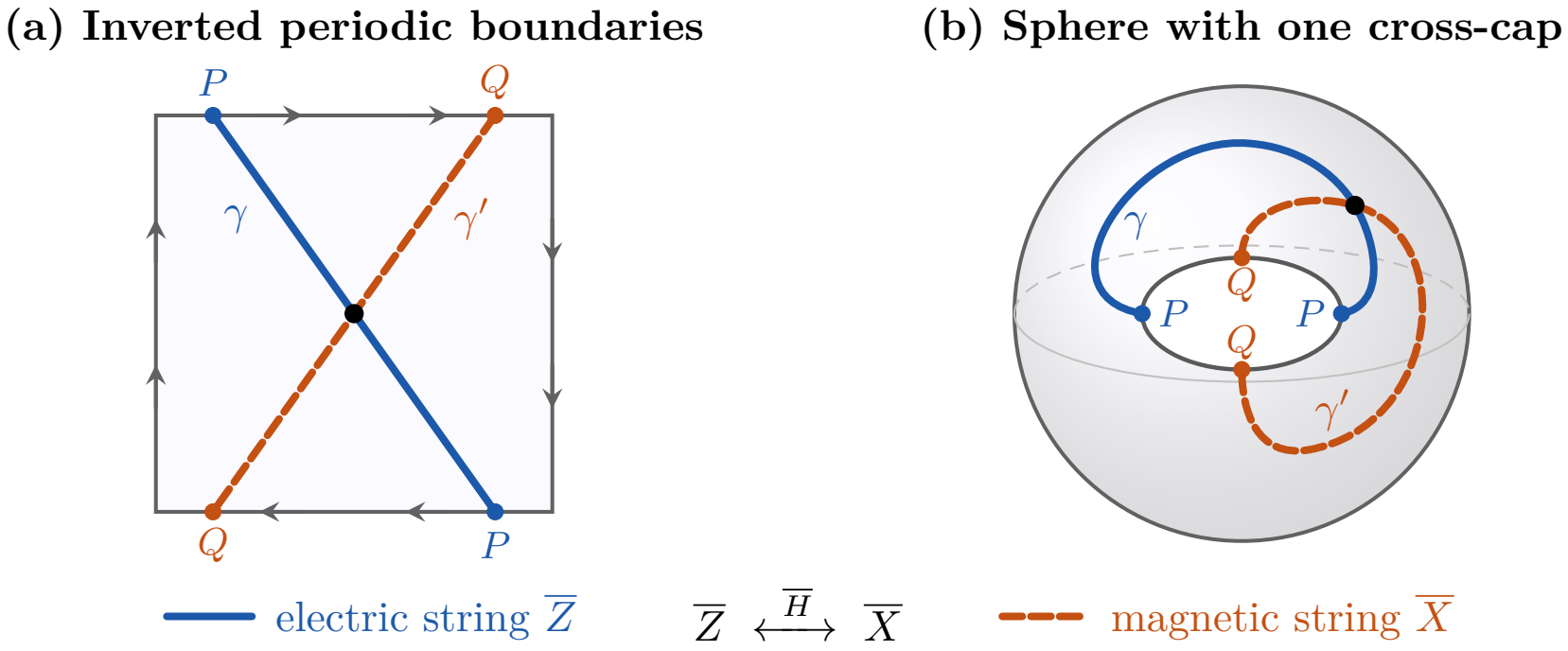
\begin{figure}[!htb]
\centering
\begin{tikzpicture}[scale=.85,transform shape,x=1cm,y=1cm,>=stealth,font=\small,
 edge/.style={draw=black!62,line width=.75pt},
 eline/.style={draw=eink,line width=1.5pt,line cap=round},
 mline/.style={draw=mink,line width=1.5pt,dash pattern=on 4pt off 1.7pt,line cap=round},
 dot/.style={circle,inner sep=0pt,minimum size=4.5pt,fill=black},
 tag/.style={font=\footnotesize,inner sep=2pt}]
\definecolor{eink}{HTML}{1D59AA}
\definecolor{mink}{HTML}{C45012}
\begin{scope}
 \node[font=\bfseries\small] at (0,2.34) {(a) Inverted periodic boundaries};
 \draw[edge,fill=blue!2] (-1.63,-1.63) rectangle (1.63,1.63);
 \foreach \s in {-1,1}{
   \foreach \d in {-.60,.60}{
    \draw[edge,->] (\d-.18*\s,1.63*\s)--(\d+.18*\s,1.63*\s);
    \draw[edge,->] (1.63*\s,\d+.18*\s)--(1.63*\s,\d-.18*\s);
   }
 }
 \draw[eline] (-1.16,1.63)--(1.16,-1.63);
 \draw[mline] (1.16,1.63)--(-1.16,-1.63);
 \foreach \s in {-1,1}{
  \fill[eink] (-1.16*\s,1.63*\s) circle (2pt);
  \node[tag,text=eink] at (-1.16*\s,1.9*\s) {\(P\)};
  \fill[mink] (1.16*\s,1.63*\s) circle (2pt);
  \node[tag,text=mink] at (1.16*\s,1.9*\s) {\(Q\)};
 }
 \node[dot] at (0,0) {};
 \node[text=eink] at (-.97,.78) {\(\gamma\)};
 \node[text=mink] at (.97,.78) {\(\gamma'\)};
\end{scope}
\begin{scope}[xshift=7.3cm]
 \node[font=\bfseries\small] at (0,2.34) {(b) Sphere with one cross-cap};
 \shade[ball color=blue!8!white,opacity=.23] (0,0) circle (1.87);
 \draw[edge] (0,0) circle (1.87);
 \draw[black!25,densely dashed] (-1.87,0) arc[start angle=180,end angle=0,x radius=1.87,y radius=.56];
 \draw[black!24] (-1.87,0) arc[start angle=180,end angle=360,x radius=1.87,y radius=.56];
 \filldraw[fill=white,draw=black!65,line width=.85pt] (0,0) ellipse (.82 and .46);
 \draw[eline] (-.82,0) .. controls (-1.73,.16) and (-.88,1.48) .. (.06,1.4)
  .. controls (.46,1.37) and (.77,1.16) .. (.93,.89)
  .. controls (1.12,.57) and (1.19,.07) .. (.82,0);
 \draw[mline] (0,.46) .. controls (0,.87) and (.51,1.01) .. (.93,.89)
  .. controls (1.8,.64) and (1.63,-.93) .. (.55,-1.12)
  .. controls (.12,-1.19) and (0,-.8) .. (0,-.46);
 \node[dot] at (.93,.89) {};
 \foreach \s in {-1,1}{
  \fill[eink] (.82*\s,0) circle (2pt);
  \node[tag,text=eink] at (.56*\s,0) {\(P\)};
  \fill[mink] (0,.46*\s) circle (2pt);
  \node[tag,text=mink] at (0,.24*\s) {\(Q\)};
 }
 \node[text=eink] at (-.87,.72) {\(\gamma\)};
 \node[text=mink] at (.75,-.79) {\(\gamma'\)};
\end{scope}
\draw[eline] (-1.54,-2.49)--(-.84,-2.49);
\node[anchor=west,text=eink] at (-.78,-2.49) {electric string \(\Zb\)};
\node at (3.65,-2.45) {\(\Zb\ \xleftrightarrow{\ \overline H\ }\ \Xb\)};
\draw[mline] (5.33,-2.49)--(6.03,-2.49);
\node[anchor=west,text=mink] at (6.09,-2.49) {magnetic string \(\Xb\)};
\end{tikzpicture}
\caption{Self-intersection on \(\mathbb{RP}^2\), following Ref.~\cite{crosscap}. (a) The arrows indicate the antipodal gluing of opposite sides, \((x,y)\sim(-x,-y)\) on the boundary of the centered square. (b) The \emph{cross-cap} is shown as the central white disk. To form it, remove the disk from the sphere and identify antipodal points on its rim. In each drawing the two points marked \(P\) coincide in the quotient, as do the two marked \(Q\). The resulting closed strings represent the same nonzero homology class and cross once at the black dot.}
\label{fig:rp-pairing}
\end{figure}

\paragraph{The real projective plane.}
The surface code on \(\mathbb{RP}^2\) with bounded local incidence gives a two-dimensional example~\cite{crosscap}. It encodes one qubit since \(H^1(\mathbb{RP}^2;\F_2)=\F_2\). For its nonzero class \(u\), the cup product gives
\[
 \mathcal I(u,u)=\langle u\cup u,[\mathbb{RP}^2]_2\rangle
       =\gamma\cdot\gamma'=1\pmod 2 ,
\]
where \([\mathbb{RP}^2]_2\) is the mod-two fundamental class. The loop \(\gamma\) dual to \(u\) is one-sided. Its neighborhood is a M\"obius band, so a transverse perturbation \(\gamma'\) crosses \(\gamma\) an odd number of times (Fig.~\ref{fig:rp-pairing}). This cup square establishes projectivity of the code.

An electric string \(\Zb\) and a magnetic string \(\Xb\) can thus follow the same homology class and still anticommute. The electric--magnetic duality \(e\leftrightarrow m\) exchanges the two logical Paulis, giving a Hadamard up to a Pauli correction. On the ordinary torus the two strings of a conjugate Pauli pair run along different cycles. On \(\mathbb{RP}^2\) the duality preserves the cycle, so it needs no spatial reflection or fold to exchange the strings.

Kobayashi and Zhu~\cite[Sec.~III.2]{crosscap} realize this symmetry by a constant-depth local circuit on a torus with one cross-cap. It acts as \(\overline H\Zb\) on the cross-cap qubit, so a Pauli correction suffices to obtain \(\overline H\). Locality here refers to the intrinsic geometry. In a planar layout the cross-cap can require long-range couplings, which can be made local by folding into two layers.

\paragraph{Magic state cultivation.}
The logical Hadamard gate realized by Kobayashi and Zhu~\cite{crosscap} on the cross-cap qubit is Clifford conjugate to \(H_{XY}=(X+Y)/\sqrt{2}\), whose \(+1\) eigenstate is \(T\ket{+}\). In their magic state cultivation protocol on \(\mathbb{RP}^2\), Chen, Chen, Lu and Pan~\cite{rpchen} store the logical qubit in a projective-plane code and temporarily switch to a self-dual CSS code to measure the logical \(H_{XY}\). Claes~\cite{rpclaes} adapted ideas from this protocol to the planar surface code, and Sahay et al.~\cite{rpsahay} used a fold-transversal Hadamard check. Wang and Gu~\cite{rpmagna} simulated the cultivation stage of the projective-plane protocol at distances three and five.

\paragraph{A phase refinement of self-intersection.}
In the arithmetic construction we require additional structure. We call a code \emph{projective at level \(h\)} if it admits a local cohomological phase of the form~\eqref{eq:master-gate} with exponent \(F:\mathcal L\to\Z/2^h\), \(h\ge2\), satisfying
\[
 F(0)=0,\qquad
 \Delta_{v_1}\cdots\Delta_{v_{h+1}}F(x)=0
 \quad\text{for all }x,v_i\in\mathcal L,\qquad
 \Delta_v^h F(0)\ne0\quad\text{for some }v\in\mathcal L .
\]
Here \(\Delta_v F(x)=F(x+v)-F(x)\), and we remove a global phase to set \(F(0)=0\). Locality means that the exponent on representatives is a sum of terms of bounded support and bounded participation at fixed \(h\). The sum must be unchanged modulo \(2^h\) under addition of any boundary.

The last condition is the self-intersection test. In fact, the normalized tensor
\[
 \mathcal I_F(v_1,\ldots,v_h)=2^{1-h}\Delta_{v_1}\cdots\Delta_{v_h}F(0)\pmod2
\]
is a symmetric multilinear form over \(\F_2\). Indeed, the differences commute, and \(\Delta_{u+v}=\Delta_u+\Delta_v+\Delta_u\Delta_v\) gives additivity in each argument since every difference of order \(h+1\) vanishes. Its values before division have order at most two. Since \(2v=0\), \(\Delta_v^2=-2\Delta_v\), and consequently \(\mathcal I_F(v,\ldots,v)=F(v)\bmod2\). Thus one can test self-intersection by looking for a single class with odd exponent. A nonzero mixed intersection alone does not suffice.

For a phase exponent \(F(x)=\sum_s a_s x_s\bmod2^h\) on binary representatives, the same identity on each site gives
\[
 \mathcal I_F(v_1,\ldots,v_h)=\sum_s(a_s\bmod2)\prod_{\nu=1}^h(v_\nu)_s .
\]
On \(\CP^{2^{h-1}}\) the Pontryagin power evaluates the repeated hyperplane class. The symmetric product codes of Ref.~\cite{companion} retain that geometric construction. In the arithmetic construction of Sec.~\ref{sec:paired}, we pair two degree-\(h\) cocycles associated with distinct arithmetic backgrounds to obtain a degree-\(2h\) operation on a single dynamical two-form gauge field (operator-valued 2-cocycle). The common feature is the diagonal value of \(\mathcal I_F\). We do not assume a symmetric-product presentation of the arithmetic quotient or an identification of the two cohomology operations.

\section{Sheaf codes and the multiplication property}\label{sec:sheaf}
On \(\CP^n\), integrating a coboundary over the fundamental cycle gives zero. On the cubical complexes used below, many top-dimensional cubes can meet at a single codimension-one face. The corresponding cancellation then depends on which values the field can take on the incident top-dimensional cubes. A sheaf specifies these allowed values and the maps that compare them. We introduce only the structure needed to define the CSS code and to test the phase locally.

\subsection{Stalks, cochains and checks}
We follow the convention of Ref.~\cite{sheafref}. Let \(X(i)\) be the set of \(i\)-cells of a finite regular cell complex, and write \(\sigma\preceq\tau\) for face containment. A sheaf \(\cF\) over \(\F_q\) assigns a stalk \(V_\sigma=\F_q^{m(\sigma)}\) to \(\sigma\) and a \emph{co-restriction}
\(\cF_{\sigma\tau}:V_\sigma\to V_\tau\) to each incidence. Identity maps and composition along flags are required. In dual bases the restriction in the opposite direction is \(\bar\cF_{\sigma\tau}=\cF_{\sigma\tau}^{\mathsf T}\). A restriction of a polynomial to a smaller set of arguments realizes the forward co-restriction in this convention.

Choose an orientation for each cell. The \emph{oriented incidence number}
\([\tau:\sigma]\) is the coefficient of \(\sigma\) in the integral cellular boundary
\(\partial\tau=\sum_{\sigma}[\tau:\sigma]\,\sigma\).
For a codimension-one face \(\sigma\) of \(\tau\), it is \(+1\) if the induced
boundary orientation agrees with the chosen orientation of \(\sigma\) and
\(-1\) if they disagree. It is zero otherwise.
The cochains, coboundary and dual chains are
\begin{align}
 C^i(X,\cF)&=\bigoplus_{\sigma\in X(i)}V_\sigma,\qquad
 C_i(X,\cF)=C^i(X,\cF)^*,\nonumber\\
 (d^i a)(\tau)&=\sum_{\sigma\prec\tau,\ \dim\sigma=i}
   [\tau:\sigma]\,\cF_{\sigma\tau}a(\sigma),\qquad
 \partial_{i+1}=(d^i)^{\mathsf T} .\label{eq:local-d}
\end{align}
In characteristic two the two signs coincide. We retain them when evaluating phases modulo \(2^h\) for \(h\ge2\). The two-step maps through a codimension-two face agree by composition, so \(d^{i+1}d^i=0\). With \(Z^i=\ker d^i\), \(B^i=\im d^{i-1}\), the quotient \(H^i=Z^i/B^i\) pairs perfectly with \(H_i=\ker\partial_i/\im\partial_{i+1}\). Indeed the annihilator of \(B^i\) is \(\ker\partial_i\), and the annihilator of \(Z^i\) is \(\im\partial_{i+1}\).

For \(q=2^u\) let \(\Tr=\Tr_{\F_q/\F_2}\) in this subsection. On the basis \(\ket y\), \(y\in\F_q\), put
\[
 X(\epsilon)\ket y=\ket{y+\epsilon},\qquad
 Z(\vartheta)\ket y=(-1)^{\Tr(\vartheta y)}\ket y .
\]
Expanding the shift in a binary field basis and the phase in its trace-dual basis realizes these Paulis on \(u\) qubits. In degree \(i\) the sheaf CSS code has one field symbol per stalk component. Its stabilizers act by
\[
 A(\chi)\ket a=\ket{a+d\chi},\qquad
 B(z)\ket a=(-1)^{\Tr\langle da,z\rangle}\ket a,\qquad
 \chi\in C^{i-1},\quad z\in C_{i+1}.
\]
Their commutation follows from Eq.~\eqref{eq:local-d}. After binary expansion the check matrices are \(H_X^{\mathsf T}=d^{i-1}\) and \(H_Z=d^i\), and \(K=u\dim_{\F_q}H^i\). The \(X\)- and \(Z\)-distances minimize binary weight over nonzero classes in \(H^i\) and \(H_i\), respectively. In a filtered sheaf with only binary-linear transition maps we apply these statements over \(\F_2\) from the outset. Bounded incidence and bounded binary stalk dimension control both check weight and qubit participation.

\subsection{Views and local codes}
For a pure \(D\)-complex with scalar top stalks write \(\St(\sigma)=\{T\in X(D):\sigma\preceq T\}\). The image of the stalk in its star is its local code,
\begin{equation}\label{eq:stalk-code}
 \sC_\sigma=\{(\cF_{\sigma T}s)_{T\in\St(\sigma)}:s\in V_\sigma\}.
\end{equation}
With injective evaluation the stalk can be identified with this code. The view of a cochain in \(T\) is \(a_T(\sigma)=\cF_{\sigma T}a(\sigma)\). Composition gives \((da)_T=d(a_T)\). Thus each top-dimensional cell carries an ordinary cochain, and the values of that cochain across top-dimensional cells obey Eq.~\eqref{eq:stalk-code}. For higher-rank top stalks use a vector-valued view in a common frame for each top-dimensional cell.

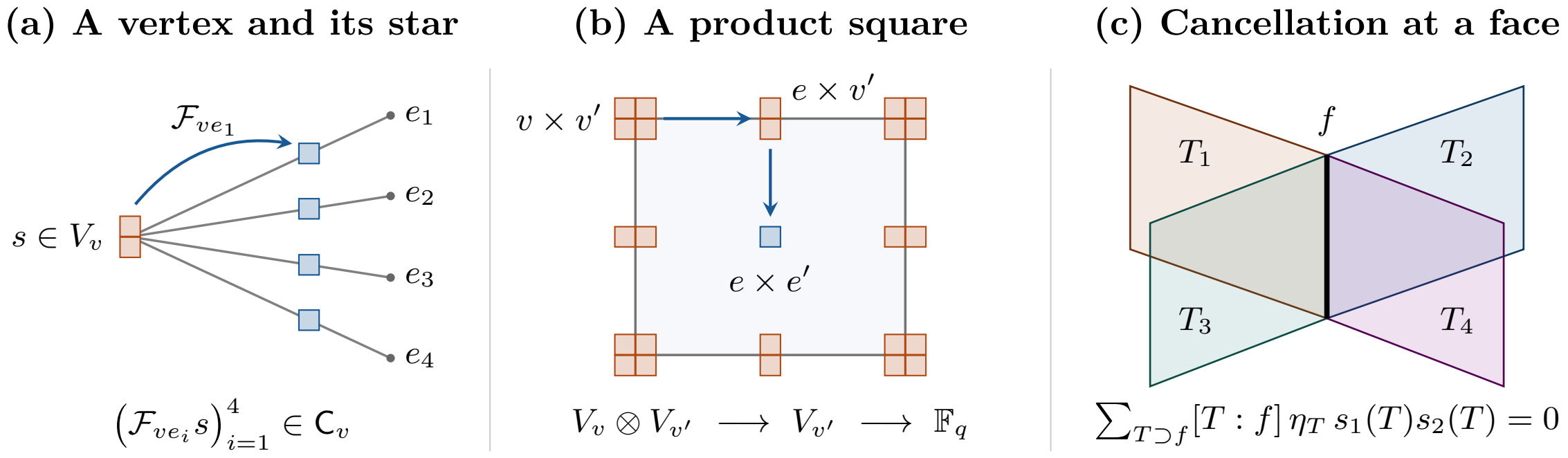
\begin{figure}[!tb]
\centering
\begin{tikzpicture}[x=1cm,y=1cm,font=\footnotesize,>=stealth,
 heading/.style={font=\small\bfseries,inner sep=1pt},
 vec/.style={draw=stOrange,fill=stOrange!22,minimum size=5.5pt,inner sep=0pt},
 scal/.style={draw=stBlue,fill=stBlue!24,minimum size=5.5pt,inner sep=0pt},
 link/.style={draw=black!50,line width=.65pt},
 map/.style={->,draw=stBlue,line width=.8pt}]
\definecolor{stBlue}{HTML}{185894}
\definecolor{stOrange}{HTML}{B04B15}
\definecolor{stGreen}{HTML}{107567}
\begin{scope}
 \node[heading] at (0,2.02) {(a) A vertex and its star};
 \foreach \j/\y in {1/1.16,2/.39,3/-.39,4/-1.16}{
   \draw[link] (-.97,0)--(1.52,\y);
   \fill[black!60] (1.52,\y) circle (1.15pt);
   \node[scal] at (.74,.687*\y) {};
   \node[anchor=west,inner sep=2pt] at (1.58,\y) {\(e_{\j}\)};
 }
 \foreach \k in {-.1,.1} \node[vec] at (-.97,\k) {};
 \node[anchor=east,inner sep=1pt] at (-1.17,0) {\(s\in V_v\)};
 \draw[map] (-.92,.31) to[bend left=29] node[above,inner sep=4pt] {\(\cF_{ve_1}\)} (.58,.89);
 \node at (0,-1.79) {\(\bigl(\cF_{ve_i}s\bigr)_{i=1}^4\in\sC_v\)};
\end{scope}
\draw[black!19] (2.47,-2.05)--(2.47,1.61);
\begin{scope}[xshift=5.15cm]
 \node[heading] at (0,2.02) {(b) A product square};
 \path[draw=black!55,fill=stBlue!4,line width=.65pt] (-1.29,-1.13) rectangle (1.29,1.13);
 \foreach \x in {-1.29,1.29}{
   \foreach \y in {-1.13,1.13}{
    \foreach \i in {-.1,.1} \foreach \j in {-.1,.1}
       \node[vec] at (\x+\i,\y+\j) {};
   }
   \foreach \i in {-.1,.1} \node[vec] at (\x+\i,0) {};
 }
 \foreach \y in {-1.13,1.13}
    \foreach \j in {-.1,.1} \node[vec] at (0,\y+\j) {};
 \node[scal] at (0,0) {};
 \draw[map] (-1.02,1.13)--(-.18,1.13);
 \draw[map] (0,.84)--(0,.19);
 \node[anchor=east,inner sep=1pt] at (-1.56,1.13) {\(v\times v'\)};
 \node[anchor=west,inner sep=1pt] at (.16,1.42) {\(e\times v'\)};
 \node[inner sep=1pt] at (0,-.41) {\(e\times e'\)};
 \node at (0,-1.79) {\(V_v\otimes V_{v'}\ \longrightarrow\ V_{v'}\ \longrightarrow\ \F_q\)};
\end{scope}
\draw[black!19] (7.83,-2.05)--(7.83,1.61);
\begin{scope}[xshift=10.47cm]
 \node[heading] at (0,2.02) {(c) Cancellation at a face};
 \foreach \x/\y/\col in {-1.88/.66/stOrange,1.88/.66/stBlue,-1.69/-.65/stGreen,1.69/-.65/violet}{
  \path[draw=\col!65!black,fill=\col,fill opacity=.12,line width=.5pt]
   (0,.78)--(\x,.78+\y)--(\x,-.78+\y)--(0,-.78)--cycle;
 }
 \draw[black,line width=1.45pt] (0,-.78)--(0,.78);
 \node[above,inner sep=5pt] at (0,.78) {\(f\)};
 \foreach \j/\x/\y in {1/-1.25/.80,2/1.25/.80,3/-1.25/-.8,4/1.25/-.8}
  \node at (\x,\y) {\(T_{\j}\)};
 \node at (0,-1.79) {\(\sum_{T\supset f}[T:f]\,\eta_T\,s_1(T)s_2(T)=0\)};
\end{scope}
\end{tikzpicture}
\caption{Sheaves and stalk codes, adapted from Fig.~10 of Ref.~\cite{companion}.
(a) Each orange box represents one coordinate of the vertex stalk. Co-restriction
sends \(s\in V_v\) to a scalar on each incident edge (blue boxes).
Together these scalars form a word of the local code \(\sC_v\).
(b) For two graphs with two-dimensional vertex stalks and scalar edge
stalks, the arrows show co-restriction from a vertex to an edge and then to the square.
The stalk dimensions along this path are \(4,2,1\).
(c) Four top cells share the face \(f\). For local codewords
\(s_1\in\sC_f^{(1)}\) and \(s_2\in\sC_f^{(2)}\), the signed integration
weights cancel the contributions of their coordinatewise product.}
\label{fig:sheaf-stalks}
\end{figure}

Figure~\ref{fig:sheaf-stalks}(a) illustrates Eq.~\eqref{eq:stalk-code} at a graph vertex.
On a product of two graphs the stalk at \(\sigma\times\sigma'\) is
\(V_\sigma\otimes V_{\sigma'}\), and co-restrictions act factor by factor
[Fig.~\ref{fig:sheaf-stalks}(b)].

\subsection{Products and integration cycles}\label{sec:sheaf-products}
The Alexander--Whitney cup product splits an ordered simplex
\(\sigma=[v_0,\ldots,v_{p+r}]\) at the vertex \(v_p\). Write
\(\sigma_F=[v_0,\ldots,v_p]\) and \(\sigma_B=[v_p,\ldots,v_{p+r}]\)
for the front and back faces. For \(a\in C^p(X,\cF)\) and \(b\in C^r(X,\mathcal G)\),
a compatible family of stalk pairings \(\mu_\sigma:\cF_\sigma\otimes\mathcal G_\sigma\to\mathcal H_\sigma\)
gives
\begin{equation}\tag{\ref*{eq:stalk-code}a}\label{eq:sheaf-aw}
 (a\cup_\mu b)(\sigma)=
 \mu_\sigma\!\left(
   \cF_{\sigma_F\sigma}a(\sigma_F)\otimes
   \mathcal G_{\sigma_B\sigma}b(\sigma_B)\right).
\end{equation}
Here compatibility means that the pairings commute with co-restriction. Thus we first bring both values into the stalks over \(\sigma\) and then pair them. For scalar views in a common top-cell frame \(T\), multiplication gives the familiar formula
\[
 (a\cup b)_T(v_0\cdots v_{p+r})
 =a_T(v_0\cdots v_p)b_T(v_p\cdots v_{p+r}).
\]
For example, two twisted one-cochains on \([v_0,v_1,v_2]\) give the two-form
\[
 (a\cup_\mu b)_{012}
 =\mu_{v_0}\!\left(a_{01}\otimes T^{\mathcal G}_{0\leftarrow1}b_{12}\right)
\]
in the initial-vertex convention for local systems. Here parallel transport along \(e=[v_0,v_1]\)
brings \(b_{12}\) into the same frame as \(a_{01}\). Since the co-restriction
maps of a local system are isomorphisms, we have
\[
 T^{\mathcal G}_{0\leftarrow1}
 =\bigl(\mathcal G_{v_0 e}\bigr)^{-1}\circ\mathcal G_{v_1 e}
 \colon \mathcal G_{v_1}\longrightarrow\mathcal G_{v_0}.
\]
We first map \(b_{12}\) from the stalk at \(v_1\) to the edge stalk
\(\mathcal G_e\), then invert the co-restriction from \(v_0\) to \(e\).
For a general sheaf this inverse need not exist, so Eq.~\eqref{eq:sheaf-aw}
uses only forward co-restrictions to the common simplex.

Around a codimension-one face \(f\), each restricted face value comes from \(V_f\) by composition. Write \(\sC_f^{(1)}\star\sC_f^{(2)}\) for the span of coordinatewise products of the two stalk codes. Write \(\eta_T\) for the weight of the integration cycle \(\eta\) on a top-dimensional cell \(T\). A sufficient multiplication condition for a top-degree phase is
\begin{equation}\tag{\ref*{eq:stalk-code}b}\label{eq:mult-condition}
 (\,[T:f]\eta_T\,)_{T\supset f}\ \in\
       (\sC_f^{(1)}\star\sC_f^{(2)})^\perp
       \quad\text{for every codimension-one face } f.
\end{equation}
For closed inputs, replacing \(a\) by \(a+d\chi\) changes the cup by \(d(\chi\cup b)\). Equation~\eqref{eq:mult-condition} makes the terms at each codimension-one face cancel, as in Fig.~\ref{fig:sheaf-stalks}(c). The Leibniz rule gives the same conclusion for the second input. Replacing the two local spaces by a list of local spaces proves the corresponding multilinear statement.

For a phase exponent modulo \(2^j\), cancellation must hold modulo \(2^j\).
Write \(q=2^u\), \(\cW_j=\GR(2^j,u)=\W_j(\F_q)\) for the unramified ring
with residue field \(\F_q\), and \(\Tr_{\cW_j/\Z_{2^j}}\) for the ring trace.
For \(z\in\F_q\), the \emph{Teichm\"uller lift} \([z]\) is the unique element
of \(\cW_j\) satisfying
\[
 [z]\bmod 2=z,\qquad [z]^q=[z].
\]
In Witt coordinates, \([z]=(z,0,\ldots,0)\). The lift preserves multiplication,
\([zw]=[z][w]\), but for \(j>1\) it does not preserve addition. For example,
\([1]+[1]=2\) whereas \([1+1]=[0]=0\). Thus binary orthogonality alone
does not guarantee cancellation modulo eight.

\paragraph{Cochain homotopy on \(X\times[0,1]\).}\label{par:homotopy}
Let \(I=[0,1]\), pull the coefficient sheaf back to \(X\times I\), and let \(i_0,i_1\) be the endpoint inclusions. The degree-\(-1\) operator \(K\) given by
\[
 (Kc)(\sigma)=(-1)^{\dim\sigma}c(\sigma\times I)
 \qquad\text{satisfies}\qquad
 i_1^*-i_0^*=dK+Kd
\]
by the product boundary formula. Thus \(K\) is a cochain homotopy between the endpoint restrictions. For a binary two-cocycle \(a\) and a one-cochain \(\lambda\), define \(\widetilde a\) by
\[
 i_0^*\widetilde a=a,\qquad i_1^*\widetilde a=a+d\lambda,\qquad
 \widetilde a(e\times I)=\lambda(e)
\]
on each edge \(e\). This is a cocycle since on each two-cell \(\sigma\) the difference of the endpoint values is \(d\lambda(\sigma)\), cancelling the side contribution. The interval is used only to compare representatives.

\begin{lemma}[Cancellation on codimension-one faces for a lifted phase]\label{lem:face-test}
Suppose a local \(D\)-cocycle \(\Omega\) on flat data extends to the interpolating cocycles on \(T\times I\) in the local frame of each top-dimensional cell \(T\). Let \(\mathcal L_f\) be the \(\cW_j\)-span of the vectors of side integrals on \(f\times[0,1]\) over all admissible gauge changes, in the frames of the incident top-dimensional cells. If
\[
 \sum_{T\supset f}[T:f]\eta_T V_T=0\quad\text{in }\cW_j
 \qquad(V\in\mathcal L_f)
\]
for every codimension-one face, then integrating \(\Omega\) against \(\eta\) and applying any \(\Z_{2^j}\)-linear scalar output gives a well-defined logical exponent.
\end{lemma}
\begin{proof}
Let \(a_0=a\) and \(a_1=a+d\lambda\) be two representatives of the same class. We work in \(R=\cW_j\) until the final scalar projection. Orient each cell of \(X\) and orient \(I\) from \(0\) to \(1\). Write \([T:f]\) for the coefficient of \(f\) in \(\partial T\). In the local frame of \(T\), put
\[
 A_T(a_b)=\langle\Omega_T((a_b)_T),T\rangle,\qquad
 \Phi(a_b)=\sum_{T\in X(D)}\eta_T A_T(a_b),\qquad b=0,1.
\]
Here \((a_b)_T\) denotes the view in \(T\). Since the view commutes with \(d\), the difference of the two views is \(d\lambda_T\).

Let \(\widetilde a_T\) be the interpolating field on \(T\times I\) and set \(\omega_T=\Omega_T(\widetilde a_T)\). To see flatness explicitly, for binary input of degree \(p\) put \(\widetilde a_T(e\times I)=\lambda_T(e)\) on each \((p-1)\)-cell \(e\). On each \(p\)-cell \(\sigma\) in \(T\) we have, in the binary input space,
\[
 (d\widetilde a_T)(\sigma\times I)
 =\lambda_T(\partial\sigma)+(a_1)_T(\sigma)-(a_0)_T(\sigma)
 =2(d\lambda_T)(\sigma)=0 .
\]
On the two ends flatness follows from \(da_b=0\). Thus \(d\omega_T=0\) by the local cocycle hypothesis, and \(i_b^*\omega_T=\Omega_T((a_b)_T)\) by restriction.

We now retain all orientation signs, since the output takes values in \(R\). For each incidence \(f\prec T\) of codimension one define
\[
 V_{f,T}=\langle\omega_T,f\times I\rangle,\qquad
 V_f=(V_{f,T})_{T\supset f}.
\]
The product boundary formula gives
\[
 \partial(T\times I)=
 \sum_{f\prec T}[T:f](f\times I)
 +(-1)^D\bigl(T\times\{1\}-T\times\{0\}\bigr).
\]
If the product is subdivided, we evaluate on the signed sum of its top simplices. Each internal face occurs twice with opposite signs, leaving precisely this boundary. Hence
\begin{align*}
 0&=\langle d\omega_T,T\times I\rangle
   =\langle\omega_T,\partial(T\times I)\rangle\\
  &=\sum_{f\prec T}[T:f]V_{f,T}
    +(-1)^D\bigl(A_T(a_1)-A_T(a_0)\bigr).
\end{align*}
Equivalently, \(A_T(a_1)-A_T(a_0)=\langle dK\omega_T,T\rangle\), since
\((K\omega_T)(f)=(-1)^{D-1}V_{f,T}\).

The entries of \(V_f\) may differ between incident cells. They arise from the same change \(a\mapsto a+d\lambda\), so the entire vector belongs to \(\mathcal L_f\) by definition. Regrouping the weighted sum by faces gives
\begin{align*}
 \Phi(a_1)-\Phi(a_0)
 &=(-1)^{D-1}\sum_{T\in X(D)}\eta_T
                  \sum_{f\prec T}[T:f]V_{f,T}\\
 &=(-1)^{D-1}\sum_{f\in X(D-1)}
       \underbrace{\sum_{T\supset f}[T:f]\eta_T V_{f,T}}_{=\,0\ \text{by the hypothesis on }\mathcal L_f}
 =0\quad\text{in }R .
\end{align*}
For any \(\Z_{2^j}\)-linear map \(\ell:R\to\Z_{2^j}\), the exponent \(F=\ell\circ\Phi\) therefore satisfies
\[
 F(a+d\lambda)-F(a)=\ell\bigl(\Phi(a_1)-\Phi(a_0)\bigr)=0\pmod{2^j}.
\]
Thus \(F\) is constant on each logical coset and defines a function of the cohomology class \([a]\).
\end{proof}

For the arithmetic construction we bound \(\mathcal L_f\) by a homogeneous polynomial evaluation space. Equation~\eqref{eq:h-face} annihilates this entire space. Section~\ref{sec:h-orbit} converts the resulting weighted parity sums into a physical layer and bounds the effect of the parity registers on both distances.

\section[From independent logical phase parities to addressable transversal gates]{From independent logical phase parities\\to addressable transversal gates}\label{sec:action}
A transversal diagonal operator can single out one logical bit through the parity of its phase exponent even when the higher digits depend on all the other bits. Theorem~\ref{th:finite-h} shows how to turn \(M\) independent phase parities into \(M\) groups of protected qubits with individually addressable rotations and controlled rotations. The reduction applies to any binary CSS code with these parities and preserves both distances. Proposition~\ref{pr:norm} gives a criterion for obtaining the independent parities from the translates of a single operator. We verify this criterion on the arithmetic covers in Sec.~\ref{sec:h-orbit}.

To pass from the cohomological description to physical gates, we choose binary bases in the stalks. We write \(\delta^i=d^i\) for the coboundary in these bases and reserve \(d_X,d_Z\) for the two distances.

\paragraph{Code parameters and distances.}
Choose binary vector spaces \(B\subseteq V\subseteq\F_2^n\). Write \(X^b=\bigotimes_s X_s^{b_s}\) and likewise \(Z^z\). The stabilizers have positive signs and are generated by \(X^b\), \(b\in B\), and \(Z^z\), \(z\in V^\perp\). A computational basis state is \(|B|^{-1/2}\sum_{b\in B}|v+b\rangle\). Thus
\[
 K=\dim V-\dim B,\qquad
 d_X=\min_{v\in V\setminus B}|v|,\qquad
 d_Z=\min_{z\in B^\perp\setminus V^\perp}|z|,
\]
where \(|\cdot|\) is binary Hamming weight. In cochain degree two we take \(B=\operatorname{im}\delta^1\) and \(V=\ker\delta^2\). In binary bases the rows of \(H_Z=\delta^2\) and \(H_X=(\delta^1)^{\mathsf T}\) specify the measured checks. The qLDPC condition requires uniform bounds on row and column weights. Asymptotic goodness means that \(K/N,d_X/N,d_Z/N\) have positive lower bounds as the physical length \(N\) grows.

\paragraph{Logical actions.}
A rotation exponent vector \(a\in(\Z/8)^n\) applies \(T^{a_s}\) to site \(s\). On a legal word \(u\) it contributes the phase \(\zeta_8^{F(u)}\), where \(\zeta_8=e^{\pi\mathrm i/4}\) and \(F(u)=\sum_s a_su_s\bmod 8\). The operator \(U(a)\) preserves the code space exactly when \(F\) is constant on each coset of \(B\) in \(V\). In that case \(F\) defines a function on \(V/B\), the logical computational labels. A \emph{Pauli logical basis} is specified by a linear basis of this quotient and the dual basis. In these coordinates the monomials \(x,2xy,4xyz\) in the exponent give \(T,\CS,\CCZ\), respectively.

\subsection{Independent residues and subset registers}\label{sec:finite-h}
Write \(x_S=\bigoplus_{j\in S}x_j\) for the bitwise sum of a nonempty subset of \(h\) words. The conversion from parities to controlled rotations uses the integer identity

\begin{equation}\label{eq:xor}
 \sum_{\varnothing\ne S\subseteq[t]}(-1)^{|S|-1}
 \left(\bigoplus_{j\in S} b_j\right)=2^{t-1}\prod_{j=1}^t b_j.
\end{equation}
This follows by writing the parity as $(1-\prod_{j\in S}(1-2b_j))/2$.

Consider any code-preserving transversal diagonal operator \(U(a)\) generated by single-qubit \(R_h\) gates. Explicitly,
\[
 R_h=\begin{pmatrix}1&0\\0&e^{2\pi i/2^h}\end{pmatrix},
 \qquad U(a)=\bigotimes_{s=1}^{n}R_h^{a_s},
 \qquad a\in(\Z/2^h)^n.
\]
The logical exponent of \(U(a)\), denoted by \(F:V/B\to\Z/2^h\), is normalized by \(F(0)=0\). The residue \(p=F\bmod2\) is linear because the physical exponent is a weighted sum of bits. Only the independence of these residues is needed. The remaining digits can depend jointly on all the original logical labels.

\paragraph{How three input blocks form the enlarged code at \(h=3\).}
Let \(\mathcal C\) denote the original \(n\)-qubit CSS memory encoding \(k\) qubits. In our application this is the arithmetic code. Two different triples of registers enter the construction. The first gives the three data inputs for controlled gates. The second supplies the three terms in the phase decomposition of Sec.~\ref{sec:intro-method}. Figures~\ref{fig:simplex-encoding} and~\ref{fig:registers} show how these triples fit together.

\emph{Three data inputs.}
We use a \emph{transversal CNOT encoding of the binary \([7,3,4]\) simplex code}. The controls belong to three independent copies of \(\mathcal C\). The four target registers each start in the physical product state \(\ket{0}^{\otimes n}\) and require no prior CSS encoding. Each blockwise CNOT acts in parallel on corresponding physical sites of two registers. The encoding \(E\) in Fig.~\ref{fig:simplex-encoding} acts by
\[
 E\ket{u_1,u_2,u_3,0,0,0,0}
 =\ket{u_1,u_2,u_3,u_{12},u_{13},u_{23},u_{123}},
 \qquad u_S=\bigoplus_{j\in S}u_j .
\]
Here \(u_j\in V\) and \(12\) denotes \(\{1,2\}\), with analogous notation for the other subsets. Extending \(E\) linearly gives the CSS code \(\mathcal C_{\rm graph}\) on \(7n\) qubits. Its allowed words form the graph of the map from the three inputs to the four additional sums.

\begin{figure}[!htbp]
\centering
\begin{tikzpicture}[x=1cm,y=1cm,font=\small]
\definecolor{scinput}{HTML}{185894}
\definecolor{scsum}{HTML}{107567}
\definecolor{scminus}{HTML}{A74815}
\node[font=\small\bfseries] at (5.15,1.04) {(a) Encoding at one physical site};
\node[font=\small\bfseries] at (13.16,1.04) {(b) Gate selection};
\foreach \c/\gate in {12.0/{T_1},13.16/{\CS_{12}},14.32/{\CCZ_{123}}}{
  \node at (\c,.48) {\(\gate\)};
}
\draw[black!35] (11.16,-3.67)--(11.16,1.23);
\draw[black!40] (11.54,.23)--(14.98,.23);
\foreach \mid/\layer in {3.92/1,6.12/2,8.32/3}{
  \node[font=\footnotesize,text=scinput] at (\mid,.49) {Layer \layer};
  \draw[scinput!60,line width=.55pt] (\mid-.9,.17)--(\mid+.9,.17);
}
\foreach \mid in {5.02,7.22}{
  \draw[black!35,dashed] (\mid,.65)--(\mid,-3.65);
}
\foreach \row/\inp/\out/\col in {0/u_1/1/scinput,1/u_2/2/scinput,2/u_3/3/scinput,3/0/12/scsum,4/0/13/scsum,5/0/23/scsum,6/0/123/scsum}{
  \draw[\col,line width=.7pt] (2.88,-.57*\row)--(9.36,-.57*\row);
  \node[anchor=east] at (2.83,-.57*\row) {\(\inp\)};
  \node[text=\col,anchor=west] at (9.44,-.57*\row) {\(u_{\out}\)};
}
\foreach \ya/\yb/\col in {.18/-1.32/scinput,-1.53/-3.60/scsum}{
  \draw[\col,line width=.8pt] (2.02,\ya)--(1.91,\ya)--(1.91,\yb)--(2.02,\yb);
}
\node[align=center,text=scinput,font=\footnotesize] at (.87,-.57) {Three copies\\of \(\mathcal C\)};
\node[align=center,text=scsum,font=\footnotesize] at (.87,-2.55) {Four zero\\registers};
\foreach \src/\tgt [count=\j from 0] in {0/3,1/5,2/6,0/4,1/6,2/5,0/6,1/3,2/4}{
  \begin{scope}[xshift={(3.32+.6*\j+.4*int(\j/3))*1cm}]
  \draw[black!85,line width=.7pt] (0,-.57*\src)--(0,-.57*\tgt);
  \fill[scinput] (0,-.57*\src) circle (2.2pt);
  \draw[scsum,fill=white,line width=.8pt] (0,-.57*\tgt) circle (4.3pt);
  \draw[scsum,line width=.8pt] (0,-.57*\tgt) ++(-4.3pt,0)--++(8.6pt,0)
    (0,-.57*\tgt) ++(0,-4.3pt)--++(0,8.6pt);
  \end{scope}
}
\foreach \row/\a/\b/\c in {0/1/1/1,1/0/1/1,2/0/0/1,3/0/-1/-1,4/0/0/-1,5/0/0/-1,6/0/0/1}{
  \foreach \x/\val in {12.0/\a,13.16/\b,14.32/\c}{
   \ifnum\val=0 \node[black!45] at (\x,-.57*\row) {\(0\)};
   \else\ifnum\val=1 \node[scinput] at (\x,-.57*\row) {\(+1\)};
   \else \node[scminus] at (\x,-.57*\row) {\(-1\)};\fi\fi
  }
}
\end{tikzpicture}
\caption{Encoding and gate selection at level three. (a) The nine transversal CNOTs form three layers. Within each layer the three CNOTs act on disjoint pairs of registers. The logical rotations require no further CNOTs. (b) For a fixed logical address, each column gives the signed coefficients of the seven parities in Eq.~\eqref{eq:xor}. A coefficient multiplies all three rotation exponents in the corresponding column of Fig.~\ref{fig:registers}.}\label{fig:simplex-encoding}
\end{figure}

The stabilizers specify how the seven registers are coupled. For example, the initial \(Z\) check on the fourth register becomes \(Z_{1,s}Z_{2,s}Z_{12,s}\) at each site \(s\). Conjugating an input check \(X^b\) on the first block by \(E\) gives
\[
 X_1^b X_{12}^b X_{13}^b X_{123}^b .
\]
Only the three input labels \(x_j=u_j+B\in V/B\) are needed to specify the logical basis state, so the seven registers encode \(3k\) qubits. Each independent parity \(p_i\) selects one protected data triple \((p_i(x_1),p_i(x_2),p_i(x_3))\). For example, the \(\CS_{12}\) column of Fig.~\ref{fig:simplex-encoding} uses \(p_i(x_1)+p_i(x_2)-p_i(x_{12})=2p_i(x_1)p_i(x_2)\).

\emph{One stored sum and two auxiliary copies.}
For each of the seven subsets \(S\), attach two independent copies of \(\mathcal C\) with logical labels \(y_{S,1},y_{S,2}\). The three labels called \(x,y,z\) in the phase decomposition of Sec.~\ref{sec:intro-method} now stand for \(x_S,y_{S,1},y_{S,2}\), respectively. These form one column of Fig.~\ref{fig:registers}. The two auxiliary copies retain their own checks and share no stabilizer generators with the graph code. Thus the single enlarged code used throughout the computation has code space
\[
 \widetilde{\mathcal C}=\mathcal C_{\rm graph}\otimes\mathcal C^{\otimes14},
 \qquad N=(7+14)n=21n,\qquad K=(3+14)k=17k .
\]
All \(M\) protected triples share these \(21\) registers. Applying \(E^\dagger\) to the top row of Fig.~\ref{fig:registers} would recover \(17\) independent copies of \(\mathcal C\) in total, together with \(4n\) qubits in \(\ket{0}\). This equivalence describes the encoding. The protected data and auxiliary factors of Eq.~\eqref{eq:protected-address} arise from a subsequent relabeling of the logical basis. During a logical gate the code stays encoded. Each column receives \(U(a_S)\otimes U(a_S)^2\otimes U(a_S)^4\), a single layer of physical rotations with no CNOTs between registers. Here \(a_S\) is the sum of the exponent vectors \(a_i\) weighted by the selected coefficients for \(S\).

\begin{figure}[!htbp]
\centering
\begin{tikzpicture}[x=1cm,y=1cm,font=\small]
\definecolor{regData}{HTML}{185894}
\definecolor{regAux}{HTML}{A74815}
\draw[regData!70,rounded corners=3pt,line width=.6pt,dashed] (-.75,1.83) rectangle (9.45,2.77);
\foreach \lab [count=\c from 0] in {1,2,3,12,13,23,123}{
  \node[font=\footnotesize] at (\c*1.45,3.05) {\(S=\lab\)};
  \filldraw[fill=regData!14,draw=regData,line width=.7pt] (\c*1.45-.55,1.95) rectangle (\c*1.45+.55,2.65);
  \node[font=\footnotesize] at (\c*1.45,2.3) {\(x_{\lab}\)};
  \filldraw[fill=regAux!10,draw=regAux!85,line width=.6pt] (\c*1.45-.55,1.0) rectangle (\c*1.45+.55,1.7);
  \node[font=\footnotesize] at (\c*1.45,1.35) {\(y_{\lab,1}\)};
  \filldraw[fill=regAux!10,draw=regAux!85,line width=.6pt] (\c*1.45-.55,.05) rectangle (\c*1.45+.55,.75);
  \node[font=\footnotesize] at (\c*1.45,.4) {\(y_{\lab,2}\)};
}
\node[anchor=east,font=\footnotesize] at (-.95,2.3) {\(a_S\)};
\node[anchor=east,font=\footnotesize] at (-.95,1.35) {\(2a_S\)};
\node[anchor=east,font=\footnotesize] at (-.95,.4) {\(4a_S\)};
\node[anchor=west,font=\footnotesize,text=regData,align=left] at (9.65,2.3) {stored sums\\[-1pt] \(x_S=\bigoplus_{j\in S}x_j\)};
\node[anchor=west,font=\footnotesize,text=regAux,align=left] at (9.65,.875) {independent\\[-1pt] copies};
\draw[line width=.5pt] (9.5,1.72)--(9.5,.03);
\draw[line width=.5pt] (9.5,1.72)--(9.42,1.72) (9.5,.03)--(9.42,.03);
\draw[black!80,dashed,rounded corners=2pt,line width=.8pt] (3.71,-.06) rectangle (4.99,2.71);
\node[font=\footnotesize] at (4.35,-.55) {column \(S\), address \(i\)\quad \(F_i(x_S)+2F_i(y_{S,1})+4F_i(y_{S,2})=d_{S,i}+2q_{S,i}\pmod 8\)};
\end{tikzpicture}
\caption{The enlarged CSS code at \(h=3\). Read across the top row for the seven outputs of Fig.~\ref{fig:simplex-encoding}(a), now labeled by logical cosets \(x_S=u_S+B\). Read down the highlighted column for the stored sum \(x_{12}\) and its two independent auxiliary registers. For a single address \(i\), the coefficient \(-1\) in the \(\CS_{12}\) column of Fig.~\ref{fig:simplex-encoding}(b) selects \(U(a_i)^{-1},U(a_i)^{-2},U(a_i)^{-4}\) on these three registers. The bottom equation shows the phase before multiplication by this coefficient, with \(d_{S,i}=p_i(x_S)\) and \(q_{S,i}\in\Z/4\).}\label{fig:registers}
\end{figure}
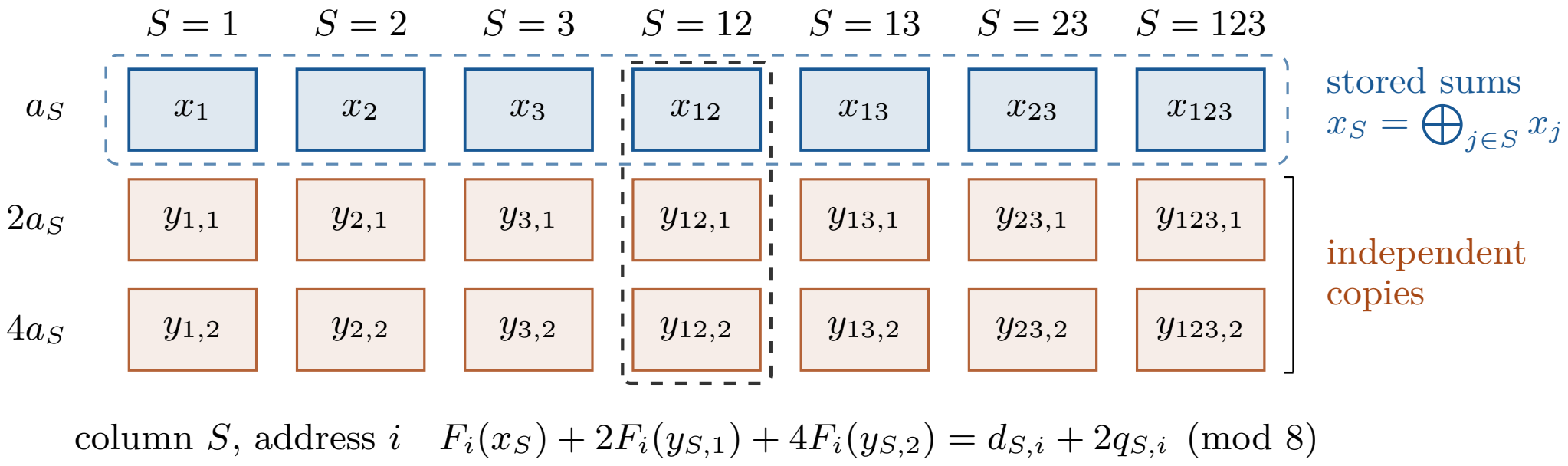

\paragraph{Extension to level \(h\).}
The nonempty subset sums of \(h\) input bits give the binary \([2^h-1,h,2^{h-1}]\) simplex code. Each stored sum now has \(h-1\) independent auxiliary copies.
Put \(D=2^{h-1}\) and let \(Z_D\ket q=e^{2\pi\mathrm i q/D}\ket q\). The finite reduction below needs only \(h-1\) auxiliary digits per address and stored sum. In the ordinary digits \(q=\sum_{j=0}^{h-2}2^j q_j\) we have
\[
  Z_D^c=\bigotimes_{j=0}^{h-2}R_{h-1-j}^{\,c}.
\]
\begin{theorem}[From independent residues to prescribed subsets]\label{th:finite-h}
Fix \(h\ge3\). Suppose a binary CSS memory with parameters \((n,k,d_X,d_Z)\) has \(M\) code-preserving transversal diagonal operators \(U(a_i)\) generated by single-qubit \(R_h\) gates. Assume that their residues \(p_i\) are linearly independent. Put \(s_h=2^h-1\). A single binary CSS code with parameters
\begin{equation}\label{eq:h-static}
 (N,K,d'_X,d'_Z)=\big(hs_h n,\ [h+(h-1)s_h]k,\ d_X,\ d_Z\big)
\end{equation}
has the protected addresses of Eq.~\eqref{eq:h-counts}. The choice of all their integer powers is simultaneous. The auxiliary action is a product of specified powers of \(Z_D\) on disjoint registers of \(h-1\) digits. The construction preserves bounded check weight and participation for fixed \(h\).
\end{theorem}
\begin{proof}
\emph{Construction and parameters of the enlarged CSS code.} Store the \(s_h\) sums \(x_S\) of \(h\) input words in \(V\), with boundaries obtained by taking all \(h\) inputs in \(B\). The singleton registers recover the inputs, so the quotient has dimension \(hk\). At every site where the input column is nonzero, exactly \(2^{h-1}\) of the stored sums are one, since the nonzero linear functional on subset indicators takes the value one on half of \(\F_2^h\). A nontrivial word therefore has weight at least \(2^{h-1}d_X\), attained by one minimum logical input. A dual word \((z_S)_S\) acts on input \(j\) by \(\sum_{S\ni j}z_S\). It is dual logical precisely when all these sums lie in \(B^\perp\) and at least one lies outside \(V^\perp\). Its weight is at least \(d_Z\), attained on a singleton register.

Use the old \(Z\) checks on the singletons and one parity constraint for each additional sum at each site. Lift each input \(X\) check to all registers containing that input. Attach \(h-1\) unrestricted copies \(y_{S,l}\) of the original memory to every nonempty \(S\), \(1\le l<h\). The graph has parameters \((s_h n,hk,2^{h-1}d_X,d_Z)\). Since the attached copies are a direct sum, they give Eq.~\eqref{eq:h-static} including the two equalities for distance. The graph uses checks of weight at most \(h+1\) for its extra sums and repeats each lifted \(X\) row on \(2^{h-1}\) registers. The independent copies have their original checks. Figure~\ref{fig:registers} shows the shared registers at \(h=3\).

\emph{A single coordinate system for all choices.}
From now on write each register by its logical label in \(V/B\). Complete \(p_1,\ldots,p_M\) to a binary coordinate system there. Use
\[
 d_{ji}=p_i(x_j),\qquad d_{S,i}=\bigoplus_{j\in S}d_{ji}
\]
as the \(hM\) data bits and their derived parities. Apply \(U(a_i)\) to register \(S\) and \(U(2^l a_i)\) to its copy \(l\) for \(1\le l\le h-1\). The combined operator preserves the graph code because a change by a graph boundary changes each register by an old boundary. Write its exponent as
\begin{equation}\label{eq:upper-digits-h}
 A_{S,i}=F_i(x_S)+\sum_{l=1}^{h-1}2^lF_i(y_{S,l})
    =d_{S,i}+2q_{S,i}\pmod{2^h},\qquad q_{S,i}\in\Z/D .
\end{equation}
Here each bit on the right is interpreted as the integer zero or one. Keep all completing coordinates of every independent register. For each \(S,i\), replace \(p_i(y_{S,1}),\ldots,p_i(y_{S,h-1})\) by the digits of \(q_{S,i}\).

To invert, recover all \(x_j\) first. At step \(l\), compute for all \(i\)
\[
 \frac{d_{S,i}+2q_{S,i}-F_i(x_S)
               -\sum_{\nu<l}2^\nu F_i(y_{S,\nu})}{2^l}\pmod2 ,
 \qquad 1\le l\le h-1 ,
\]
where \(\nu\) starts at one. The numerator is zero modulo \(2^l\) by the preceding steps, starting with the parity identity. The results are precisely \(p_i(y_{S,l})\). The retained coordinates recover the whole register before the next step. This inversion works even if each \(F_i\) involves every logical variable. Thus the relabeling is bijective on the whole computational basis, with \(h-1\) auxiliary digits per \(S,i\) and \([h+(h-1)s_h](k-M)\) completing bits. Under this relabeling Eq.~\eqref{eq:upper-digits-h} gives the data parity phase times \(Z_D\) on \(q_{S,i}\).

\emph{Selecting the gates.}
For each \(i\) and nonempty \(J\subseteq[h]\), specify a power \(u_{J,i}\) of the gate on \(J\), using fixed integer representatives, and form
\begin{equation}\label{eq:all-rows-h}
 c_{S,i}=(-1)^{|S|-1}\sum_{J\supseteq S}u_{J,i}\pmod{2^h}.
\end{equation}
Set \(a_S=\sum_i c_{S,i}a_i\). Apply \(U(a_S)\) to graph register \(S\) and \(U(2^l a_S)\) to copy \(l\) for \(1\le l<h\). Equation~\eqref{eq:xor} yields
\begin{align}
 \sum_{S,i}c_{S,i}A_{S,i}
 &\equiv\sum_{J,i}u_{J,i}2^{|J|-1}\prod_{j\in J}d_{ji}
       +2\sum_{S,i}c_{S,i}q_{S,i}\pmod{2^h}. \label{eq:h-factor}
\end{align}
In the fixed tensor identification the result is
\[
 \left(\prod_{J,i}
       \big(C^{|J|-1}R_{h-|J|+1}\big)_{J,i}^{\,u_{J,i}}\right)
 \ \otimes\
 \left(\bigotimes_{S,i}Z_D^{\,c_{S,i}}\right)\otimes I .
\]
The last identity acts on all completing coordinates. This is an operator equality on the full code. It needs neither a choice of auxiliary state nor postselection. To see independence on data, take the powers modulo \(2^{h-|J|+1}\). Evaluating at indicator strings in one group, then subtracting the contributions of proper subsets in increasing order of size, determines each coefficient \(2^{|J|-1}u_{J,i}\) modulo \(2^h\). Different lifts of an individual power can affect the auxiliary operator, which is why we fix representatives. All physical exponents add at each site.
\end{proof}

\paragraph{Data preparation and readout.}
There is a simple way to load data into this factor using ordinary CSS logical states. Regard the independent input labels \(p_i(x_j)\) as the input register. Prepare the \(p_i(y_{S,l})\) for \(1\le l<h\) in logical \(\ket{+}\)'s. For each fixed input and each value of the completing coordinates, the change to the \(q\) digits is a permutation of the entire set of these auxiliary strings. It fixes their uniform superposition, with no input-dependent phase. Thus any input state, including one entangled with a reference, loads into the protected factor this way. The operator equality holds for every auxiliary input.

Computational readout of the data uses their ordinary CSS logical \(Z\)'s throughout. A protected \(X\) flip must instead hold all \(q\) digits and completing coordinates fixed. In the original basis this means flipping the indicated input label and recomputing the auxiliary labels by the inverse recursion above. In particular the loading prescription does not give a Pauli decoder for the output of a general transversal diagonal gate.

\subsection{From a nonzero period to independent residues}\label{sec:deck-norm}
Let a finite group \(G\) act on a CSS code by permuting physical sites. Translating the exponent vector of a code-preserving operator gives another code-preserving operator. To count independent residues it suffices to evaluate one functional on a single orbit sum.

\begin{proposition}\label{pr:norm}
If \(b\) is a binary linear functional on \(V/B\), \(P\le G\) is a finite two-group and \(b(\sum_{g\in P}gx)=1\) for some logical label \(x\), then the \(|P|\) translates of \(b\) by \(P\) are independent.
\end{proposition}
\begin{proof}
Test translates of \(b\) on translates of \(x\). Up to inversion conventions the resulting matrix is group-ring multiplication by \(u=\sum_{g\in P}b(gx)g\). Its augmentation is one. The augmentation ideal of \({\F_2}[P]\) is nilpotent: induct on the group order, quotient by a central involution, and use that the central kernel generator \(1+z\) squares to zero. Thus \(u\) is a unit.
\end{proof}

\section{Arithmetic covers and the two transfers}\label{s:inputs}
We now construct the input to Theorem~\ref{th:finite-h}. Our goal is to increase the number of logical addresses while keeping the local check rules fixed. We start with a finite cubical complex \(Y\) carrying a nonzero weighted sum that will detect a logical phase parity. We then pass to successively larger covers of \(Y\). Throughout, \(h\ge3\) is fixed, \(d=2h\), and we divide the \(d\) directions into two groups of size \(h\), called \emph{packets}.

\paragraph{Arithmetic covers preserve the local geometry.}
Consider first a connected \(L\)-fold cover of a circle subdivided into edges. Going once around the base circle moves a lift of the starting vertex to the next lift. The covering circle has \(L\) times as many edges, yet every vertex still has two incident edges. In our cubical setting each cell likewise has \(L\) lifts, and the incidences around each lifted vertex agree with those around the original vertex. We can therefore use the same local check rules on a larger system. A symmetry \(g\) of the cover satisfying \(p_e\circ g=p_e\) for the covering map \(p_e:X_e\to Y\) is called a \emph{deck transformation}.

The word \emph{arithmetic} refers to how we choose the covers. Let \(\mathcal T=T_1\times\cdots\times T_d\) be the product of the trees in the \(d\) directions retained below, and let \(\Gamma\) be the arithmetic group defining the fixed base \(Y\). At a separate polynomial prime \(p\), let \(\Gamma(p^e)\) consist of the elements of \(\Gamma\) that reduce to scalar matrices modulo \(p^e\), hence to the identity in the projective group. Then
\[
 Y=\Gamma\backslash\mathcal T,\qquad
 X_e=\Gamma(p^e)\backslash\mathcal T,\qquad
 p_e:X_e\longrightarrow Y,\quad
 \Gamma(p^e)v\longmapsto\Gamma v .
\]
Increasing \(e\) imposes a stronger congruence condition, so fewer points of \(\mathcal T\) are identified. The deck group \(G_e=\Gamma/\Gamma(p^e)\) acts freely and transitively on the lifts of any given vertex. Thus the number of sheets \(L=|G_e|\) grows with the block length, while the dimension remains \(2h\).

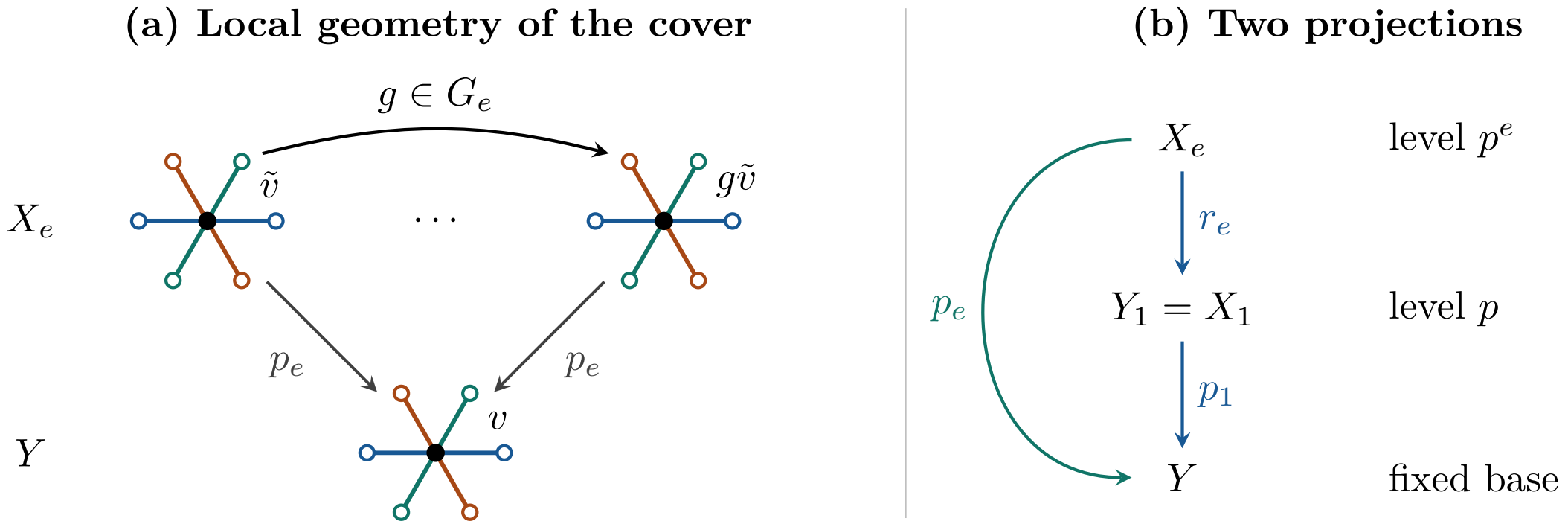
\begin{figure}[!htbp]
\centering
\begin{tikzpicture}[x=1cm,y=1cm,>=stealth,font=\small]
\definecolor{coverblue}{HTML}{185894}
\definecolor{covergreen}{HTML}{107567}
\definecolor{coverrust}{HTML}{A74815}
\node[font=\small\bfseries] at (4.0,4.35) {(a) Local geometry of the cover};
\node[font=\small\bfseries] at (11.91,4.35) {(b) Two projections};
\draw[black!25] (8.16,-.02)--(8.16,4.51);
\foreach \x/\y/\v in {1.95/2.62/{\tilde v},6.01/2.62/{g\tilde v},3.98/.56/{v}}{
 \begin{scope}[shift={(\x,\y)}]
  \foreach \ang/\col in {0/coverblue,180/coverblue,60/covergreen,240/covergreen,120/coverrust,300/coverrust}{
    \draw[\col,line width=1.1pt] (0,0)--(\ang:.61);
    \draw[draw=\col,fill=white,line width=.8pt] (\ang:.61) circle (1.8pt);
  }
  \fill (0,0) circle (2.3pt);
  \node[anchor=south west,inner sep=1pt] at (.42,.17) {\(\v\)};
 \end{scope}
}
\node at (.38,2.62) {\(X_e\)};
\node at (.38,.56) {\(Y\)};
\draw[->,line width=.8pt] (2.44,3.22) to[bend left=14] node[midway,above] {\(g\in G_e\)} (5.52,3.22);
\node at (3.98,2.62) {\(\cdots\)};
\draw[->,black!75,line width=.75pt] (2.48,2.08)--node[midway,below left] {\(p_e\)} (3.46,1.10);
\draw[->,black!75,line width=.75pt] (5.48,2.08)--node[midway,below right] {\(p_e\)} (4.50,1.10);
\node at (10.62,3.34) {\(X_e\)};
\node at (10.62,1.84) {\(Y_1=X_1\)};
\node at (10.62,.34) {\(Y\)};
\draw[->,line width=.8pt,coverblue] (10.62,3.06)--node[right] {\(r_e\)} (10.62,2.14);
\draw[->,line width=.8pt,coverblue] (10.62,1.55)--node[right] {\(p_1\)} (10.62,.60);
\draw[->,line width=.8pt,covergreen] (10.17,3.34) .. controls (8.42,3.34) and (8.42,.34) .. node[midway,left] {\(p_e\)} (10.17,.34);
\foreach \y/\lab in {3.34/{level \(p^e\)},1.84/{level \(p\)},.34/{fixed base}}{
 \node[anchor=west] at (12.32,\y) {\lab};
}
\end{tikzpicture}
\caption{Arithmetic covers at fixed dimension. (a) Two lifts of \(v\) have the same local incidences. Matching colors indicate corresponding edges. Only a few edges are shown. (b) The projection \(p_e=p_1\circ r_e\) factors through the first congruence level \(Y_1\). Summing over the fibers of \(p_e\) and \(r_e\) gives the two transfers used below.}\label{fig:arithmetic-cover}
\end{figure}

\paragraph{Expansion controls distance and deck symmetries provide logical addresses.}
The covering property explains the local checks. The distance proof also needs uniform expansion, which we establish for these arithmetic quotients in Appendix~\ref{s:metric}. For addressability we use the symmetries in Fig.~\ref{fig:arithmetic-cover}. The subgroup \(H_e\) of deck transformations satisfying \(r_e\circ g=r_e\) is a two-group of bounded index in \(G_e\). A \emph{transfer} sums a section over all lifts of a cell in a common frame. The transfer to \(Y\) recovers the nonzero weighted sum on the base, while the transfer to \(Y_1\) gives the orbit sum needed in Proposition~\ref{pr:norm}. Together they yield a linear number of independent phase parities in Sec.~\ref{sec:h-orbit}.

\subsection{Arithmetic quotient and coefficient system}\label{sec:quotient6}
Fix \(Q=s^2\) with \(s\) a power of two. Each tree direction corresponds to a place of the rational function field. We call a monic prime \(P_i\) of \(\F_Q[z]\) a \emph{walking place} if it is among the selected places where the quaternion algebra splits. We use the algebra over \(\F_Q(z)\) generated by \(\mathbb K=\F_{Q^2}\) and \(\tau\), with \(\tau a=a^Q\tau\) and \(\tau^2=z\). At \(P_i\) take the Bruhat--Tits tree of the split projective group. Its \(q_i+1\) edges at a vertex are indexed by the lines of the two-dimensional residue space, \(q_i=Q^{\deg P_i}\).

Let \(\mathcal O=\mathbb K[\tau;\sigma]\), with \(\sigma(a)=a^Q\), be the skew-polynomial order. Invert \(z\) and the walking primes in \(\mathcal O\). Among the projective units take those acting trivially on the cotangent line of the division order at \(z=0\) and having even reduced-norm valuations at all walking places. The latter condition preserves the two vertex types of each tree, so we call this the \emph{typed group}. Its quotient of the product of trees gives our cubical complex. The algebra, quotient and initial cocycles follow Ref.~\cite{lll}.

A face is a product of edges and vertices. A direction is \emph{active} on that face if its factor is an edge and \emph{inactive} if it is a vertex. In dimension \(d\), the top-dimensional cubes are \(d\)-cubes and their codimension-one faces are \((d-1)\)-cubes. A \emph{slice} fixes edges in some directions. These directions are \emph{frozen} throughout the slice, and the remaining directions are \emph{live}.

We specialize Eq.~\eqref{eq:local-d} to a product of trees. In an ordinary polynomial grade a face stalk is the tensor product of the spaces of homogeneous polynomials in two variables of the prescribed degrees in its inactive directions, tensored with its character line. A co-restriction evaluates the newly active variables at their projective labels with the prescribed endpoint frame. Different homogeneous representatives of a projective label are accounted for by the evaluation multiplier. The lower endpoint uses the physical residue coordinates and the upper endpoint uses their \(q_i/s\) powers. All the finite field coordinates are finally expanded in binary bases. This describes both the check matrices and their coordinate transposes.

\paragraph{The arithmetic seed.}
We call the finite base, its directional classes and a weight giving a nonzero integral the \emph{seed}. Theorem~\ref{th:sliced} in Appendix~\ref{app:balance} constructs this seed on the slices used here. The proof adapts the determinant formulas and balanced-place argument of Li, Li and Liu~\cite[Sec.~4]{lll}. The later construction~\cite[Sec.~3.2, Proposition 3.10]{llhl} uses three polarized two-cocycles at six fixed places. We use the earlier formulas because our phase requires a prescribed number of frozen factors. In the determinant discussion, parenthesized numbers beginning with 4 refer to~\cite[Sec.~4]{lll}.

The number \(r_0\) of pairs is fixed by Eq.~\eqref{eq:h-reserve}. It leaves enough frozen factors to divide the density by a prescribed power of a nowhere-zero section.

Form \(r_0\) pairs of distinct walking places. For a large power \(s=2^a\), put \(Q=s^2\). Write \(P_i(z)\) for the monic walking primes in \(\F_Q[z]\), \(D_i=\deg P_i\) for consecutive odd degrees, \(q_i=Q^{D_i}\), \(\Sigma_i=(q_i-1)/(Q-1)\), \(x_0=s-1\), \(e_i=x_0\Sigma_i\), and \(u_i=q_i/s\). The special pair \(B_1\) stays frozen in the slices used here and supplies the extra power in the cancellation identity on codimension-one faces. We call the remaining pairs ordinary. Partition the pairs into two sets \(\mathcal D,\mathcal C\) of equal size and equal total degree, with the special pair in \(\mathcal D\). Appendix~\ref{sec:middle5} provides primes for which the weighted sum over top-dimensional cubes in Eq.~\eqref{e:seed}, called the \emph{period}, is nonzero.

Select \(d\) distinct ordinary pairs in \(\mathcal D\). Keep one direction live in each selected pair and freeze all other directions at edges. In particular every pair in \(\mathcal C\) is fully frozen. Partition the top cubes by the orbit of the frozen tuple. One part has nonzero period. Call that \(d\)-dimensional arithmetic quotient \(Y_0\). The stabilizer of the tuple imposes fixed compact open subgroups at the frozen places. All the stars in the remaining directions are full. On the odd refinement \(Y\to Y_0\) of Theorem~\ref{th:sliced}, the \(d\) sliced pair factors supply directional one-cocycles \(a_i\). The remaining frozen factors together with the section \(w\) of Ref.~\cite{lll} give a density \(\varrho\), in the dual frame of Eq.~(4.10) there, with

\begin{equation}\label{e:seed}
 H_0=\sum_{C\subset Y}\varrho_C\prod_{i=1}^d a_i(C)\ne0,\qquad
 d_{ij}=e_j(3-2\delta_{ij}),\qquad D_j^*=\sum_i d_{ij}=(3d-2)e_j.
\end{equation}
The index \(j\) hereafter denotes a live direction. Each \(a_i(C)\) is evaluated on the corresponding edge of the top-dimensional cube. Opposite faces have equal restrictions. In a chart on a codimension-one face \(\varrho\) has degree \(q_j-1-D_j^*\). The coefficient field \(E\) is finite, and may be enlarged before choosing the tower.

\subsection{Transfers and the nonzero period}\label{sec:transfer-period}

\paragraph{An even cover cancels the pulled-back period.}
Write \(\omega(C)=\varrho_C\prod_{i=1}^d a_i(C)\) for the contribution of a top-dimensional cube \(C\) to the nonzero period \(H_0\) in Eq.~\eqref{e:seed}. Pulling back all the data assigns the same value to every lift of \(C\). Since the coefficient field \(E\) has characteristic two, an even number of sheets gives
\[
 \sum_{\widetilde C\subset X_e}\omega(p_e\widetilde C)
 =\sum_{C\subset Y}\ \sum_{p_e\widetilde C=C}\omega(C)
 =|G_e|\,H_0=0 .
\]
Thus the cover preserves the local checks but loses the signal that detects the logical phase parity. To recover \(H_0\), we seek weights on the lifts of each cube that sum to one in \(E\). The weights must also satisfy the local polynomial constraints used to prove coboundary invariance.

\paragraph{Pullback and transfer.}
Let \(\pi:X\to Z\) be a finite cover with \(L\) sheets and let \(\cF\) be a coefficient sheaf on \(Z\). For a \(j\)-cell \(\sigma\) of \(Z\), write \(\tilde\sigma_1,\ldots,\tilde\sigma_L\) for its lifts, oriented by \(\sigma\). The pullback sheaf identifies all their stalks with \(\cF_\sigma\). In this common frame the \emph{pullback} copies a value to each lift, and the \emph{transfer} sums the values over all lifts. Explicitly,
\[
\begin{aligned}
 \pi^*&:C^j(Z,\cF)\longrightarrow C^j(X,\pi^*\cF),
 &(\pi^*b)(\tilde\sigma_i)&=b(\sigma),\\
 \pi_*&:C^j(X,\pi^*\cF)\longrightarrow C^j(Z,\cF),
 &(\pi_*a)(\sigma)&=\sum_{i=1}^{L}a(\tilde\sigma_i).
\end{aligned}
\]
Each face incidence identifies the two fibers by lifting, and the co-restriction maps agree under these identifications. Summing over lifts therefore commutes with the coboundary, \(\delta\pi_*=\pi_*\delta\), so the transfer descends to cohomology. The same fiber sum defines the transfer of sections.

For a regular cover with deck group \(G\), the two compositions satisfy
\[
 \pi_*\pi^*b=L b,\qquad
 \pi^*\pi_*a=\sum_{g\in G}g\cdot a .
\]
The first identity counts \(L\) copies of one value. The second holds because the deck translates of a lift run through the entire fiber exactly once. The latter sum can be nonzero even when \(L\) is even. For a scalar section \(f\) on the base, factoring its common value out of each fiber sum gives the projection formula
\[
 \pi_*\bigl((\pi^*f)a\bigr)=f\,\pi_*a .
\]

\paragraph{The two transfers on the arithmetic tower.}
Choose a good linear prime \(p=z-\theta\) disjoint from the walking places and the fixed level. Let \(X_e\) be the projective principal cover at \(p^e\), \(Y_1=X_1\), and write \(p_e:X_e\to Y\), \(r_e:X_e\to Y_1\). The deck group \(G_e\) is the image of \(\mathrm{SL}_2(\F_Q[t]/t^e)\) in the projective group. Its reduction kernel \(H_e\) is a two-group of index \(Q(Q^2-1)\). The variable \(e\) controls the block length.

Write \(B_0\) for the nowhere-zero section of Lemma~\ref{l:B}, of degree \(b_j=2e_j\). Lemma~\ref{l:reserve} proves that \(\varrho/B_0^{m_0}\) remains polynomial on every codimension-one face. The retained determinant factor will imply the cancellation in Eq.~\eqref{eq:h-face}.

Recall \(p_e=p_1\circ r_e\) from Fig.~\ref{fig:arithmetic-cover}. Appendices~\ref{s:ore} and~\ref{sec:jets} construct sections \(S_1^*\) on \(Y_1\) and \(S_e\) on \(X_e\) of degrees \(b_j\) and \(4b_j\), respectively, with \(p_{1*}S_1^*=B_0\). Put \(S'=S_e\,r_e^*S_1^*\). The two identities we need are
\begin{equation}\label{eq:h-transfers}
 \underbrace{r_{e*}S_e=p_1^*B_0^4}_{\text{transfer to }Y_1},
 \qquad
 \underbrace{p_{e*}S'=B_0^5}_{\text{transfer to }Y}.
\end{equation}
Indeed, summing first over the lifts in \(X_e\) and then over those in \(Y_1\) gives
\[
 p_{e*}S'=p_{1*}\bigl(S_1^*\,r_{e*}S_e\bigr)
 =p_{1*}\bigl(S_1^*\,p_1^*B_0^4\bigr)
 =B_0^4\,p_{1*}S_1^*=B_0^5 .
\]
The degrees of the sections stay fixed as \(e\) increases. Below we suppress pullbacks when the covering map is clear.

\emph{The full transfer recovers the period.}
On the top-dimensional cubes set \(w=S'/p_e^*(B_0^5)\). The denominator is nowhere zero, so the second identity in Eq.~\eqref{eq:h-transfers} gives \(p_{e*}w=1\). Hence
\[
 \sum_{\widetilde C\subset X_e}w(\widetilde C)\,\omega(p_e\widetilde C)
 =\sum_{C\subset Y}\omega(C)\,(p_{e*}w)(C)=H_0\ne0 .
\]
In Sec.~\ref{sec:tp} this identity enters after reduction modulo two. The Frobenius power in the phase preserves the nonzero value, and a field trace with a suitable multiplier gives an odd logical exponent.

\emph{The intermediate transfer produces independent addresses.}
Pulling the first identity in Eq.~\eqref{eq:h-transfers} back to \(X_e\) gives
\[
 \sum_{g\in H_e}g\cdot S_e=r_e^*r_{e*}S_e=p_e^*B_0^4 .
\]
Section~\ref{sec:h-orbit} carries this identity from sections to logical labels. It expresses the label detected by the full transfer as \(v_0=\sum_{g\in H_e}g\cdot y\). Thus the phase parity \(p_F\) satisfies \(p_F(\sum_{g\in H_e}g\cdot y)=1\), precisely the hypothesis of Proposition~\ref{pr:norm}. The \(|H_e|\) translates of \(p_F\) are consequently independent.

\section{Twisted Pontryagin power on a single two-form gauge field}\label{sec:higher-proof}
We construct a local cocycle with two properties. First, for a fixed background, its value is a weighted sum of \emph{binary linear forms (parities)} in the local field bits. For input bits \(x_1,\ldots,x_n\) and an index set \(S\subseteq\{1,\ldots,n\}\), the parity is the XOR of the selected bits,
\[
 p_S(x)=\bigoplus_{j\in S}x_j
       =\left(\sum_{j\in S}x_j\right)\bmod 2 .
\]
We evaluate each \(p_S(x)\) modulo two and then interpret it as the integer \(0\) or \(1\) in the weighted sum \(\sum_S c_S p_S(x)\bmod 2^h\). A qubit storing \(p_S(x)\) acquires the corresponding phase under the single-qubit rotation \(R_h^{c_S}\).

Second, on a distinguished class the reduction of the cocycle modulo two detects the period in Eq.~\eqref{e:seed}. Here it is useful to distinguish the local parity \(p_S\), which reads a subset of field bits, from the \emph{logical phase parity} \(p_F=F\bmod 2\) of Sec.~\ref{sec:finite-h}, which is the least significant bit of the full logical phase exponent. To achieve both properties, we first construct the operation on a finite group, then project its coefficients onto polynomial spaces compatible with the arithmetic covers.

\subsection{Construction of the elementary degree-\texorpdfstring{\(h\)}{h} twisted cocycle}\label{sec:h-seed}
Put $m=2^h$, $A=\Z/m$, $G=D=(\Z/m)^h$. Let $I$ be the augmentation ideal in ${\F_2}[D]$, acted on by translations, and $J=I\rtimes G$. With $e_0$ the mass at the origin, use the two sections
\[
 j_0(g)=(0,g),\qquad j_1(g)=(g e_0-e_0,g).
\]
Write $\chi_i:G\to A$ for coordinate $i$.

\begin{theorem}\label{th:seed}
There is an explicit $W_h\in Z^h(BJ;A)$ whose section difference in cohomology is $\chi_1\cup\cdots\cup\chi_h$. The difference evaluates to $1$ on the integral $h$-torus sending its loops to the coordinate generators. At fixed background a bar representative, after subtraction of its zero-data value, is a sum of weighted binary parity readouts.
\end{theorem}

Appendix~\ref{s:cert} gives the cellular recursion and the comparison with the bar resolution. In particular, the translation action changes the chosen section by the crossed homomorphism \(c(g)=ge_0-e_0\). We use the term \emph{sheet} for a point of \(D\), so an element of \(I\) is a binary distribution of even weight on the sheets.

\subsection{Definition of the twisted Pontryagin power}\label{sec:paired}
The two packets initially have separate inputs. Their product must be evaluated on a single degree-two field to give the repeated intersection used in Sec.~\ref{sec:projective-criterion}. The construction below transports the parity functions themselves, including their relations, to this common input. We first describe the spaces on a simplex, so that compatibility with restriction to faces is part of the construction.

For a binary space $V$ let $K_p(V)_n=Z^p(\Delta^n;V)$. Let $A_p^n(V)$ be the subgroup of functions $K_p(V)_n\to\Z/2^h$ generated by binary linear readouts, each readout taking its integer value zero or one. Write \(B_n=\ker(\F_2^{n+1}\xrightarrow{\sum}\F_2)\), the space spanned by differences of the standard basis vectors \(e_i\).

The \emph{exterior product} \(\wedge:\bigwedge^p B_n\times\bigwedge^s B_n\to\bigwedge^{p+s}B_n\) combines lists of vectors by concatenation and extends bilinearly, with \(v\wedge v=0\) for every \(v\in B_n\). Expanding \((v+w)\wedge(v+w)=0\) gives \(v\wedge w=-w\wedge v=w\wedge v\) over \(\F_2\). In Fig.~\ref{fig:diamond-triangle}, the wedge of the two successive edge directions represents the triangular face. Repeating either direction gives zero.

The space dual to $K_p(V)_n$ is naturally $\bigwedge^p B_n\otimes V^*$. Indeed the $p$-simplex $[v_0,\dots,v_p]$ corresponds to $\bigwedge_{i=1}^p(e_{v_i}-e_{v_0})$. Its boundary relation on a $(p+1)$-simplex is zero. The simplices based at vertex zero give a basis on both sides. This description commutes with every simplex map.

\begin{subequations}\label{eq:twisted-construction}
\begin{pairingdefinition}[\(\diamond\)-pairing of binary linear functionals]
For \(p,s>0\), let \(\ell\in K_p(V)_n^*\) and \(m\in K_s(W)_n^*\). We define
\(\ell\diamond m\in K_{p+s}(V\otimes W)_n^*\) by taking the exterior product in the vertex variables and the tensor product in the coefficients. Explicitly, for \(\xi\in\bigwedge^p B_n\), \(\xi'\in\bigwedge^s B_n\), \(\alpha\in V^*\) and \(\beta\in W^*\), set
\begin{equation}\label{eq:parity-pairing}
 (\xi\otimes\alpha)\diamond(\xi'\otimes\beta)
   =(\xi\wedge\xi')\otimes(\alpha\otimes\beta)
\end{equation}
and extend by \(\F_2\)-bilinearity.
\end{pairingdefinition}

The role of \(\diamond\) in the vertical cup product below is analogous
to that of \(\mu_\sigma\) in Eq.~\eqref{eq:sheaf-aw}. There \(\mu_\sigma\)
pairs two cochain values after co-restriction to a common simplex.
Here \(\diamond\) pairs two linear functionals on a common simplex
\emph{before} evaluation. The exterior product combines their face
directions, and \(\alpha\otimes\beta\) reads the resulting coefficient
in \(V\otimes W\). Thus \(\ell\diamond m\) is a single linear readout
of a degree-\((p+s)\) field.

\paragraph{From two edges to one face.}
On the ordered triangle \([0,1,2]\), take the edge functionals
\(\ell=(e_1-e_0)\otimes\alpha\) and \(m=(e_2-e_1)\otimes\beta\) in a common frame. Since \((e_1-e_0)\wedge(e_2-e_1)=(e_1-e_0)\wedge(e_2-e_0)\), Eq.~\eqref{eq:parity-pairing} gives
\[
 (\ell\diamond m)(x)=(\alpha\otimes\beta)\bigl(x([0,1,2])\bigr),
 \qquad x\in Z^2(\Delta^2;V\otimes W).
\]
Figure~\ref{fig:diamond-triangle} compares the two evaluation rules on the same ordered triangle. The ordinary cup product reads one bit from each of two one-form fields \(a,b\) and multiplies the results to obtain \(\ell(a)m(b)\). The \(\diamond\)-pairing first combines the functionals and then reads one bit, \((\ell\diamond m)(x)\), from a two-form field \(x\). The face variable \(x_{012}\) is an independent input.

\begin{figure}[!htbp]
\centering
\begin{tikzpicture}[x=1cm,y=1cm,font=\small,
  wire/.style={line width=.65pt},
  gate/.style={draw=black!75,fill=white,minimum width=8mm,minimum height=5.8mm,inner sep=1pt},
  bit/.style={inner sep=1pt,font=\small},
  vertex/.style={inner sep=2.75pt,font=\footnotesize}]
\definecolor{edgeA}{HTML}{185894}
\definecolor{edgeB}{HTML}{107567}
\definecolor{faceInk}{HTML}{A74815}
\draw[black!25] (7.2,-.94)--(7.2,2.62);
\foreach \side/\shiftx in {0/0,1/7.7}{
 \begin{scope}[xshift=\shiftx cm]
 \coordinate (v0) at (0,0);
 \coordinate (v1) at (1.38,1.56);
 \coordinate (v2) at (2.76,0);
 \ifnum\side=0
  \node[font=\small\bfseries] at (3.35,2.39) {(a) Ordinary cup product};
  \draw[black!40,dashed] (v0)--(v2);
  \draw[edgeA,line width=1.4pt] (v0)--(v1) node[midway,above left=2pt,bit] {\(a_{01}\)};
  \draw[edgeB,line width=1.4pt] (v1)--(v2) node[midway,above right=2pt,bit] {\(b_{12}\)};
  \draw[wire,edgeA] (4.60,1.23) node[left] {\(\ket{a_{01}}\)} -- (6.68,1.23);
  \draw[wire,edgeB] (4.60,.33) node[left] {\(\ket{b_{12}}\)} -- (6.68,.33);
  \draw[wire] (5.64,1.23)--(5.64,.33);
  \fill[edgeA] (5.64,1.23) circle (2.55pt);
  \node[gate,draw=edgeB,text=edgeB] at (5.64,.33) {\(R_h\)};
  \node at (3.35,-.65) {Two edge qubits \(\quad e^{i\theta\,a_{01}b_{12}}\)};
 \else
  \node[font=\small\bfseries] at (3.35,2.39) {(b) \(\diamond\)-pairing};
  \filldraw[fill=faceInk!11,draw=faceInk,line width=.9pt] (v0)--(v1)--(v2)--cycle;
  \path (v0)--(v1) node[midway,above left=2pt,bit] {\(\ell\)};
  \path (v1)--(v2) node[midway,above right=2pt,bit] {\(m\)};
  \node[text=faceInk] at (1.38,.54) {\(x_{012}\)};
  \draw[wire,faceInk] (4.60,.78) node[left] {\(\ket{x_{012}}\)} -- (6.68,.78);
  \node[gate,draw=faceInk,text=faceInk] at (5.64,.78) {\(R_h\)};
  \node at (3.35,-.65) {One face qubit \(\quad e^{i\theta\,x_{012}}\)};
 \fi
 \foreach \k/\pos in {0/below left,1/above,2/below right}{
  \fill (v\k) circle (1.45pt) node[\pos,vertex] {\(\k\)};
 }
 \end{scope}
}
\end{tikzpicture}
\caption{Local phases for scalar binary fields with \(\theta=2\pi/2^h\). Both diagrams use the Alexander--Whitney split at vertex \(1\). (a) The edge bits \(a_{01},b_{12}\) supply the inputs to a controlled \(R_h\). (b) The edges specify functionals \(\ell,m\). Their pairing reads the independent face bit \(x_{012}\), on which a single \(R_h\) acts.}\label{fig:diamond-triangle}
\end{figure}
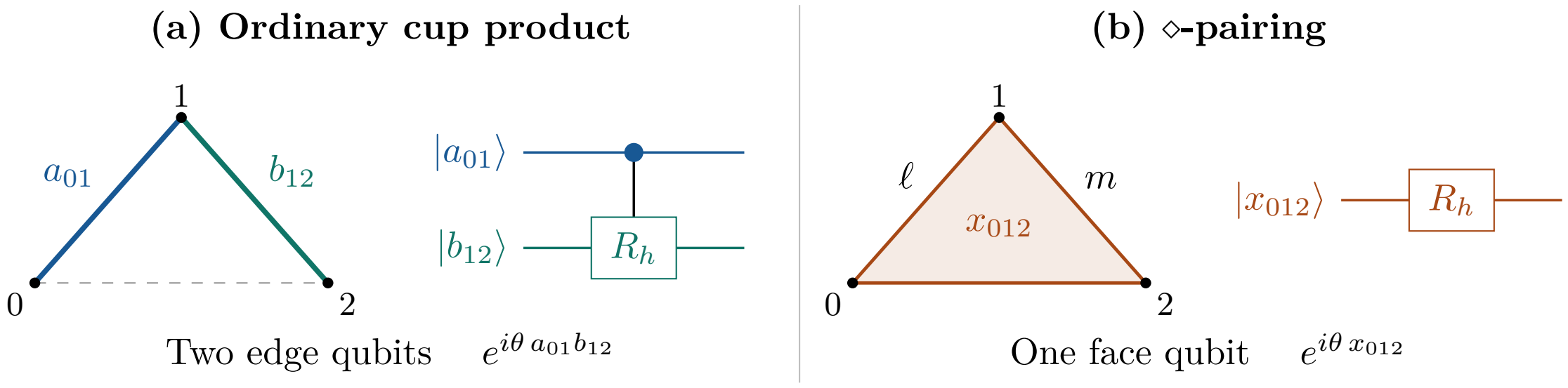

\paragraph{Extension to weighted parities.}
Write \(\epsilon:\F_2\to\Z/2^h\) for the map taking a bit to the integer zero or one. The assignment
\[
 (\epsilon\circ\ell)\otimes(\epsilon\circ m)
 \longmapsto\epsilon\circ(\ell\diamond m)
\]
induces a pairing \(A_p^n(V)\otimes A_s^n(W)\to A_{p+s}^n(V\otimes W)\) over \(\Z/2^h\).
To check a relation in the first argument, fix \(m\) and an argument \(x\in K_{p+s}(V\otimes W)_n\). The map \(\ell\mapsto(\ell\diamond m)(x)\) is binary linear. Finite-dimensional duality gives a single \(y=y(m,x)\in K_p(V)_n\) representing that map. Hence for every relation \(\sum_\ell a_\ell(\epsilon\circ\ell)=0\) of functions modulo \(2^h\),
\begin{equation}\label{eq:parity-relation}
 \sum_\ell a_\ell\epsilon((\ell\diamond m)(x))
       =\sum_\ell a_\ell\epsilon(\ell(y))=0 .
\end{equation}
The same argument in the other variable proves bilinearity over \(\Z/2^h\). The proof uses linearity on the indices of the readouts, without assuming additivity of the bit lift. The wedge commutes with vertex maps and the tensor product commutes with changes of coefficient frame.

\paragraph{The vertical cup product.}
To form the vertical cup product, use the same front and back faces as in Sec.~\ref{sec:sheaf-products}. For fiber cochains of degrees \(b,b'\), let \(r_F,r_B\) restrict simplex data to \([0,\ldots,b]\) and \([b,\ldots,b+b']\), respectively. In a common frame, the product of two parity readouts on a single \((p+s)\)-cocycle \(x\) is
\[
 \bigl((\epsilon\circ\ell)\smile_\diamond^{\mathrm v}(\epsilon\circ m)\bigr)(x)
 =\epsilon\!\left(\bigl((\ell\circ r_F)\diamond(m\circ r_B)\bigr)(x)\right).
\]
The restrictions extend the two functionals to the full simplex before \(\diamond\) pairs them. In particular, two edge readouts give one face readout on a two-form field. Naturality of the pairing gives the signed Leibniz rule.

Let a finite group $G$ act on $V$. Use the bisimplicial Borel model with $(a,b)$-entries $G^a\times K_p(V)_b$. The first horizontal face changes coefficient frame by the first group element. Its diagonal classifies a flat $G$ background together with a twisted simplicial $p$-cocycle. At $p=1$ it is the nerve of $V\rtimes G$: transport all successive data to the initial frame to pass between the two descriptions.

Write \(\mathcal B_{a,b}=G^a\times K_p(V)_b\) for this bisimplicial model. The horizontal degree \(a\) records the background and the vertical degree \(b\) records the field. We use normalized cochains with coefficients in \(\Z/2^h\).

For each packet \(L=A,B\), let \(\rho_L:I_L\rtimes G_L\to G_L\) be the projection and \(j_{0,L}\) the zero section of Sec.~\ref{sec:h-seed}. Remove the part of the cocycle that depends only on the background by setting
\begin{equation}\label{eq:packet-normalization}
 \widetilde W_h^{(L)}
   =W_h^{(L)}-\rho_L^*j_{0,L}^*W_h^{(L)} .
\end{equation}
The bisimplicial Eilenberg--Zilber theorem relates the diagonal and total complexes~\cite[pp.~8--9]{ezbisimplicial}. Pullback along the \emph{shuffle map} \(\mathrm{Sh}\) and the \emph{Alexander--Whitney map} \(\mathrm{AW}\) reverses the chain maps' directions. In degree \(n\) the resulting cochain maps are
\[
\begin{aligned}
 \mathrm{Sh}^* &: C^n(\operatorname{diag}\mathcal B)
    \longrightarrow \operatorname{Tot}^n C(\mathcal B)
    =\bigoplus_{a+b=n} C^{a,b}(\mathcal B),\\
 \mathrm{AW}^* &: \operatorname{Tot}^n C(\mathcal B)
    \longrightarrow C^n(\operatorname{diag}\mathcal B).
\end{aligned}
\]
Both maps commute with the coboundary, reduction and group pullback. Their summands act on the field by simplex maps and group transports, all binary linear, so they preserve the parity subgroups \(C^a(G;A_p^b(V))\) and their diagonal counterparts.

\paragraph{The shuffle map.}
A square \(\Delta^1\times\Delta^1\) illustrates why the shuffle map is a
\emph{signed} sum. Write \(ij=(i,j)\) for a vertex. From \(00\) to \(11\)
we can take a horizontal step \(H\) followed by a vertical step \(V\), or
reverse the order. The two paths give the ordered triangles in
Fig.~\ref{fig:shuffle-square}. With the horizontal direction first in
the product orientation,
\[
 \mathrm{Sh}(\Delta^1\times\Delta^1)
    =[00,10,11]-[00,01,11].
\]
The minus sign makes the common diagonal cancel in the boundary.
It matters for our phases modulo \(2^h\).

\begin{figure}[!htb]
\centering
\begin{tikzpicture}[scale=.85,transform shape,x=1cm,y=1cm,>=stealth,font=\footnotesize,
 border/.style={draw=black!45,line width=.6pt},
 shstep/.style={->,line width=1.35pt,shorten >=1.5pt,shorten <=1.5pt},
 corner/.style={inner sep=2pt},title/.style={font=\small\bfseries}]
\definecolor{shblue}{HTML}{185894}
\definecolor{shorange}{HTML}{B04B15}
\foreach \x/\k in {0/0,4.85/1,9.70/2}{
 \begin{scope}[xshift=\x cm]
  \draw[border] (0,0) rectangle (2.38,2.38);
  \ifnum\k<2
   \filldraw[fill=shblue!14,draw=shblue,line width=.65pt]
    (0,0)--(2.38,0)--(2.38,2.38)--cycle;
  \fi
  \ifnum\k=1\else
   \filldraw[fill=shorange!14,draw=shorange,line width=.65pt]
    (0,0)--(0,2.38)--(2.38,2.38)--cycle;
  \fi
  \draw[black!70,line width=.75pt] (0,0)--(2.38,2.38);
  \ifnum\k=0
   \node[title] at (1.19,3.06) {Product of two edges};
   \node[shblue] at (1.65,.69) {\(HV\)};
   \node[shorange] at (.69,1.65) {\(VH\)};
   \node[below] at (1.19,-.46) {Background};
   \node[rotate=90] at (-.43,1.19) {Field};
  \fi
  \ifnum\k=1
   \node[title] at (1.19,3.06) {Horizontal first};
   \draw[shstep,shblue] (0,0)--(2.38,0) node[midway,below] {\(H\)};
   \draw[shstep,shblue] (2.38,0)--(2.38,2.38) node[midway,right] {\(V\)};
   \node at (1.19,-.69) {\([00,10,11]\)};
  \fi
  \ifnum\k=2
   \node[title] at (1.19,3.06) {Vertical first};
   \draw[shstep,shorange] (0,0)--(0,2.38) node[midway,left] {\(V\)};
   \draw[shstep,shorange] (0,2.38)--(2.38,2.38) node[midway,above] {\(H\)};
   \node at (1.19,-.69) {\([00,01,11]\)};
  \fi
  \foreach \i/\j/\pos in {0/0/below left,1/0/below right,0/1/above left,1/1/above right}{
   \fill (2.38*\i,2.38*\j) circle (1.45pt);
   \node[corner,\pos] at (2.38*\i,2.38*\j) {\(\i\j\)};
  }
 \end{scope}
}
\node[font=\Large] at (3.62,1.19) {\(\xrightarrow{\ \mathrm{Sh}\ }\)};
\node[font=\Large] at (8.46,1.19) {\(-\)};
\end{tikzpicture}
\caption{The two \((1,1)\)-shuffles. The arrows order the vertices of each
triangle. The path \(HV\) gives the product orientation, while \(VH\)
reverses it. To evaluate \(\mathrm{Sh}^*W\) on the square, subtract the
value of \(W\) on the orange triangle from its value on the blue one.}
\label{fig:shuffle-square}
\end{figure}
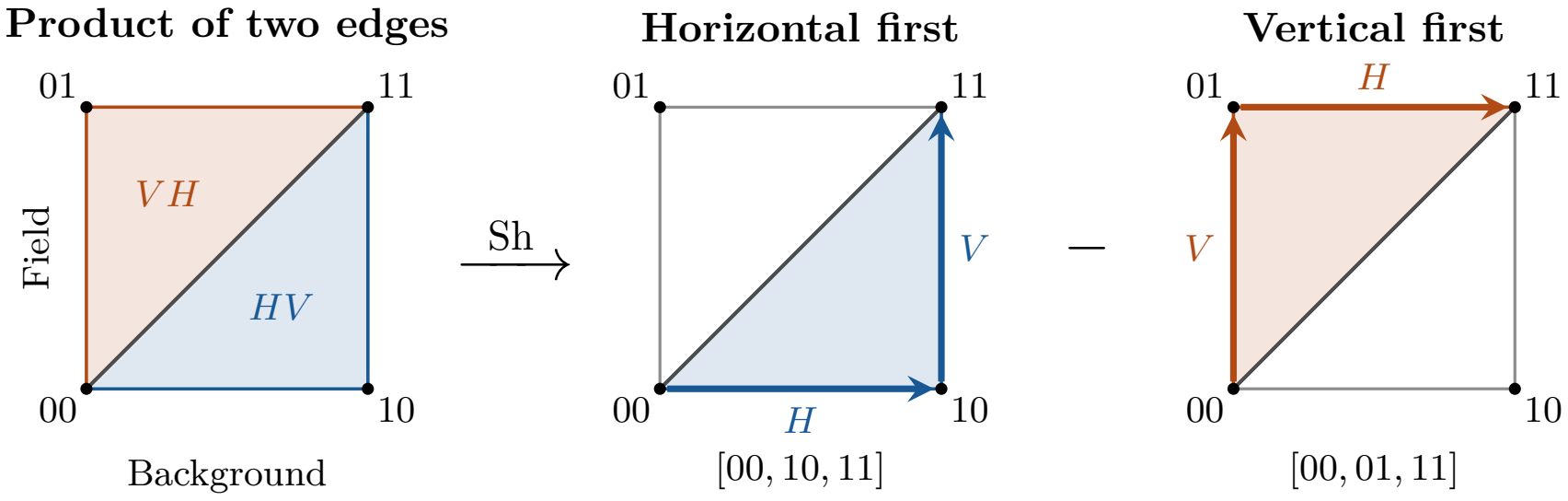

In general, an \((a,b)\)-shuffle \(w\) interleaves \(a\) horizontal and
\(b\) vertical steps. Its successive vertices define two order-preserving
maps \(r_w:[n]\to[a]\) and \(s_w:[n]\to[b]\), where \(n=a+b\) and
\([n]=\{0,\ldots,n\}\). Their values at \(k\) count the horizontal and
vertical steps among the first \(k\) steps. For \(z\in\mathcal B_{a,b}\),
the pullback \((r_w,s_w)^*z\) is a diagonal \(n\)-simplex. Thus
\[
 (\mathrm{Sh}^*W)^{a,b}(z)
   =\sum_{w\in\mathrm{Sh}(a,b)}
      (-1)^{\mathrm{inv}(w)}W\bigl((r_w,s_w)^*z\bigr),
\]
where \(\mathrm{inv}(w)\) counts pairs in which a vertical step precedes
a horizontal one. For \(W=\widetilde W_h^{(L)}\), this gives the component
with background degree \(a\) and field degree \(b=h-a\).

\paragraph{The full \(\diamond\)-cup product.}
The product \(\smile_\diamond\) combines the horizontal group cup product with the vertical product \(\smile_\diamond^{\mathrm v}\). Pull the group variables of \(P\) and \(Q\) back along the respective projections of \(G_A\times G_B\). Write \(\mathbf g_{u:v}=(g_{u,u+1},\ldots,g_{v-1,v})\), with the empty tuple for \(u=v\), and let \(g_{0i}=g_{01}\cdots g_{i-1,i}\), with \(g_{00}=1\). For total cochains \(P,Q\) with components \(P^{i,j},Q^{k,l}\), define
\begin{equation}\label{eq:full-diamond}
 (P\smile_\diamond Q)^{r,s}(\mathbf g_{0:r})
 =\sum_{\substack{i+k=r\\j+l=s}}
 (-1)^{jk}\,P^{i,j}(\mathbf g_{0:i})
 \smile_\diamond^{\mathrm v}
 \bigl(g_{0i}\cdot Q^{k,l}(\mathbf g_{i:r})\bigr).
\end{equation}
The sign comes from moving the vertical degree \(j\) past the horizontal degree \(k\). The transport \(g_{0i}\) puts both readouts in the same frame via \((g\cdot q)(z)=q(g^{-1}\cdot z)\).

In Eq.~\eqref{eq:twisted-universal}, \(\mathrm{Sh}^*\) splits each degree-\(h\) cocycle into components of bidegree \((a,b)\) with \(a+b=h\). Equation~\eqref{eq:full-diamond} pairs these components, and \(\mathrm{AW}^*\) returns a degree-\(2h\) cocycle on the diagonal.

\begin{definition}[Twisted Pontryagin power]\label{def:twisted-power}
For a flat \(G_A\times G_B\) background \(\gamma\) on a simplicial complex \(X\), let \(I_\gamma\) be the local system with fiber \(I_A\otimes_{\F_2}I_B\) and the two translation actions. Using the normalized cocycles of Eq.~\eqref{eq:packet-normalization}, define the universal cochain
\begin{equation}\label{eq:twisted-universal}
 U=\mathrm{AW}^*\!\left(
   \mathrm{Sh}^*\widetilde W_h^{(A)}
   \smile_\diamond
   \mathrm{Sh}^*\widetilde W_h^{(B)}
 \right).
\end{equation}
For a single twisted two-cocycle \(a\in Z^2(X;I_\gamma)\), let \(f_{\gamma,a}\) be the simplicial map classifying \((\gamma,a)\) in the diagonal Borel model with fiber \(K_2(I_A\otimes_{\F_2} I_B)\). The \emph{twisted Pontryagin power} at level \(h\) is
\begin{equation}\label{eq:twisted-power}
 \fP^{\rm tw}_{h,\gamma}(a)
     := f_{\gamma,a}^*U \ \in Z^{2h}(X;\Z/2^h).
\end{equation}
\end{definition}

\paragraph{Evaluation on a simplex.}
The outer \(\mathrm{AW}^*\) in Eq.~\eqref{eq:twisted-universal} uses the same face splitting as Eq.~\eqref{eq:sheaf-aw}, now in the two simplicial directions. Write \(\Psi=\sum_{r+s=2h}\Psi^{r,s}\) for the total cochain inside the parentheses. We use the total differential \(\delta_{\rm hor}+(-1)^r\delta_{\rm vert}\) in horizontal degree \(r\). On an ordered simplex \(\sigma=[v_0,\ldots,v_{2h}]\), write \(g_{ij}\) for the background transport from \(v_j\) to \(v_i\). Express all face values in the frame of \(v_0\) by setting \(x_{ijk}=g_{0i}\cdot a_{ijk}\), where \(a_{ijk}\) is initially based at \(v_i\). Then
\begin{equation}\tag{\ref*{eq:twisted-power}$\prime$}\label{eq:aw-simplex}
 \fP^{\rm tw}_{h,\gamma}(a)(\sigma)
 =\sum_{r=0}^{2h}\Psi^{r,2h-r}\!\left(
  g_{01},\ldots,g_{r-1,r}\,;\,
  x\big|_{[v_r,\ldots,v_{2h}]}\right).
\end{equation}
Each summand takes the background on the front \(r\)-face and the field on the complementary back face. The latter already uses the common frame, so no further transport is needed. For \(r=2h-2\), for instance, the entire field argument is the single triangle value \(x_{2h-2,2h-1,2h}\). On the arithmetic complex we use the local view in each cube and sum over its oriented staircase simplices as in Sec.~\ref{sec:tp}.

For each summand of Eq.~\eqref{eq:aw-simplex}, compute \(\Psi^{r,2h-r}\) by Eq.~\eqref{eq:full-diamond} with \(P=\mathrm{Sh}^*\widetilde W_h^{(A)}\) and \(Q=\mathrm{Sh}^*\widetilde W_h^{(B)}\). In the term with vertical degrees \(j,l\), the product \(\smile_\diamond^{\mathrm v}\) splits the field face \([v_r,\ldots,v_{2h}]\) at \(v_{r+j}\).

Applying the two Leibniz rules and the cochain comparison maps to Eq.~\eqref{eq:twisted-universal} gives \(\delta U=0\). The two degrees \(h\) add in the total complex, while the two fiber degrees \(1\) add under \(\diamond\). Thus the output has degree \(2h\) and the input is one two-form field. At fixed background \(U\) is an integral sum of binary linear readouts of that field. The construction uses finite tables only through simplicial degree \(2h+1\).

\paragraph{Evaluation on the marked class.}
To evaluate Eq.~\eqref{eq:twisted-power} on the marked class, it suffices here to work modulo two. In the normalized vertical complex the additive readouts on $K_p(V)$ occur only in degree $p$, where the coefficient is $V^*$. This follows from the displayed simplex basis, or the normalized complex of the Eilenberg--Mac Lane simplicial vector space. Thus each factor reduces to a class $\mu_A\in H^{h-1}(G_A;I_A^*)$ or $\mu_B\in H^{h-1}(G_B;I_B^*)$.

Evaluating on a crossed homomorphism $c_A(g)=g\delta_0-\delta_0$ gives the contraction of $\mu_A\smile c_A$. By Theorem~\ref{th:seed} its class is the ordered product of the $h$ binary coordinate characters. For the two successive vertical slots, exterior multiplication gives
\begin{equation}\label{eq:wedge-face}
 (e_1-e_0)\wedge(e_2-e_1)=(e_1-e_0)\wedge(e_2-e_0)
 \quad\text{in } \bigwedge\nolimits^2 B_2 .
\end{equation}
The coefficient is one. Only the front edge of the first factor and the back edge of the second enter this product. The product cocycle thus reduces to $\mu_A\smile\mu_B$ paired with the physical face class.

Take the canonical marked face word
\begin{equation}\label{eq:marked-face}
 u=c_A\smile c_B .
\end{equation}
The pullback of \(U\) along this section represents the ordered $2h$-character product in cohomology. The reordering follows from natural graded commutativity with exchange of coefficient factors. Hence the difference of these two finite mod-two group cochains is a coboundary on the finite group $G_A\times G_B$. This argument requires only its residue. The code-preserving cocycle itself is defined modulo $2^h$.

In the initial frame let \(x\) denote the independent slots \(x_{0ij}\). Write \(\gamma\) for the sequence of finite background increments. Conditioning on its value gives the identity of functions
\begin{equation}\label{eq:finite-normal}
 U(\gamma,x)=\sum_{\beta}{\bf1}_{\gamma=\beta}
            \sum_{\ell}a_{\beta,\ell}\,\epsilon(\ell(x)),
 \qquad a_{\beta,\ell}\in\Z/2^h .
\end{equation}
\end{subequations}
\subsection{The twisted \texorpdfstring{\(2h\)}{2h}-torus as a topological primitive}\label{sec:torus-power}

A \emph{topological primitive} in the sense of Ref.~\cite{companion} consists
of a closed manifold, a cohomology operation and a fundamental class on
which the operation has a nontrivial evaluation. We extend this notion to
local coefficients by including a fixed flat background \(\gamma\) on the
manifold. The background determines how the coefficients of the dynamical
field transform around closed loops. For the twisted Pontryagin power
the primitive is
\[
 \bigl((T^{2h},\gamma),\,\fP^{\rm tw}_{h,\gamma},\,[T^{2h}]\bigr).
\]
Table~\ref{tab:gate-primitives} compares the three intersection mechanisms
of Fig.~\ref{fig:mutual-self} at general level \(h\).

\begin{table}[!htb]
\centering
\small
\setlength{\tabcolsep}{4pt}
\renewcommand{\arraystretch}{1.14}
\begin{tabular*}{\linewidth}{@{\extracolsep{\fill}}lccc@{}}
\toprule
 & Cup product & Higher Pontryagin power & Twisted Pontryagin power \\
\midrule
Manifold primitive & \(T^h\) & \(\CP^{2^{h-1}}\) & \(T^{2h}\) \\
Real dimension & \(h\) & \(2^h\) & \(2h\) \\
Gauge fields & \(h\) one-forms & One two-form & One two-form \\
Coefficients of the fields & Constant & Constant & Twisted by \(\gamma\) \\
Intersection & Mutual & Self-intersection & Twisted self-intersection \\
Logical gate & \(C^{h-1}Z\) & \(R_h\) & \(R_h\) \\
Code family & Product codes & Symmetric product codes \cite{companion} & Arithmetic projective codes \\
\bottomrule
\end{tabular*}
\caption{Topological primitives for diagonal gates at level \(h\ge3\).
At \(h=3\), the cup product on \(T^3\) gives \(\CCZ\), while the two
Pontryagin operations give \(T\) on \(\CP^4\) and the twisted \(T^6\),
respectively. The last row lists code families that realize the corresponding
intersection mechanisms.}\label{tab:gate-primitives}
\end{table}

The case \(h=3\) illustrates the role of the twist. Write
\(T^6=Q_1\times Q_2\times Q_3\), where each \(Q_i\) is a two-torus.
Fixing one factor at a time gives three four-dimensional subtori meeting
at a single point. They represent distinct ordinary homology classes.
Indeed, every binary degree-two class on a torus has square zero, since
the cohomology ring is exterior on the degree-one generators.
The key observation is that the three dual classes arise by applying
different coefficient projections to \emph{one} twisted logical class.
We construct this class for general \(h\).

\paragraph{Twisted boundary conditions.}
Write
\[
 X=T_A^h\times T_B^h=\prod_{i=1}^h Q_i,\qquad
 Q_i=S^1_{A,i}\times S^1_{B,i}.
\]
For \(L=A,B\), label the sheets of the cover
\(\mathbb R^h/(2^h\mathbb Z^h)\to T_L^h=\mathbb R^h/\mathbb Z^h\)
by \(D_L=(\Z/2^h)^h\). A triangle carries a binary array indexed by
\((s,t)\in D_A\times D_B\) with even parity in every row and column.
These arrays form \(I_A\otimes I_B\). Let \(\tau_{A,i}\) and
\(\tau_{B,i}\) shift the first and second labels, respectively, by the
\(i\)th unit vector \(\varepsilon_i\). For example,
\(\tau_{A,i}e_{s,t}=e_{s+\varepsilon_i,t}\) on the array entries.
On the universal cover a lifted triangle \(\widetilde\sigma\) and its
translate by one period \(\mathbf e_{L,i}\) obey
\[
 a(\widetilde\sigma+\mathbf e_{L,i})
     =\tau_{L,i}\,a(\widetilde\sigma).
\]
The spatial manifold is still the ordinary torus \(T^{2h}\). The twist
specifies how to identify the \emph{coefficients} on opposite sides of a
cut.

\begin{figure}[!htb]
\centering\small
\resizebox{.74\linewidth}{!}{%
\begin{tikzpicture}[x=1cm,y=1cm,font=\small,>=stealth]
\definecolor{tblue}{HTML}{185894}
\definecolor{tgreen}{HTML}{107567}
\definecolor{trust}{HTML}{B04B15}
\definecolor{tgrey}{HTML}{515D70}
\node[font=\small\bfseries] at (3.21,10.35) {(a) M\"obius strip};
\node[font=\small\bfseries] at (10.56,10.35) {(b) Twisted torus code};
\node[font=\footnotesize] at (3.21,9.80) {\(u\mapsto -u\)};
\node[font=\footnotesize] at (10.56,9.80) {\(s_1\mapsto s_1+1\bmod 8\)};
% Parallel projection of a ruled strip with a half-twist.
\begin{scope}[shift={(3.21,7.68)}]
\def\ribbonpoint#1#2{({(2.26+(#2)*.53*cos((#1+270)/2))*cos(#1)},
  {.48*(2.26+(#2)*.53*cos((#1+270)/2))*sin(#1)+.48*(#2)*sin((#1+270)/2)})}
\foreach \angle in {87,84,...,-90,93,96,...,270}{
  \pgfmathsetmacro{\nextA}{\angle+(\angle>90 ? -3:3)}
  \pgfmathtruncatemacro{\shadeval}{round(24+14*sin(\angle+25))}
  \filldraw[fill=tblue!\shadeval,draw=tblue!\shadeval,line width=.4pt]
     \ribbonpoint{\angle}{-1} -- \ribbonpoint{\angle}{1}
    --\ribbonpoint{\nextA}{1} -- \ribbonpoint{\nextA}{-1} --cycle;
  \foreach \side in {-1,1}
    \draw[tblue!90!black,line width=.68pt,line cap=round]
       \ribbonpoint{\angle}{\side} -- \ribbonpoint{\nextA}{\side};
  \pgfmathtruncatemacro{\tickindex}{mod(\angle+360,15)}
  \ifnum\tickindex=0
   \draw[tblue!50,line width=.28pt] \ribbonpoint{\angle}{-1} -- \ribbonpoint{\angle}{1};
  \fi
}
\definecolor{cred}{HTML}{C52836}
\draw[tblue,line width=1.2pt] plot[domain=-146:207,samples=150,variable=\z] ({2.26*cos(\z)},{1.0848*sin(\z)});
% The seam x=0 is at the back. The crossing x=1/2 faces the reader.
\foreach \lo/\hi in {-90/90,90/270}{
 \draw[cred,line width=1.15pt,line cap=round,preaction={draw=white,line width=2.1pt}]
 plot[domain=\lo:\hi,samples=85,variable=\z]
 ({(2.26+.53*.78*tanh(3*sin((\z+90)/2))*cos((\z+270)/2))*cos(\z)},
 {.48*(2.26+.53*.78*tanh(3*sin((\z+90)/2))*cos((\z+270)/2))*sin(\z)+.48*.78*tanh(3*sin((\z+90)/2))*sin((\z+270)/2)});
}
\filldraw[black,draw=white,line width=.7pt] (0,-1.0848) circle (.088);
\node[font=\scriptsize] at (0,-1.92) {\(x=1/2\)};
\draw[black!70,thin] (0,-1.72)--(0,-1.20);
\draw[tblue,line width=1.2pt] (-1.24,0)--(-.72,0) node[right,font=\footnotesize] {\(C\)};
\draw[cred,line width=1.2pt] (.10,0)--(.62,0) node[right,font=\footnotesize] {\(C_\epsilon\)};
\end{scope}
\draw[tgrey!40] (6.25,5.72)--(6.25,9.94);
\begin{scope}[shift={(7.66,6.18)}]
\fill[tblue!6,rounded corners=2pt] (3.62,-.21) rectangle (5.69,2.87);
\foreach \k in {0,...,7}{
  \pgfmathsetmacro{\yy}{.38*(7-\k)}
  \draw[tgrey!55] (0,\yy)--(3.62,\yy);
  \node[anchor=east,font=\scriptsize] at (-.1,\yy) {\(\k\)};
  \node[anchor=west,font=\scriptsize] at (5.78,\yy) {\(\k\)};
  \fill[tgrey] (0,\yy) circle (.045);
  \fill[tgrey] (5.69,\yy) circle (.045);
}
\draw[trust,thick] (0,0)--(3.62,0);
\draw[trust,thick,->] (3.62,0)..controls(4.61,0)and(4.68,2.66)..(5.62,2.66);
\foreach \k in {0,...,6}{
 \pgfmathsetmacro{\yy}{.38*(7-\k)}
 \ifnum\k=0\colorlet{stepcolor}{tblue}\else\colorlet{stepcolor}{tgrey!80}\fi
 \draw[stepcolor,->,line width=.68pt,preaction={draw=white,line width=2.4pt}]
 (3.62,\yy)..controls(4.42,\yy)and(4.88,\yy-.38)..(5.62,\yy-.38);
}
\draw[tblue,thick] (0,2.66)--(3.62,2.66);
\foreach \x/\yy/\col in {0/0/trust,0/2.66/tblue,5.69/2.28/tblue,5.69/2.66/trust}
 \fill[\col] (\x,\yy) circle (.065);
\node[font=\scriptsize,tgrey] at (1.8,3.04) {Parallel sheets};
\node[font=\scriptsize,tgrey] at (4.655,3.04) {Seam};
\draw[->,tgrey,thick] (0,-.41)--(5.69,-.41)
 node[midway,fill=white,font=\scriptsize,inner sep=1.5pt] {One period of \(S^1_{A,1}\)};
\end{scope}
\draw[tgrey!40] (.25,5.28)--(14.48,5.28);
\node[font=\small\bfseries] at (7.35,4.79) {(c) Three projections of one class};
\begin{scope}[xshift=-2.2cm]
\node[draw=tgrey!80,rounded corners=3pt,fill=tgrey!6,inner sep=5pt] (u) at (4.99,2.49) {\([u]\)};
\foreach \i/\y/\col in {1/3.50/tblue,2/2.49/trust,3/1.48/tgreen}{
 \draw[->,\col,line width=.7pt] (u.east) -- (6.65,\y)
   node[pos=.58,above=1pt,fill=white,inner sep=1pt] {\(\Lambda_{\i}\)};
 \node[text=\col] at (7.28,\y) {\(\Sigma_{\i}\)};
}
\foreach \j/\x in {1/8.98,2/11.36,3/13.74}{
 \node[font=\footnotesize] at (\x,4.03) {\(Q_{\j}\)};
 \foreach \i/\y/\col in {1/3.50/tblue,2/2.49/trust,3/1.48/tgreen,4/.27/tgrey}{
  \begin{scope}[shift={(\x,\y)}]
   \ifnum\i=\j \def\fixed{1}\else\ifnum\i=4 \def\fixed{1}\else\def\fixed{0}\fi\fi
   \ifnum\fixed=1
    \colorlet{rim}{tgrey!50}\colorlet{body}{tgrey!4}
   \else
    \colorlet{rim}{\col}\colorlet{body}{\col!24}
   \fi
   \draw[rim,fill=body,line width=.6pt] (0,0) ellipse (.83 and .36);
   \draw[rim,fill=white,line width=.55pt] (-.34,.04)
     ..controls(-.22,.19)and(.22,.19)..(.34,.04)
     ..controls(.22,-.07)and(-.22,-.07)..cycle;
   \draw[rim,thin] (-.43,.10)..controls(-.28,-.10)and(.28,-.10)..(.43,.10);
   \ifnum\fixed=1 \fill[\col] (.49,-.125) circle (.077);\fi
   \ifnum\j<3 \node[tgrey] at (1.19,0) {\(\times\)};\fi
  \end{scope}
 }
}
\draw[tgrey!60] (6.53,.92)--(14.66,.92);
\node[anchor=east] at (7.88,.27) {\(\Sigma_1\cap\Sigma_2\cap\Sigma_3\)};
\end{scope}
\end{tikzpicture}}
\caption{The twisted torus code on \(T^6\). (a) The core \(C\) (blue) and its homologous perturbation
\(C_\epsilon\) (red) intersect once (black dot). The gap in the blue curve indicates a hidden segment in projection. (b) The cut circle
\(S^1_{A,1}\) carries eight internal sheet labels. The seam implements
the cyclic shift, including \(0\to1\) (blue) and \(7\to0\) (orange).
(c) Each row represents the Poincar\'e dual
\(\Sigma_i\) of a projection of the same twisted class \([u]\).
A dot fixes \(p_i\) and a shaded torus is free to vary. The bottom row
shows the unique common point.}\label{fig:torus-power}
\end{figure}
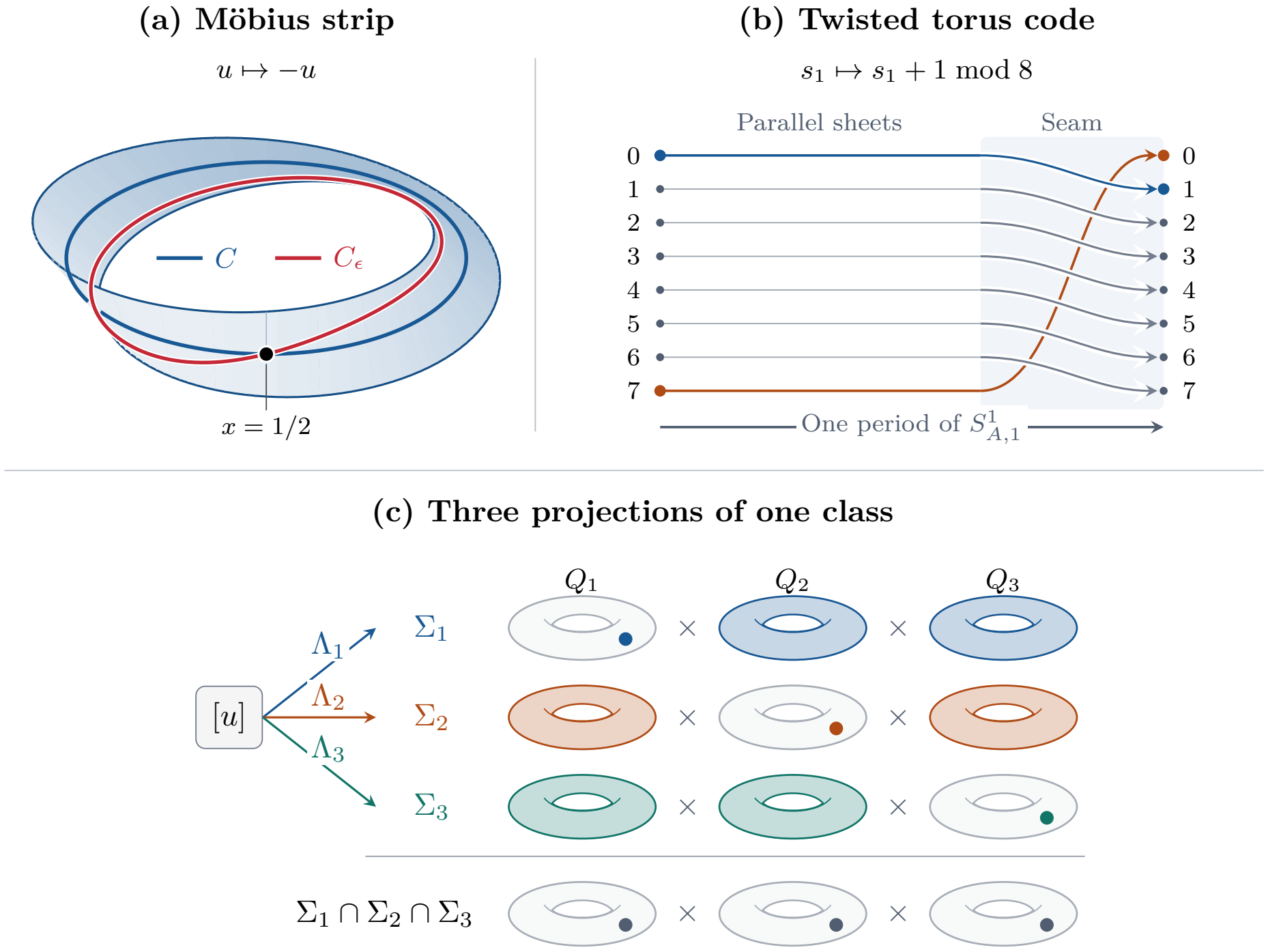

\paragraph{Self-intersection on a M\"obius strip.}
To see how a gluing rule can affect intersections, consider the strip
\(M=([0,1]\times[-1,1])/{\sim}\), with \((0,u)\sim(1,-u)\).
Figure~\ref{fig:torus-power}(a) shows its core \(C\) and a small
perturbation \(C_\epsilon\), parametrized by
\[
 C(x)=[x,0],\qquad C_\epsilon(x)=[x,\epsilon\cos(\pi x)],
 \qquad 0\leq x\leq 1,\quad 0<\epsilon<1.
\]
The opposite endpoint displacements make \(C_\epsilon\) a closed curve.
Shrinking \(\epsilon\) to zero gives a homotopy to \(C\). The two curves
cross transversely just once, at \(x=1/2\), so the mod-two
self-intersection is
\[
 [C]\cdot[C]=\#(C\cap C_\epsilon)\bmod 2=1.
\]
Indeed, a transverse displacement with opposite nonzero endpoint values
must change sign an odd number of times. On a cylinder a constant
nonzero displacement would give a disjoint representative.

\paragraph{From reflection to sheet permutation.}
In the torus code the base remains periodic. The analogue of the
reflection \(u\mapsto -u\) is a permutation of the internal sheet
labels after one circuit of a spatial circle. For \(h=3\)
(Fig.~\ref{fig:torus-power}(b)), cut \(S^1_{A,1}\) at one point and keep all sheet coordinates
except \(s_1\) fixed. In the convention above, the entry on sheet \(k\)
at one end is identified with the entry on sheet \(k+1\bmod 8\) at the
other. In components,
\[
 a_{s+\varepsilon_1,t}(\widetilde\sigma+\mathbf e_{A,1})
       =a_{s,t}(\widetilde\sigma).
\]
Thus sheet \(0\) goes to sheet \(1\) and sheet \(7\) goes to sheet \(0\).
It takes eight windings to restore a sheet label. The shifts permute
whole rows or columns of the array and preserve the even-parity constraints.
In general the commuting shifts define the flat background \(\gamma\)
and the local coefficient system \(I_\gamma\).

Choose a binary basis of the array space and put one qubit on each triangle
for each basis coordinate. The CSS complex is
\[
 C^1(X;I_\gamma)\xrightarrow{d_\gamma} C^2(X;I_\gamma)
                 \xrightarrow{d_\gamma} C^3(X;I_\gamma).
\]
The coboundary transports the face arrays into a common frame before
adding them. In a frame fixed on the cut domain, a face crossing the
seam contributes its shifted array \(\tau_{A,1}a\), or
\(\tau_{A,1}^{-1}a\) for the opposite crossing. The \(Z\) checks impose \(d_\gamma a=0\), and the \(X\) checks
generate \(a\mapsto a+d_\gamma b\). As in Sec.~\ref{sec:cpn}, the logical
basis is therefore labeled by \(H^2(X;I_\gamma)\). The holonomy enters
both check matrices through \(d_\gamma\). A change of local frames
conjugates each loop holonomy and hence cannot remove a nonidentity
sheet translation. The twist is thus part of the code itself.

\paragraph{A single logical class.}
Following the sheet initially labeled \(0\) around a loop of translation
\(g\) gives the difference \(c_L(g)=e_g-e_0\). Although this difference
is even, the single indicator \(e_0\) has odd weight and cannot serve as
a primitive in \(I_L\). The marked cocycle \(u=c_A\smile c_B\) of
Eq.~\eqref{eq:marked-face} has a simple form. For nonzero steps \(g\) in \(A\) and \(k\) in \(B\) its four
entries form a rectangle,
\[
 (e_g-e_0)\otimes(e_k-e_0)=e_{g,k}+e_{g,0}+e_{0,k}+e_{0,0}.
\]
To read out the \(i\)th coordinate of each translation, set
\[
 \lambda_{L,i}(z)=\sum_{s\in D_L}(s_i\bmod 2)\,z_s,\qquad
 \Lambda_i=\lambda_{A,i}\otimes\lambda_{B,i}.
\]
Translating \(z\in I_L\) adds a multiple of \(\sum_s z_s=0\) to
\(\lambda_{L,i}(z)\). Hence \(\Lambda_i\) commutes with transport and
maps twisted coboundaries to ordinary coboundaries. Since
\(\lambda_{L,i}(c_L(g))=g_i\bmod2\), we obtain
\[
 \Lambda_i[u]=\alpha_i\smile\beta_i,\qquad
 \Sigma_i=\{x\in X:x_i=p_i\},\quad p_i\in Q_i,
\]
where \(\alpha_i,\beta_i\) are the binary generators of the two circles
of \(Q_i\) and \(\Sigma_i\) is the Poincar\'e dual of their product.
In particular \([u]\ne0\).

\begin{proposition}[Self-intersection of the twisted torus code]\label{pr:torus-code}
On \(\mathcal L=H^2(X;I_\gamma)\) there is a binary linear functional
\(\ell\) with \(\ell([u])=1\) such that, for every \(v\in\mathcal L\),
\begin{equation}\label{eq:torus-common-bit}
 \Lambda_i(v)=\ell(v)\,\alpha_i\smile\beta_i
 \qquad (1\le i\le h).
\end{equation}
Consequently the ordinary cup product defines a symmetric local pairing
\begin{equation}\label{eq:torus-geom}
 \mathcal I_{\rm geom}(v_1,\ldots,v_h)
 :=\int_{[X]_2}\Lambda_1(v_1)\smile\cdots\smile\Lambda_h(v_h)
 =\prod_{i=1}^h\ell(v_i).
\end{equation}
In particular, the twisted torus code is projective in the sense of
Sec.~\ref{sec:projective-criterion} on triangulations of bounded incidence at fixed \(h\).
\end{proposition}

\begin{proof}
We compute the induced maps on cohomology using the product cell structure
with one vertex and one edge on each circle. Put \(x_i=\tau_{A,i}-1\)
and \(y_j=\tau_{B,j}-1\). In characteristic two the group algebra is
\[
 \F_2[D_A\times D_B]\cong
 \F_2[x_1,\ldots,x_h,y_1,\ldots,y_h]/
 (x_1^{2^h},\ldots,x_h^{2^h},y_1^{2^h},\ldots,y_h^{2^h}).
\]
The fiber \(I_A\otimes I_B\) is the ideal spanned by monomials containing
both an \(x\) and a \(y\). The coefficient of \(x_i y_j\) is precisely
the readout \(\lambda_{A,i}\otimes\lambda_{B,j}\), by expanding
\(e_{s,t}=\prod_k(1+x_k)^{s_k}\prod_l(1+y_l)^{t_l}\).

Identify the cellular cochains with exterior forms in the circle
generators \(\alpha_i,\beta_j\) with coefficients in this ideal.
The two ends of a lifted edge differ by the corresponding translation.
Taking the product differential therefore gives
\[
 d_\gamma a=
 \left(\sum_i x_i\alpha_i+\sum_j y_j\beta_j\right)\wedge a .
\]
Here the exterior algebra records the cell directions. For a cocycle
\(a\) representing \(v\), write its component of bidegree \((1,1)\)
in the two sets of variables as \(\sum_{i,j}x_i y_j A_{ij}\), with
\(A_{ij}\) ordinary binary two-forms. Coboundaries have no such component
since \(d_\gamma\) raises total polynomial degree by one.

The coefficients of \(x_i^2y_j\) and \(x_i y_j^2\) in \(d_\gamma a=0\)
give \(\alpha_i\wedge A_{ij}=\beta_j\wedge A_{ij}=0\). Thus
\(A_{ij}=b_{ij}\alpha_i\wedge\beta_j\). For \(k\ne i\), the coefficient
of \(x_i x_k y_j\) gives
\[
 0=\alpha_k\wedge A_{ij}+\alpha_i\wedge A_{kj}
   =(b_{ij}+b_{kj})\,\alpha_i\wedge\alpha_k\wedge\beta_j .
\]
Likewise the coefficient of \(x_i y_j y_l\) gives \(b_{ij}=b_{il}\)
for \(l\ne j\). All these monomials survive the truncation since
\(2^h>2\). The common coefficient is the linear functional \(\ell(v)\).
Taking \(i=j\) proves Eq.~\eqref{eq:torus-common-bit}, and the computation
of \(\Lambda_i[u]\) above gives \(\ell([u])=1\).

The product of the \(2h\) circle generators evaluates to one on \([X]_2\),
which proves Eq.~\eqref{eq:torus-geom}. Each \(\Lambda_i\) commutes with
the coboundary, so replacing any input by a cohomologous representative
changes the integrand by a coboundary. On the triangulation of the code,
each cup-product term reads only faces of one simplex. Bounded incidence
and fixed fiber dimension give bounded support and participation.
\end{proof}

On the M\"obius strip we intersect two representatives of one homology
class. In the torus code we first apply different coefficient maps
\(\Lambda_i\) to one twisted class \([u]\), then intersect the
Poincar\'e duals of the resulting ordinary classes.
In particular, the \(h\) projections read a single logical bit even when
the code has other logical degrees of freedom. On \(T^6\) the three
subtori \(\Sigma_i\) represent distinct ordinary classes, but the twisted
cocycle condition forces their coefficients to agree. This is the
\emph{twisted self-intersection} of the code. For arbitrary representatives
\(a_1,\ldots,a_h\) of \([u]\),
\[
 \mathcal I_{\rm geom}([u],\ldots,[u])
 =\#(\Sigma_1\cap\cdots\cap\Sigma_h)\bmod 2=1 .
\]
The common point is \((p_1,\ldots,p_h)\) (Fig.~\ref{fig:torus-power}(c)).
Since at least one simplex contributes one to the cup product, the
supports of the \(a_i\) must meet a common \(2h\)-simplex, possibly on
different two-faces.

\paragraph{Phase refinement on the marked class.}
The binary intersection detects a single logical bit. To obtain the
rotation \(R_h\), we now evaluate the twisted Pontryagin power modulo
\(2^h\).
Equation~\eqref{eq:twisted-power} acts directly on the twisted field,
\[
 F_\gamma([a])=\big\langle\fP^{\rm tw}_{h,\gamma}(a),[X]\big\rangle
       \in\Z/2^h,\qquad
 V_\gamma\ket{[a]}_L=e^{2\pi\mathrm i F_\gamma([a])/2^h}\ket{[a]}_L .
\]
A coboundary change extends over the cylinder, so closedness of \(U\)
makes the phase independent of the representative. On triangulations of
bounded incidence the checks and the simplex phase terms have bounded
support and participation at fixed \(h\).

By Sec.~\ref{sec:paired}, the parity of \(s=F_\gamma([u])\) is the
product of the \(2h\) coordinate characters evaluated on \(X\).
Grouping the characters by \(Q_i\) gives
\[
 F_\gamma([u])\bmod 2
 =\int_{[X]_2}\prod_{i=1}^h(\alpha_i\smile\beta_i)
 =\mathcal I_{\rm geom}([u],\ldots,[u])=1 .
\]
Since \(F_\gamma(0)=0\) and the weighted parities have vanishing
differences of order \(h+1\) modulo \(2^h\), Sec.~\ref{sec:projective-criterion}
gives
\[
 \Delta_{[u]}^h F_\gamma(0)=(-2)^{h-1}s=2^{h-1}\pmod{2^h},
 \qquad \mathcal I_{F_\gamma}([u],\ldots,[u])=1 .
\]
Thus the phase refines the binary self-intersection on the marked
logical line. No equality of the pairings on arbitrary inputs is needed.

Choose \([u]\) as the first vector of a logical basis. With the remaining
logical bits set to zero, we have
\[
 V_\gamma^{\,s^{-1}}\ket{t[u]}_L
      = e^{2\pi\mathrm i t/2^h}\ket{t[u]}_L,\qquad t\in\{0,1\},
\]
with \(s^{-1}\) taken modulo \(2^h\). At \(h=3\) this gives \(T\).

\paragraph{From the torus to the arithmetic complex.}
The link between \(T^{2h}\) and the arithmetic cubical complex \(X_e\)
is the universal cocycle \(U\) of Eq.~\eqref{eq:twisted-universal} and
the marked class \(u=c_A\smile c_B\). On the torus we evaluate \(U\)
by pullback and integrate over the fundamental class. On \(X_e\),
Secs.~\ref{sec:h-projection} and~\ref{sec:h-reserve} use character
projection to express \(U\) in polynomial coordinates compatible with
the coefficient sheaf. The \(2h\) directional cocycles play the role of the \(2h\) circle
generators. Proposition~\ref{pr:arithmetic-code} constructs a cup product
on the arithmetic code directly from its sheaf coordinates. It detects
the marked class without assuming the common coefficient property
of Eq.~\eqref{eq:torus-common-bit} for arbitrary arithmetic classes. In place of
the single intersection point, the nonzero period \(H_0\) of
Eq.~\eqref{e:seed} gives an odd phase on the corresponding logical
class after transfer and a suitable choice of trace pairing
(Sec.~\ref{sec:tp}). Thus the construction realizes the same diagonal
self-intersection criterion without requiring a map
\(T^{2h}\to X_e\) that pushes the fundamental class forward to the
arithmetic integration cycle. The expansion and covering properties of
\(X_e\) enter separately in the distance and addressability arguments
of Sec.~\ref{sec:all-linear}.

\subsection{Character projection and arithmetic realization}\label{sec:h-projection}

We now pass from the twisted \(2h\)-torus, our topological primitive,
to the \(2h\)-dimensional arithmetic cubical complex \(X_e\).
Our aim is to preserve the self-intersection of the marked class while
adapting the universal cocycle \(U\) to the coefficient sheaf on \(X_e\).
On the torus, contributions to the boundary of the fundamental chain
cancel in pairs. On \(X_e\), many cubes meet along each codimension-one
face. Character projection gives the polynomial degree bounds needed
for their weighted contributions to cancel in Sec.~\ref{sec:h-reserve}. The scales on the packet axes govern the face data, and a separate scalar scale allows us to take the orbit sum without increasing the local degrees with the cover depth.

\paragraph{Precision and scales.}

Fix \(h\ge3\), \(d=2h\) and put

\begin{equation}\label{eq:h-scales}
 T_0=2^{h-1},\quad J_h=T_0(d+2)(2^h-1),\quad
 L=J_h+h+3,\quad P=2^L,\quad M_*=L+h-1,\quad H=2^{M_*}.
\end{equation}
The subscript on \(M_*\) distinguishes the scalar digit position from the number \(M\) of logical groups. These loose bounds are independent of the walking degrees and the field. Use \(E\) of binary degree \(a_E>2M_*+2h+10\), enlarged as needed for the arithmetic data, and write \(R=\W_h(E)\). For the scaled axes the background and sheets of each packet have \(h\) coordinates over \(R\). Use a variable \(z_\alpha\in E^\times\) in each of the \(d\) positions. On both background and sheet, the map to the finite packet is the Witt trace of \([z_\alpha]\) times that coordinate. It is additive and commutes with translation. Use the normalized \(d\)-fold character sum of weight \(\prod_\alpha[z_\alpha]^{-P}\) on the universal cocycle \(U\) of Definition~\ref{def:twisted-power}. Denote the result by \(U_P\), normalizing by \((|E|-1)^{-d}\).

Each scaled packet has its own binary augmentation ideal. Their tensor product consists of arrays with zero row and column sums. In each packet the background has increment \([a_i]\) on axis \(i\). Taking the difference between the translated mass at zero and the original mass gives a twisted one-cocycle. We form their connecting cup \(u\) on these sheets and push it forward by the same trace maps as the data. Pushforward preserves the mass at zero and intertwines translations, hence sends this cup to the finite mark. Appendix~\ref{s:cube} compares this representative with the cubical one.

On the binary tensor with a scalar line of degree \(c_j=4b_j\), \(b_j=2e_j\), put
\begin{equation}\label{eq:h-raw}
 \widehat U(y)=\frac{1}{|E|-1}\sum_{t\in E^\times}[t]^{-H}
     U_P\big((\lambda_t\otimes1)y\big),\qquad
 \lambda_t(\beta)=\Tr_{E/\F_2}(t\beta).
\end{equation}
Work for now in the frame of one top-dimensional cube. The extra map commutes with transport of the data. The finite sums preserve the cocycle identity on simplices and on their products with \(I\). The denominator is odd. On a pure tensor,
\begin{equation}\label{eq:h-pure}
 \widehat U(\beta\otimes v)=c_H[\beta]^H U_P(v),\qquad
 c_H=\frac{1}{|E|-1}\sum_{t\ne0}[t]^{-H}\epsilon(\Tr_{E/\F_2}t)\in R^\times .
\end{equation}
Here \(\epsilon\) denotes the integer bit. This follows by changing \(t\) to \(t\beta\) when \(\beta\ne0\), and by vanishing at zero otherwise. Modulo two the trace has one term in position \(M_*\), so \(c_H\bmod2=1\).

\paragraph{The retained coordinates.}
For a binary distribution \(v\) on sheet pairs, its moment against \(f\) is \(X_f(v)=\sum_z v(z)f(z)\in E\). Write the \(h\) digits on an axis with weights \(1,2,\ldots,2^{h-1}\). A mixed monomial involves a digit from each packet, and is primitive if some exponent is odd. Let \(v_\alpha(f)\) be the weighted degree in axis \(\alpha\), let \(w_\infty=\max_\alpha v_\alpha\), and let \(w_1=\sum_\alpha v_\alpha\). Use the primitive mixed monomials with \(w_\infty(f)\le P\) for the packet moments. On each independent slot of \(y=\sum_l\beta_l\otimes v_l\) retain
\begin{equation}\label{eq:h-list}
 Y_{i,f}(y)=\sum_l\beta_l^{2^i}X_f(v_l),\qquad
 0\le i\le M_*,\qquad w_\infty(f)\le\min(P,2^i).
\end{equation}
\begin{lemma}[Multiplicity bound and descent]\label{lem:h-window}
The phase in Eq.~\eqref{eq:h-raw} depends only on Eq.~\eqref{eq:h-list} and the backgrounds. Its polynomial evaluation has packet weights \(P\) on each axis and extra scalar weight \(H\), using arbitrary lifts of the field coordinates. The marked residue comparison for \(U_P\) has a background primitive of weights \(P\) on all packet axes.
\end{lemma}

The proof in Appendix~\ref{app:project} bounds the number of powers of two in each scale exponent before the character sums. This bounds the relative Frobenius shifts in the surviving terms, independently of the field size.

\subsection{Coefficient sheaf and cancellation on codimension-one faces}\label{sec:h-reserve}
Use the arithmetic notation of Sec.~\ref{s:inputs} and Appendix~\ref{s:reserve}, with \(d=2h\),
\[
 d_{\alpha j}=(3-2\delta_{\alpha j})e_j,\qquad
 D_j^*=(3d-2)e_j,\qquad b_j=2e_j,\qquad c_j=4b_j .
\]
Set
\begin{equation}\label{eq:h-reserve}
 m_0=5+4H/P=5+2^{h+1},\qquad
 r_0=4\left\lceil\frac{\max(m_0+4,\,2d+2,\,8)}4\right\rceil .
\end{equation}
Use \(r_0\) balanced pairs. Keep one direction in each of \(d\) ordinary \(\mathcal D\)-pairs and freeze all other directions. There are \(r_0/2-1\ge d\) such pairs to choose from. All \(\mathcal C\)-pairs and the special pair are fully frozen. Theorem~\ref{th:sliced} supplies the nonzero sliced period and Lemma~\ref{l:B} supplies \(B_0=B\). The two inequalities in Eq.~\eqref{eq:reserve-count} follow from \(2n_{\mathcal C}=r_0\ge m_0\) and \(r_0-3>m_0\), for all sufficiently large \(s\). Both counts use only frozen factors and the complement, so the proof in Appendix~\ref{s:reserve} applies with \(d\) live axes. In particular it leaves the special factor intact.

Let \(\B^{(4)}\) denote the polynomial sheaf of degrees \(c_j=4b_j\) with fourth-power frames. Write \(\J\) for the sheaf of mixed primitive moments of weights at most \(P\) on each axis. A face carries the corresponding homogeneous polynomials in the inactive directions. Their restrictions evaluate the newly active variables and translate the sheets by the background increments \([a_i]\) between the two lower corners. The mark \(u\) also defines a closed word in \(\J\). Indeed, on a face the connecting cochains are differences of point masses at the background increments and at zero. After transport and evaluation against a moment \(f\), their cup is a sum of evaluations of \(f\) on translated sheet points. Witt addition is homogeneous for the digit weights, so these evaluations have degree \(d_{fj}=\sum_\alpha v_\alpha(f)d_{\alpha j}\) in each inactive direction \(j\). They restrict compatibly by flatness, and closedness follows from the cup rule and the cubical comparison in Appendix~\ref{s:cube}.

\begin{lemma}[Polynomial coefficients on all faces]\label{lem:h-faces}
The list in Eq.~\eqref{eq:h-list} defines a filtered binary sheaf \(\mathcal M_h\) and a morphism \(\Pi:\B^{(4)}\otimes_{\F_2}\J\to\mathcal M_h\). It is surjective on top-dimensional cubes. Its ordinary grades in direction \(j\) have degrees \(2^ic_j+d_{fj}\), where \(d_{fj}=\sum_\alpha v_\alpha(f)d_{\alpha j}\). Equation~\eqref{eq:h-raw} gives a cocycle on each top-dimensional cube, with side degree \(P D_j^*+Hc_j\) for arbitrary data on codimension-one faces \(f\) and their products \(f\times I\).
\end{lemma}

Appendix~\ref{sec:descent5} proves the lemma. Surjectivity on top-dimensional cubes suffices for the cocycle equation. Cancellation on codimension-one faces must hold for every polynomial entry, including entries that need not lift through \(\Pi\).

\paragraph{Self-intersection of the arithmetic code.}
The first mixed moments play the role of the projections \(\Lambda_i\)
on the torus. They give a direct test of projectivity using only the
binary CSS complex, ordinary cup products and the arithmetic integration
weights. We first give this test, then treat the stronger cancellation
needed for phases modulo \(2^h\).

\begin{proposition}[A cup product on the arithmetic code]\label{pr:arithmetic-code}
Let \(C_0=B_0^4\), let \(u\) be the cubical marked cocycle, and put
\(v_0=\Pi(C_0\otimes u)\). There is a local \(\F_2\)-multilinear pairing
\(\mathcal B_{\rm cub}:H^2(X_e;\mathcal M_h)^{\times h}\to E\) with
\[
 \mathcal B_{\rm cub}([v_0],\ldots,[v_0])=H_0\ne0 .
\]
Composing with \(z\mapsto\Tr_{E/\F_2}(\kappa z)\) for any
\(\kappa\) with \(\Tr_{E/\F_2}(\kappa H_0)=1\) proves projectivity
in the sense of Sec.~\ref{sec:projective-criterion}.
\end{proposition}

\begin{proof}
Number the directions of the two packets by \(1,\ldots,h\) and
\(h+1,\ldots,2h\). For sheet coordinates \(s,t\) write
\(\bar s_i,\bar t_i\in E\) for their respective \(i\)th coordinates
reduced modulo two. In Eq.~\eqref{eq:h-list} take
\[
 f_i(s,t)=\bar s_i\bar t_i,\qquad L_i=Y_{0,f_i}.
\]
These coordinates are retained because \(w_\infty(f_i)=1\).
Translation changes \(f_i\) by a sum of functions of one packet and a
constant, all of which pair to zero with arrays of zero row and column
sums. Thus \(L_i\) defines a morphism from \(\mathcal M_h\) to the ordinary
polynomial sheaf of degrees \(c_j+d_{ij}+d_{h+i,j}\) in direction \(j\).
This holds on every face by the translation rule of
Appendix~\ref{sec:descent5}, including for entries without a lift through
\(\Pi\). In particular \(L_i\) is a cochain map.

Use the cubical cup product obtained by taking the tensor product over
the directions of the interval diagonal, given by
\(e\mapsto [0]\otimes e+e\otimes[1]\) on the edge \(e=[0,1]\)
and \(p\mapsto p\otimes p\) on vertices.
Values are brought to the common cube frame and multiplied as in
Sec.~\ref{sec:sheaf-products}. For two-cocycles \(z_i\) set
\begin{equation}\label{eq:cub-projective}
 \mathcal B_{\rm cub}([z_1],\ldots,[z_h])
 =\sum_{C\subset X_e}
 \frac{\varrho_C S'_C}{B_{0,C}^{5+4h}}\,
 \bigl(L_1z_1\smile\cdots\smile L_hz_h\bigr)(C).
\end{equation}
The weights are well defined since \(B_0\) never vanishes. They are
polynomial on each codimension-one face since
\(5+4h\le m_0=5+2^{h+1}\) and Lemma~\ref{l:reserve} applies.

Changing one input by a coboundary changes the product by the coboundary
of the product with that input replaced by its primitive, by the
Leibniz rule. On a face missing direction \(j\), this latter product
has degree \(D_j^*+hc_j\). Its product with the weight has degree
\[
 \bigl(q_j-1-D_j^*-(5+4h)b_j\bigr)+5b_j+D_j^*+hc_j=q_j-1 ,
\]
using \(c_j=4b_j\) and \(\deg_j S'=5b_j\). The factors use each
direction once, so the axis characters cancel against the dual density.
The sum of a homogeneous polynomial of degree \(q_j-1\) over the
projective line vanishes in \(E\). The intermediate powers sum to zero,
the constant term contributes \(q_j=0\), and the highest power contributes
\(q_j-1+1=0\) including infinity. This cancels every face contribution.
Each summand uses only faces of one cube, with bounded incidence and
coefficient dimensions at fixed \(h\).

On a square the two connecting cochains give
\(L_i v_0=C_0(a_i\smile a_{h+i})\).
Indeed, taking the first mixed moment of the rectangle of sheet labels
multiplies the two reduced increments. Of the two staircase triangles
in Appendix~\ref{s:cube}, only the order \(i,h+i\) contributes on that
coordinate square, and all other direction pairs give zero.
In the iterated cubical diagonal each direction must therefore go to
its prescribed factor. Opposite edge values agree in the cube frame,
so the product on \(C\) is \(B_{0,C}^{4h}\prod_{\alpha=1}^{2h}a_\alpha(C)\).
Consequently
\[
 \mathcal B_{\rm cub}([v_0],\ldots,[v_0])
 =\sum_{C\subset X_e}\frac{\varrho_C S'_C}{B_{0,C}^5}
                 \prod_{\alpha=1}^{2h}a_\alpha(C)
 = H_0
\]
by the full transfer in Eq.~\eqref{eq:h-transfers}.
The trace pairing on \(E\) is nondegenerate, so the required \(\kappa\)
exists.
\end{proof}

\paragraph{Cancellation on codimension-one faces modulo \(2^h\).}
Write \(\mathcal D_0=\varrho/B_0^{m_0}\) for the density. In either endpoint chart, the computation of Lemma~\ref{l:reserve} factors it as \(F^a D'\) with \(F=X^{q_j/Q}L_0+Y^{q_j/Q}L_1\), and \(a=(s-4r_0+5)(s-1)\) or \((s-4r_0+6)(s-1)\). It has degree \(q_j-1-D_j^*-m_0b_j\). Impose for both values of \(a\)
\[
 Q>2^{h+1}P(Q-a)>0,\qquad
 s+1>P(3d-2+2m_0),\qquad 2^h\mid q_j.
\]
These conditions hold for all sufficiently large \(s\), since \(Q=s^2\) and \(Q-a=O(r_0s)\). For any homogeneous test \(V\) on a codimension-one face \(f\) the following equality holds in \(R\):
\begin{equation}\label{eq:h-face}
 \sum_{C\supset f}[\mathcal D_{0,C}]^P V(C)=0,\qquad
 \deg V=P(D_j^*+m_0 b_j).
\end{equation}
Indeed, lift the factorization before taking the \(P\)-th power. It agrees with the lifted values because \(P\ge T_0\).

For exponents \(k+\ell=PQ-P(Q-a)\) in the binomial expansion, either their quotients on division by \(Q\) sum to at least \(P-1\) or their two remainders add to \(2Q-P(Q-a)\). In the latter case each remainder exceeds \(Q-P(Q-a)\), so their top \(h\) bits are all ones and the coefficient vanishes modulo \(2^h\) by the binary carry count. In the first case remove \(q_j-1\) powers from each of \(P-1\) factors \(X^{q_j}\) or \(Y^{q_j}\). This preserves evaluation, including at zero. The remaining product with \(V\) is homogeneous of degree \(q_j-1\). Sum over \((1,[z])\), \(z\in\F_{q_j}\), and over \((0,1)\). The constant contribution is \(q_j=0\) in the coefficient ring, the intermediate powers have zero character sum, and the last power contributes \(q_j-1+1=0\). At endpoint one the twist permutes the projective points. The test's frame scalars cancel against those of the dual density.

\section{Linear gate counts and both CSS distances}\label{sec:all-linear}
\subsection{Twisted Pontryagin power as a logical gate}\label{sec:tp}

We now integrate the twisted Pontryagin power on \(X_e\). Starting from the finite cocycle \(U\) in Eq.~\eqref{eq:twisted-universal}, the character projections of Sec.~\ref{sec:h-projection} give the local arithmetic representative \(\widehat U\) in Eq.~\eqref{eq:h-raw}. The background translations in the coefficient sheaf \(\mathcal M_h\) supply the twist. The pairing of Sec.~\ref{sec:paired} and the integration weights below realize the same diagonal self-intersection test as Eq.~\eqref{eq:cp-gate}. The two operations have different cohomological degrees, \(2h\) here and \(2^h\) on projective space.

\begin{figure}[!htb]
\centering
\begin{tikzpicture}[scale=.85,transform shape,x=1cm,y=1cm,font=\footnotesize,>=stealth,
 title/.style={font=\small\bfseries,inner sep=1pt},
 rib/.style={black!56,line width=.6pt},
 walk/.style={->,line width=1.35pt,cbblue,shorten <=1pt,shorten >=1.4pt},
 tag/.style={inner sep=2pt}]
\definecolor{cbblue}{HTML}{185894}
\definecolor{cbrust}{HTML}{B04B15}
\begin{scope}[shift={(-1.74,-1.46)}]
 \node[title] at (1.74,3.99) {(a) One staircase tetrahedron};
 \coordinate (O) at (0,0);
 \coordinate (X) at (2.42,-.48);
 \coordinate (Y) at (1.03,1.08);
 \coordinate (Z) at (0,2.32);
 \coordinate (XY) at (3.45,.60);
 \coordinate (XZ) at (2.42,1.84);
 \coordinate (YZ) at (1.03,3.40);
 \coordinate (F) at (3.45,2.92);
 \draw[rib,densely dashed] (O)--(Y)--(YZ) (Y)--(XY);
 \fill[cbblue!13] (O)--(X)--(XY)--cycle;
 \fill[cbblue!29] (X)--(XY)--(F)--cycle;
 \fill[cbblue,opacity=.09] (O)--(X)--(F)--cycle;
 \draw[rib] (O)--(Z)--(YZ)--(F)--(XZ)--(Z) (XZ)--(X);
 \draw[cbblue!75,dashed] (O)--(XY) (X)--(F);
 \draw[black,line width=1pt] (O)--(F);
 \draw[walk] (O)--(X) node[midway,below,cbblue] {\(x\)};
 \draw[walk] (X)--(XY) node[midway,below right,cbblue] {\(y\)};
 \draw[walk] (XY)--(F) node[midway,right,cbblue] {\(z\)};
 \foreach \p/\lab/\pos in {O/000/left,X/100/below,XY/110/right,F/111/right}{
    \fill[black] (\p) circle (1.45pt);
    \node[tag,\pos] at (\p) {\(\lab\)};
 }
\end{scope}
\begin{scope}[xshift=7.25cm]
 \node[title] at (0,2.53) {(b) View along the body diagonal};
 \foreach \ang/\lab/\perm/\col/\sg in
  {0/100/xyz/cbblue/+,60/110/yxz/cbrust/-,120/010/yzx/cbblue/+,
   180/011/zyx/cbrust/-,240/001/zxy/cbblue/+,300/101/xzy/cbrust/-}{
   \fill[\col!10] (0,0)--(\ang:1.92)--({\ang+60}:1.92)--cycle;
   \ifnum\ang=0 \fill[cbblue!25] (0,0)--(0:1.92)--(60:1.92)--cycle;\fi
   \node[text=\col!85!black] at ({\ang+30}:1.10) {\(\sg\mathit{\perm}\)};
   \node[tag] at (\ang:2.28) {\(\lab\)};
 }
 \foreach \ang in {0,60,...,300}{
   \draw[rib] (0,0)--(\ang:1.92)--({\ang+60}:1.92);
   \fill (\ang:1.92) circle (1.3pt);
 }
 \draw[cbblue,line width=1pt] (0,0)--(0:1.92)--(60:1.92)--cycle;
 \fill[black] (0,0) circle (2pt);
\end{scope}
\end{tikzpicture}
\caption{Staircase triangulation of a cube. (a) The path
\(000\to100\to110\to111\) orders the vertices of the tetrahedron
\(\sigma_{xyz}\). (b) All six tetrahedra share the black body diagonal,
which projects to the central dot. Each sector shows one tetrahedron,
labeled by the order of its coordinate steps and the sign of that
permutation relative to \(xyz\). The outlined sector corresponds to (a).}
\label{fig:cube-staircase}
\end{figure}
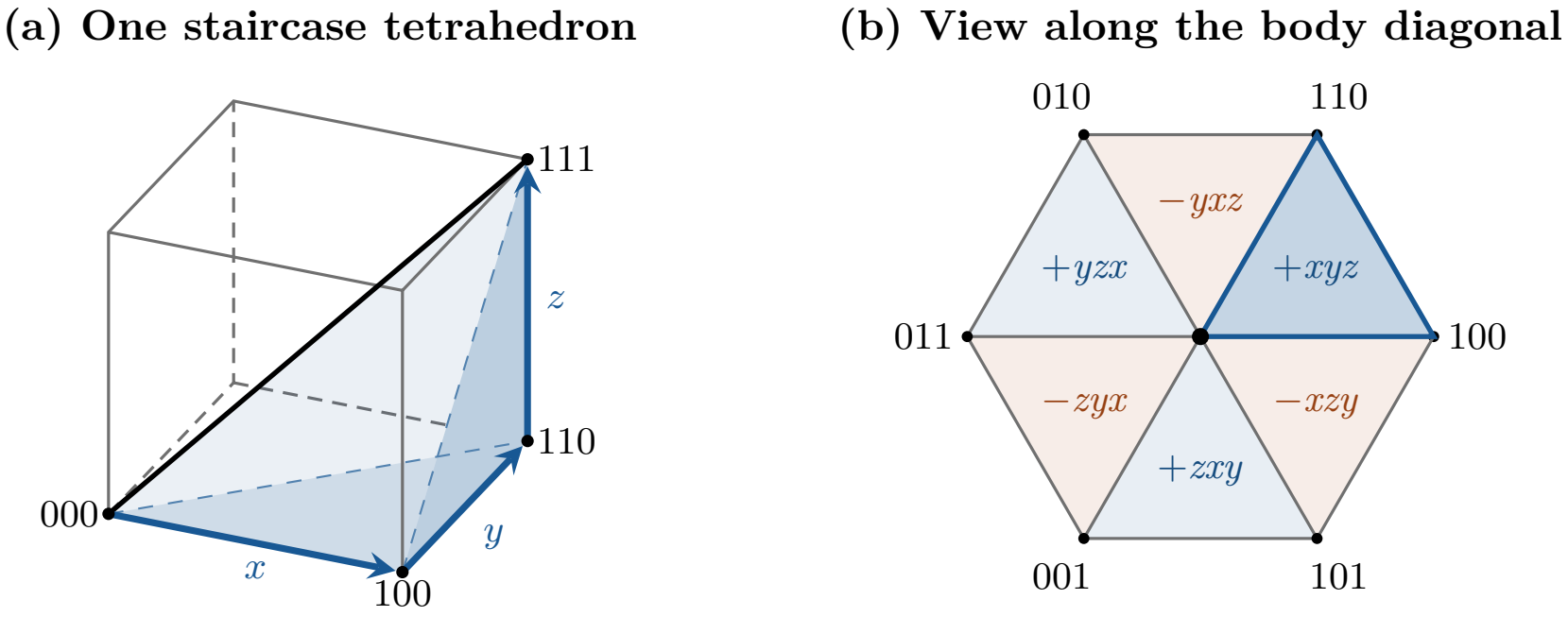

\paragraph{From cubes to simplices.}
The physical two-form field lives on square faces of \(X_e\), whereas
Eq.~\eqref{eq:aw-simplex} evaluates the twisted power on ordered simplices.
We use the staircase triangulation to pass between these descriptions.
Just as the two shuffles of Fig.~\ref{fig:shuffle-square} divide a square
into two triangles, the six orders of the coordinate steps divide a
three-cube into six tetrahedra (Fig.~\ref{fig:cube-staircase}).
In dimension \(2h\), each permutation \(\pi\) of the coordinate directions
gives one simplex \(\sigma_\pi\) of the cube \(C\).

Appendix~\ref{s:cube} shows that passing from the simplicial marked
cocycle to the cubical code and back changes it only by a coboundary.
The cochain homotopy stays inside each face, so the correction on a
shared face depends only on data from that face. This lets us apply
the cancellation condition~\eqref{eq:h-face} to preserve the integrated
phase. The subdivision introduces no additional physical qubits.

\paragraph{Integration on the arithmetic cover.}
First fix Eqs.~\eqref{eq:h-scales} and~\eqref{eq:h-reserve}. Choose the consecutive odd walking degrees as in Sec.~\ref{s:inputs}, with the minimum chosen for mixing as detailed below. Fix a sufficiently large \(s\), choose the seed by Theorem~\ref{th:sliced}, enlarge \(E\) to contain all required grids and satisfy the stated binary degree bound, and take a good linear prime \(p=z-\theta\) disjoint from the fixed places. Only its depth \(e\) will increase.

Put \(S'=S_e S_1^*\) and \(C_0=B_0^4\). We use both identities in Eq.~\eqref{eq:h-transfers} in characteristic two, after reduction of the phase.

For \(a\in Z^2(X_e;\mathcal M_h)\), write \(a_C\) for its view in \(C\).
The dual Alexander--Whitney map \(A^{\#}\) gives the simplicial field
\(A^{\#}a_C\). Evaluating Eq.~\eqref{eq:h-raw} on the signed subdivision gives
\[
 \widehat U_C(a)
 =\sum_{\pi\in S_{2h}}\operatorname{sgn}(\pi)\,
   \widehat U(A^{\#}a_C)(\sigma_\pi).
\]
With \(R=\W_h(E)\), define the integrated power by
\begin{equation}\label{eq:tp-power}
 \Phi(a)=\sum_{C\subset X_e}\eta_C\,\widehat U_C(a)\ \in R,
 \qquad \eta_C=[\mathcal D_{0,C}S'_C]^P .
\end{equation}
Brackets denote Teichm\"uller lifts and \(\mathcal D_0=\varrho/B_0^{m_0}\). For \(\gamma\in E\) write \(F_\gamma(a)=\Tr_{R/(\Z/2^h)}([\gamma]\Phi(a))\). Applying the spectral convention of Eq.~\eqref{eq:field-spectral} to each binary component of the sheaf-valued two-form field gives the gate
\begin{equation}\label{eq:tp-gate}
 U_{\mathrm{tP}}(\hat a)=
 \exp\!\left\{\frac{2\pi\mathrm i}{2^h}
 \Tr_{R/(\Z/2^h)}\!\left(
 [\gamma]\sum_{C\subset X_e}\eta_C\,
                  \widehat U_C(\hat a)\right)\right\}.
\end{equation}
The trace and the sum are evaluated on each computational word before exponentiation.

\paragraph{Strictly transversal implementation of the twisted Pontryagin gate.}
For fixed backgrounds, the phase exponent in Eq.~\eqref{eq:tp-gate} is a weighted sum of local binary parities. In binary coordinates \(a_j\) of the field, we can write
\begin{equation}\label{eq:tp-parities}
 F_\gamma(a)=\sum_J b_J(\gamma)\,y_J(a)\pmod{2^h},
 \qquad y_J(a)=\bigoplus_{j\in J}a_j,\qquad 1\le |J|\le h .
\end{equation}
Each \(J\) selects input bits incident on one cube. We interpret \(y_J(a)\) as \(0\) or \(1\) in the weighted sum. The encoding \(\iota\ket a=\ket{a,(y_J(a))_J}\) stores these parities on additional physical qubits, with \(Z\) checks enforcing the parity relations. On this code the physical gate is
\begin{equation}\label{eq:tp-physical}
 U_{\mathrm{tP}}^{\mathrm{phys}}(\gamma)
 = I_{\mathrm{original}}\otimes\bigotimes_J R_h^{\,b_J(\gamma)},
 \qquad R_h=\operatorname{diag}(1,e^{2\pi\mathrm i/2^h}).
\end{equation}
Equation~\eqref{eq:tp-physical} implements the entire gate in Eq.~\eqref{eq:tp-gate} in one layer. The original field qubits remain idle. The isometry \(\iota\) specifies the encoding once for all \(\gamma\). On the span of legal words, Eq.~\eqref{eq:tp-parities} gives
\[
 U_{\mathrm{tP}}^{\mathrm{phys}}(\gamma)\,\iota
 =\iota\,U_{\mathrm{tP}}(\hat a).
\]

In the projective-space implementation of Ref.~\cite[Secs.~2.4 and~3.4]{hkz}, local multi-qubit gates evaluate the higher Pontryagin phase in constant depth. Here the parity qubits already hold the inputs to the rotations, so the gate requires no entangling operations to compute or uncompute them. The alternative encoding with check weights at most six (Sec.~\ref{sec:low}) uses a fixed CNOT circuit and its inverse around the rotation layer.

\begin{proposition}[Coboundary invariance and preservation of the code space]\label{pr:tp-invariance}
For the arithmetic data above, let \(a\in Z^2(X_e;\mathcal M_h)\) and
\(\lambda\in C^1(X_e;\mathcal M_h)\). Then
\[
 \Phi(a+\delta\lambda)=\Phi(a)\quad\text{in }R,\qquad
 F_\gamma(a+\delta\lambda)=F_\gamma(a)\pmod{2^h}
 \quad(\gamma\in E).
\]
Consequently the operator in Eq.~\eqref{eq:tp-gate} preserves the full CSS code space. For every \([a]\in H^2(X_e;\mathcal M_h)\) its action is
\[
 U_{\mathrm{tP}}(\hat a)\ket{[a]}_L
 =\exp\!\left(\frac{2\pi\mathrm i}{2^h}F_\gamma([a])\right)\ket{[a]}_L .
\]
\end{proposition}
\begin{proof}
We verify the face cancellation required by Lemma~\ref{lem:face-test} before taking the Witt trace. Interpolate between \(a\) and \(a+\delta\lambda\) on \(X_e\times I\) as in Sec.~\ref{par:homotopy}. For a codimension-one face \(f\prec C\), let \(V_{f,C}\) be the signed integral of the local cocycle on \(f\times I\) in the frame of \(C\). Lemma~\ref{lem:h-faces} gives closedness on the subdivided product \(C\times I\). The product boundary formula in Lemma~\ref{lem:face-test}, with \(d=2h\), gives
\[
 \Phi(a+\delta\lambda)-\Phi(a)
 =(-1)^{d-1}\sum_{f\in X_e(d-1)}
   \sum_{C\supset f}[C:f]\,[\mathcal D_{0,C}S'_C]^P V_{f,C}.
\]

Fix \(f\) with missing direction \(j\). Orient the cubes by the ordered directions, each edge pointing from type zero to type one. The sign \([C:f]\) depends only on \(j\) and the endpoint type of \(f\), so it is constant in the inner sum. By Lemma~\ref{lem:h-faces} and Appendix~\ref{sec:descent5}, the values \(V_{f,C}\) are evaluations of a common homogeneous polynomial \(V_f\) in the chart of \(f\), of degree \(P D_j^*+Hc_j\). This holds for arbitrary \(\lambda\), even when the data on \(f\) do not lift through \(\Pi\).

The section \(S'=S_e S_1^*\) has degree \(4b_j+b_j=5b_j\). Let \(\widetilde S'_f\) be a polynomial lift of its representative in this chart. Since \(P\ge 2^{h-1}\), its \(P\)-th power evaluates to \([S'_C]^P\) on the lifted points. Thus \(W_f=(\widetilde S'_f)^P V_f\) has degree
\begin{equation}\label{eq:h-degree}
 \deg W_f=P D_j^*+Hc_j+5Pb_j=P(D_j^*+m_0b_j),
\end{equation}
where \(c_j=4b_j\) and \(m_0=5+4H/P\). Multiplicativity of the lifts and Eq.~\eqref{eq:h-face} give
\[
 \sum_{C\supset f}[\mathcal D_{0,C}S'_C]^P V_{f,C}
 =\sum_{C\supset f}[\mathcal D_{0,C}]^P W_f(C)=0
 \quad\text{in }R .
\]
This proves the first equality. Applying \(x\mapsto\Tr_{R/(\Z/2^h)}([\gamma]x)\) proves the second.

Finally let \(B^2=\im\delta^1\) and \(\zeta=\exp(2\pi\mathrm i/2^h)\). Diagonality preserves the \(Z\)-check constraints. For the \(X\) checks, coboundary invariance gives the same phase on every word in the coset,
\begin{align*}
 U_{\mathrm{tP}}(\hat a)\ket{[a]}_L
 &=\frac{1}{\sqrt{|B^2|}}\sum_{b\in B^2}
     \zeta^{F_\gamma(a+b)}\ket{a+b}\\
 &=\zeta^{F_\gamma(a)}\frac{1}{\sqrt{|B^2|}}\sum_{b\in B^2}\ket{a+b}
 =\zeta^{F_\gamma([a])}\ket{[a]}_L .
\end{align*}
These states form a basis of the code space.
\end{proof}

\paragraph{Phase refinement of the arithmetic self-intersection.}
We now compare the phase with the cup product of
Proposition~\ref{pr:arithmetic-code} on the marked class.
Let \(u\) be the cubical mark from the two packets. On \(v_0=\Pi(C_0\otimes u)\), Eq.~\eqref{eq:h-pure} gives a factor \(c_H[C_0]^H\). The primitive of the residue comparison has degree \(P D_j^*\), so multiplication by \(C_0^H(S')^P\) brings it to Eq.~\eqref{eq:h-degree}. Its coboundary integrates to zero by Eq.~\eqref{eq:h-face} reduced modulo two. The cubical comparison is a gauge comparison on each top-dimensional cube as in Appendix~\ref{s:cube}. Using \(m_0=5+4H/P\) and \(c_H\bmod2=1\) now gives
\begin{align*}
 \Phi(v_0)\bmod2
 &=\sum_{C\subset X_e}
    \left(\frac{\varrho_C S'_C}{B_{0,C}^{\,5}}\prod_{\alpha=1}^d a_\alpha(C)\right)^P\\
 &=\left(\sum_{C\subset Y}\varrho_C\prod_{\alpha=1}^d a_\alpha(C)\right)^P\ne0 .
\end{align*}
The first sum is the \(P\)th power of
\(\mathcal B_{\rm cub}([v_0],\ldots,[v_0])\) by Frobenius.
The second equality is the full transfer. With \(\kappa\) as in
Proposition~\ref{pr:arithmetic-code}, take \(\gamma=\kappa^P\).
The Witt trace reduces to the field trace, which is invariant under
Frobenius. Hence \(F=F_\gamma\) satisfies
\[
 p_F(v_0)=\Tr_{E/\F_2}(\kappa H_0)=1,\qquad
 \Delta_{v_0}^{h}F(0)=(-2)^{h-1}F(v_0)\ne0\pmod{2^h}.
\]
Thus the phase pairing and the binary cup-product pairing agree on
the marked diagonal,
\[
 \mathcal I_F(v_0,\ldots,v_0)
 =\Tr_{E/\F_2}\!\left(\kappa\,\mathcal B_{\rm cub}([v_0],\ldots,[v_0])\right)=1 .
\]
This comparison concerns the marked class and does not assert equality
of the two multilinear forms on all logical inputs.

\paragraph{Justification of the transversal realization.}
Equation~\eqref{eq:finite-normal} and Lemma~\ref{lem:h-faces} express each cube contribution at fixed background as a weighted sum of binary parities. The character sums and the Witt trace preserve this form. The parity identity in Sec.~\ref{sec:h-limit} reduces every support to at most \(h\) bits modulo \(2^h\), giving Eq.~\eqref{eq:tp-parities}. Thus \(F(0)=0\), its differences of order \(h+1\) vanish, and \(p_F=F\bmod 2\) is linear.

Since the readouts are binary linear, \(\iota\) maps each coset state to the corresponding coset state of the graph code in Sec.~\ref{sec:h-orbit}. Proposition~\ref{pr:tp-invariance} and the identity following Eq.~\eqref{eq:tp-physical} therefore show that the physical rotation layer preserves the encoded space. The odd value detects a phase of order \(2^h\). Isolating an addressable \(R_h\) on a data qubit further requires the logical reduction of Theorem~\ref{th:finite-h}.

\subsection{A linear orbit of independent residues}\label{sec:h-orbit}

\begin{theorem}[Independent residues at arbitrary fixed precision]\label{th:h-weak}
For each fixed \(h\ge3\) the projective prime-power family in \(d=2h\) directions has a binary CSS memory of length \(n\), with \(k,d_X,d_Z=\Theta_h(n)\), bounded check weight and participation, and \(M=|H_e|=\Theta_h(n)\) independent residues of code-preserving transversal diagonal operators built from powers of \(R_h\).
\end{theorem}
\begin{proof}
Use the code and exponent \(F\) of Sec.~\ref{sec:tp}. The full transfer detects the odd value. The first transfer in Eq.~\eqref{eq:h-transfers} is exactly the one needed for the norm. The closed word \(y=\Pi(S_e\otimes u)\) satisfies
\[
 \sum_{g\in H_e}gy
     =\Pi\big((r_e^*r_{e*}S_e)\otimes u\big)=v_0 .
\]
The group \(H_e\) is a two-group. Proposition~\ref{pr:norm} proves that the translates of \(p_F\) are independent. Its proof only uses the residue. Each translate of the complete exponent preserves the same code. In particular \(k\ge |H_e|\) on the active memory itself.

\emph{Both distances.}
Appendix~\ref{s:metric} derives the mixing estimate and proves the distance and filling bounds for filtered sheaves. We check the parameter choices and the uniformity in \(e\) here.

For clarity, all ordinary grades of Lemma~\ref{lem:h-faces} have degrees between \(e_j\) and \(P(3d-2+2m_0)e_j\). Their rates and complementary rates are bounded below by a fixed multiple of \(1/s\) for sufficiently large \(s\). Use the parameter bound of Appendix~\ref{s:metric} with \(t=d\) and \(\alpha=2(D_{\max}-D_{\min})\). The degree spread is determined by \(r_0\) before choosing \(D_{\min}\). Choose \(D_{\min}\) odd, at least three and larger than the exponent \(E_{\rm mix}\) derived there. Then \(2s^{-D_{\min}} L_{\rm mix}<1/2\) for all sufficiently large \(s\). We may impose this along with the conditions for the seed and for cancellation on codimension-one faces. The coefficient extension can be taken of odd degree over the common quadratic constant extension of Appendix~\ref{s:reserve}, preserving its conjugation.

On the projective \(p^e\) levels the stars, simultaneous evaluation charts and monomial equivalences are those of Lemma~\ref{l:metric} in \(d\) directions. The new local condition is the inverse image of the projective congruence kernel, open compact at the extra place. Strong approximation identifies each transverse flag component and the one-place bound gives \(\lambda\le2s^{-D_{\min}}\), exactly as in Appendix~\ref{s:metric}. The nested levels have trivial projective intersection, so every fixed-radius neighborhood embeds eventually.

The number of directions and the ratio of local sizes are fixed during this limit. Theorem 13.1 of~\cite{gj} applies to the distinct norm-one grids, including their duals. Their Theorems 8.2 and 9.1 give the degree-two primal and dual distances on every grade. For the cost of filling a small degree-two cocycle use cochain repair in degree one. For a small degree-two cycle use chain repair in degree three. Both degrees are in the required ranges. Project to a quotient grade, fill, lift the primitive by a blockwise section and subtract its differential. The remaining support increases by at most a fixed factor per step. Reverse the filtration for the transpose. The finite filtration therefore gives both linear distances on \(\mathcal M_h\), as in Lemma~\ref{l:metric}.

\emph{One encoding for all rotation patterns.}
For each top-dimensional cube retain the original bits and store all nonempty parities of at most \(h\) of its incident input bits. Section~\ref{sec:h-limit} rewrites the phase in these parities at the original precision. Lifting the \(X\) generators and imposing each readout by a \(Z\) check gives a binary graph code. Projection to the input induces an isomorphism of logical quotients and cannot increase weight. Dually, folding a readout onto its support multiplies weight by at most \(h\). Hence the graph preserves linear distances. Bounded local size and incidence give bounded check weight and participation. All deck translates use this same set of sites, with no extra sites per address.

For this uniform choice let \(C_h\) denote the number of binary input sites on \(Y\) plus \(\sum_{C\subset Y}\sum_{j=1}^{h}\binom{a_C}{j}\), with \(a_C\) the number of incident input bits, counting the corresponding incidence slots in a lifted top-dimensional cube. All local data are fixed. Since \(|G_e|/|H_e|=Q(Q^2-1)\), the lengths and counts are
\[
 n=C_h|G_e|,\qquad M=|H_e|=Q^{\,2(e-1)+\lfloor(e-1)/2\rfloor},
 \qquad \frac{M}{n}=\frac1{C_hQ(Q^2-1)} .
\]
This proves the asserted growth.
\end{proof}

\subsection{Proof of the transversal gate theorems}
\begin{proof}[Proof of Theorems~\ref{th:linear-address} and~\ref{th:all-linear}]
Apply Theorem~\ref{th:finite-h} to the memory of Theorem~\ref{th:h-weak}. The operator for a singleton target has odd logical exponent on a logical class with the corresponding input bit set. This gives self-intersection by Sec.~\ref{sec:projective-criterion} before any nonlinear change of coordinates. At \(h=3\) the seven nonempty subsets give the three singletons, three pairs and one triple, and the two auxiliary digits carry only \(S\) and \(Z\) powers. Thus the same proof yields the stated Clifford auxiliary action at level three.

With the readouts just specified the fraction of single-qubit addresses is
\[
 \frac{\#R_h}{N}
  =\frac{h}{h(2^h-1)C_h Q(Q^2-1)}=\frac{1}{(2^h-1)C_h Q(Q^2-1)} .
\]
For \(m\) controls multiply the last fraction by \(\binom h{m+1}/h\). These exact fractions refer to the displayed uniform readouts. They are positive at fixed \(h\) and extremely small for our parameters. The rate and the two relative distances have positive lower bounds whose constants we do not compute. The cubical dimension \(2h\) and the angular step \(2\pi/2^h\) are unchanged by the graph and independent copies. The graph cost and the estimates for the whole check matrices are not linear bounds in \(h\).
\end{proof}

\section{Weight-six checks for the same logical gates}\label{sec:low}

A qubit that records a parity of \(h\) bits needs only one \(Z\) check of weight \(h+1\). The converse operation can be expensive. Flipping one input can flip exponentially many parity bits. In the subset construction of Theorem~\ref{th:finite-h}, each input appears in exactly \(2^{h-1}\) stored sums. This asymmetry suggests separating the qubits on which we measure checks from the coordinates in which we apply the rotations.

\subsection{Check weights under transversal rotations}\label{sec:h-limit}

Write \(y_J=\bigoplus_{i\in J}x_i\) for the local parity to which a rotation is applied. Over the integers,
\[
 y_J=\sum_{\varnothing\ne S\subseteq J}(-2)^{|S|-1}\prod_{i\in S}x_i .
\]
Modulo \(2^h\) only \(|S|\le h\) survives. For each surviving term Eq.~\eqref{eq:xor} gives an integral sum of parities on subsets of \(S\), including the sign. Thus even if the original readout is long, the phase can be implemented using only readouts on at most \(h\) inputs and physical \(R_h\) powers. The defining \(Z\)-check acts on the readout bit and its at most \(h\) inputs, for a total weight at most \(h+1\). This argument uses the integral parity representation of the phase. The \(X\) checks have a different dependence on \(h\). A single \(X\) generator can flip many readout bits, even when each of the corresponding parity checks is short.

\begin{proposition}[Weight required of an \(X\) generator]\label{pr:level-weight}
Let \(B\subseteq V\subseteq\F_2^n\) be a binary CSS code with \(d_Z\ge2\). Suppose a layer of single-qubit dyadic phase rotations induces an exponent on \(V/B\) with a nonzero \(h\)-fold additive difference at zero. In every generating set for \(B\), some generator has weight at least \(2^h\).
\end{proposition}
\begin{proof}
Use a common denominator \(2^L\) and write the phase in turns as \(2^{-L}\sum_i a_i x_i\) modulo one. Group sites by the coordinate functional \(\lambda_i:x\mapsto x_i\) on \(V\). Discard the zero functional and add the coefficients of identical functionals modulo \(2^L\). Cancel the largest common power of two from the coefficients and denominator. The resulting expression is
\[
 2^{-q}\sum_{\lambda} A_\lambda\lambda(x)\pmod1 ,
\]
with at least one odd coefficient. Each bit's \(h\)-fold difference at zero is \((-2)^{h-1}\) times the product of the bits of the increments. Hence \(q\ge h\).

Choose a functional \(\lambda_*\) with odd coefficient. It is nonzero on \(B\), since otherwise a single site representing it would give a weight-one dual logical. In any generating set choose \(g\) with \(\lambda_*(g)=1\). Taking a \(q\)-fold difference with first increment \(g\) gives zero by invariance under \(B\). The bit difference formula then gives
\[
 \sum_{\lambda\in S_g}\prod_{j=1}^{q-1}\lambda(x_j)=0\quad\text{in }\F_2,\qquad
 S_g=\{\lambda:A_\lambda\text{ odd},\ \lambda(g)=1\},
 \qquad x_j\in V .
\]
Putting unused increments equal to \(g\) shows that this nonempty set of distinct points annihilates all polynomials of degree less than \(q\) on \(V^*\). Such a set has at least \(2^q\) points. Indeed, for \(q\ge1\) its size is even, so a linear functional can split it into two nonempty parts. Multiplying a test by either part's affine indicator lowers the required vanishing degree by one on that part. Induction from \(q=0\) gives the claim. Each point in \(S_g\) accounts for a distinct site of \(g\), so \(|g|\ge2^q\ge2^h\).
\end{proof}

We use the copying, gauging, thickening and coning operations of Hastings~\cite{wrh}. Weight reduction alone is well established. In particular, Hsieh, Li and Lin~\cite[Theorem~1.1]{wrhll} obtain check weight five and participation six with better size bounds than we need here. Our purpose is to keep track of the physical circuit for \emph{every} diagonal gate on the input code. The same reversible circuit exposes the original rotation coordinates for all choices of the logical gate. In particular, reducing the \(Z\) checks will cost no additional gate depth.

\subsection{A reduction preserving diagonal gates}\label{sec:low-finite}
Let a binary CSS code have length \(n\), legal words \(V=\ker H_Z\) and boundaries \(B=\im H_X^{\mathsf T}\subseteq V\). We retain dependent checks and omit zero rows. Let \(w_X,w_Z\) bound the row weights and \(q_X,q_Z\) the column weights of the two matrices, with all four bounds positive integers. Define
\[
 \ell=\lceil\log_2 w_X\rceil,\qquad R=w_Zq_X(1+\ell),\qquad
 Q=w_Xq_Z,\qquad L=1+R(Q-1).
\]
Here \(L\) counts slices of a code construction, independently of the rotation precision.

\begin{theorem}[Weight reduction with a common rotation circuit]\label{th:low-finite}
There is a binary CSS code with each check of weight at most six and each qubit in at most six checks in total. Its parameters satisfy
\[
 n\le n'\le 33nq_XLR,\qquad k'=k,\qquad
 d'_X\ge \frac{L}{w_X}d_X,\qquad d'_Z\ge\frac{d_Z}{R},
\]
where primes denote the new code. There is a linear isomorphism \(\pi:V'/B'\to V/B\) and a fixed CNOT circuit \(P\) on the new block, of depth
\[
 s\le 2\lceil\log_2 w_X\rceil+\lceil\log_2 q_X\rceil .
\]
For any code-preserving product \(D\) of diagonal single-qubit gates on the input, the circuit
\[
              P^\dagger(D\otimes I)P
\]
on the output acts by exactly the same logical operator under \(\pi\). The \(n\) sites carrying \(D\) are fixed. The CNOT layers consist of disjoint pairs, with no geometric restriction on the pairs.
\end{theorem}

The proof in Appendix~\ref{app:low} constructs the quotient map by splitting the \(X\) generators, distributing the \(Z\) checks among slices, and replacing each assigned row by local constraints. Only the first step requires a nontrivial circuit to recover the rotation coordinates.

\subsection{Application to addressable gates and the cost in depth}\label{sec:low-depth}
\begin{proof}[Proof of Theorem~\ref{th:low-main}]
Use Theorem~\ref{th:low-finite} on the \emph{entire} code of Theorem~\ref{th:all-linear}, including the subset registers, readouts and auxiliary memories. Its four input bounds are constants at fixed \(h\). Thus \(N\le N'\le C_h' N\), the dimension is unchanged and both distances are linear in \(N'\). The quotient isomorphism transports the fixed data and auxiliary coordinates once and for all. It intertwines each transversal diagonal operator with its corresponding circuit on every logical state, including superpositions entangled across the two factors. In particular the auxiliary action is exactly the one in Theorem~\ref{th:all-linear}. There is no requirement that the auxiliary coordinates be linear. The number of addresses of each arity is unchanged and hence linear in \(N'\).

For the projective criterion of Sec.~\ref{sec:projective-criterion}, pull the phase exponent back by the linear projection. Each input coordinate is computed from at most \(q_X(1+\ell)\) bits, and each bit contributes to at most \(w_X\) such coordinates. The resulting sum of local terms still has bounded incidence at fixed \(h\). Its differences on the logical quotient are the pullbacks of the original differences, so a nonzero repeated intersection stays nonzero. The \(2h\) directions describe the arithmetic complex providing the phase. The added trees, slices and faces are a CSS realization of its logical action. We do not require a new cubical embedding of the reduced checks.
\end{proof}

There is a useful converse in this circuit model. Let \(D\) be a layer of single-qubit dyadic phase rotations, let \(P\) have CNOT depth \(s\), and suppose \(P^\dagger(D\otimes I)P\) has a nonzero \(h\)-fold logical phase difference in the linear CSS coordinates. If \(d'_Z>2^s\), then
\[
                            2^s w'_X\ \ge\ 2^h .
\]
Indeed, at the rotation layer the conjugated code is CSS. Its \(X\) generators have weight at most \(2^s w'_X\) since each layer at most doubles a support. A weight-one dual logical there would pull back to one of weight at most \(2^s\) on the reduced code. The conjugated code thus has dual distance at least two. The linear change of coordinates preserves the nonzero difference, so Proposition~\ref{pr:level-weight} applies at that layer. For the singleton address just constructed, the difference is nonzero before the nonlinear identification of auxiliary digits, as in the proof of Theorem~\ref{th:all-linear}. Consequently \(s\ge h-\log_2 6\) for large blocks at fixed \(h\). This bound refers to a circuit with one rotation layer between a CNOT circuit and its inverse.

\section{Outlook}\label{sec:outlook}
Theorem~\ref{th:all-linear} establishes that, at each fixed level \(h\ge3\),
a single asymptotically good qLDPC block supports a linear number of
individually addressable diagonal gates. The construction combines
the self-intersection of a twisted logical class with two transfer maps
that yield independent logical phase parities. The following extensions
concern the logical action of these gates, the choice of their supports,
and the dependence of the construction on \(h\).

\paragraph{Strong addressability at linear density.}
In the protected tensor decomposition, each selected gate acts trivially
on the untargeted data qubits, and its action on the auxiliary register
is independent of the data. Equation~\eqref{eq:upper-digits-h} isolates
the higher phase digits in that register through a change of logical
coordinates that can depend nonlinearly on the data. A stronger objective
is to realize \(\Theta_h(N)\) addresses in a fixed Pauli logical basis
with identity action on every untargeted logical qubit, including the
auxiliary qubits, while retaining \(K,d_X,d_Z=\Theta_h(N)\).

\paragraph{Interactions between logical groups.}
The supports in Eq.~\eqref{eq:h-counts} lie within designated groups
of \(h\) data qubits. One approach to extending this connectivity is to
construct fault-tolerant logical permutations that preserve the protected
tensor decomposition. If such a permutation maps a chosen set of at most
\(h\) qubits into one group, conjugating a gate on that group by the
permutation gives the corresponding gate on the original set. A natural objective is to route a linear number of disjoint
sets to distinct groups in parallel, with a bound on the additional
circuit depth.

\paragraph{Generation of the full diagonal Clifford hierarchy.}
For each fixed \(h\ge3\), the construction on \(\Sym^{2^{h-1}}(L)\)
in Ref.~\cite{companion} realizes the full diagonal group at level \(h\)
on \(\Theta_h(N^{1/2^{h-1}})\) principal qubits, with the remaining
logical qubits initialized to \(\ket{0}\). The corresponding open problem
for arithmetic projective codes is to generate this group on
\(g=\Theta_h(N)\) protected data qubits while retaining linear \(X\)-
and \(Z\)-distances. Up to global phase, it suffices to realize
\(C^mR_{h-m}\) on every subset of \(m+1\) data qubits for
\(0\le m<h\)~\cite{cgk,companion}. For \(h=3\), this generating set
consists of \(T\) on every qubit, \(\CS\) on every pair, and \(\CCZ\)
on every triple.

The distinction between generation by composition and realization in
one layer is essential. Independent products of the \(h\)-qubit gates
\(C^{h-1}Z\) alone give \(2^{\binom{g}{h}}\) distinct logical operators,
since a basis state of Hamming weight \(h\) detects the coefficient of
its own support. A single layer of physical \(R_h\) powers on \(N\) qubits
admits only \(2^{hN}\) choices. Thus realizing the full group in one
such layer would require \(\binom{g}{h}\le hN\), or \(g=O_h(N^{1/h})\).
The permutation approach above would instead allow successive layers
to act on different groupings of the same data qubits.

\paragraph{Dependence on the hierarchy level.}
The ratio \(hM/N\) of protected data qubits to physical qubits is
bounded below by a positive constant for each fixed \(h\). Quantifying
and improving this bound as \(h\) increases, while maintaining both
relative distances, would clarify the resource cost of finer rotations.
For the weight-six encoding, Sec.~\ref{sec:low-depth} establishes an
\(\Omega(h)\) depth lower bound for a single rotation layer conjugated by
a CNOT circuit. Whether a matching \(O(h)\) upper bound can be achieved
in this model remains open.

\vspace{0.2in}
\emph{AI disclosure.} The authors developed the research program and all ideas for this paper. Large language models (ChatGPT and Claude) were used to assist with and improve the writing, create figures, find references, and adapt the distance proof of the arithmetic complex in Ref.~\cite{gj} to the present projective qLDPC code construction.

\clearpage
\appendix
\addtocontents{toc}{\protect\newpage}

\section{Determinant formulas on the base}\label{app:charts}

The equal-degree partition of Sec.~\ref{s:inputs} can be made in consecutive groups of four pairs by assigning the two outer pairs to one part and the two inner pairs to the other.

\paragraph{Determinant data for the seed.}
Here are the local polynomials needed to reconstruct the density and check its divisors. For a set \(J\) of places use the based Moore determinant \(D_J=\det(v_l^{Q^i})_{i,l}\) on the union of bases of the chosen residue lines. Its conjugate \(C_J\) applies the coefficient involution of Appendix~\ref{s:reserve}, with \(D_\varnothing=C_\varnothing=1\). Put \(I=\{1,\ldots,2r_0\}\), \(B_b=\{2b-1,2b\}\), and \(x_0=s-1\). For a pair \(T=B_b\), a set \(O\) of upper inactive endpoints and \(Z=I\setminus(T\cup O)\), define the chart polynomial
\begin{equation}\label{eq:seed-chart}
 D_{T\cup Z}^{a_D}C_{T\cup Z}^{a_C}D_Z^{(c-2)x_0}
 \left(C_{T\cup O}^{x_0}C_O^{(c-1)x_0}\right)^{[\mathrm{coeff}\,1/s]},
 \qquad a_D+a_C=2x_0 .
\end{equation}
Use the same based lines in all four determinants, at the corner with both \(T\)-endpoints lower. In the last factor apply inverse \(s\)-Frobenius to the coefficients and use \(y_i^{u_i}\) for the residue coordinates of every \(i\in T\cup O\). This gives the inverse \(s\)-power of the value on those lines. In particular the two active labels stay at this corner throughout the calculation. The reverse vector of Appendix~\ref{sec:frame5} enters only when changing the edge frame.

Take \(c=s-4r_0+7\) on the special pair \(B_1\) and \(c=3\) elsewhere. For pairs in \(\mathcal D\) use \((a_D,a_C)=(0,2x_0)\). For pairs in \(\mathcal C\) use the coefficient conjugate of the choice \((2x_0,0)\). The group character is the leading coefficient at infinity of the norm-one representative. Chart scalars are set to one at the all-lower endpoint and propagated so that restrictions on opposite faces agree after character transport. Equation~\eqref{eq:seed-cross} and the square calculation in Appendix~\ref{app:balance} give path independence in the live directions. The resulting pair cocycles are denoted by \(\alpha_b\).

For the complement put \(J=I\setminus B_1\), \(a=6r_0-9\), \(b=s-6r_0+8\), and \(\ell=3r_0-7\). In the next display let \(A=D_{I\triangle O}\), \(\bar A=C_{I\triangle O}\), \(L=D_{J\triangle O}\), and \(M=C_{B_1\triangle O}\), where \(\triangle\) denotes symmetric difference. At a vertex of type \(O\), the section \(w\) is the normalized product \(W_0W_1 W_*^{r_0-3}\) of
\begin{align*}
 W_0&=A^{a-2}\bar A^2 L^b M^{sb} C_O^{2s}D_O^{s(a-2)},\\
 W_1&=A^{s-4r_0+1}\bar A^{4r_0-4} L^2 M^{2s} C_O^{s\ell}D_O^{s(s-3-\ell)},\\
 W_*&=A^{s-3} L^2 M^{2s}D_O^{s(s-3)}.
\end{align*}
For upper live variables convert each physical \(s\)-power to the inverse \(s\)-power of the barred determinant in normalized coordinates, as in Appendix~\ref{app:balance}.

The nominal sheaf degrees of \(w\) and the \(\alpha_b\) add to \(q_i-1\) at place \(i\), with trivial total character. The actual polynomial representing the product on each top-dimensional cube at the lower corner has degree \(2(q_i-1)\) there, because the active pair is evaluated on an edge. Pairing it against the constant covector on top-dimensional cubes gives the sum over those cubes. On the chosen slice, \(\varrho\) is this covector evaluated on \(w\) and all the fully frozen pair factors. The \(d\) remaining factors give the \(a_i\) of \eqref{e:seed}. This determines the input to the integral calculation on codimension-one faces up to the common nonzero normalization of the period.

\section{The balanced determinant seed on a slice}\label{app:balance}
This appendix gives the arithmetic seed argument used in Sec.~\ref{s:inputs} and Appendix~\ref{s:reserve}. We follow the determinant construction and the repeated-root specialization of Li, Li and Liu~\cite[Sec.~4, version 1]{lll}. We give the transition and coefficient calculations here because the later construction in~\cite[Sec.~3.2]{llhl} uses different input data. It suffices to propagate in ordinary directions. The special pair is always frozen.

\begin{theorem}[Sliced determinant seed]\label{th:sliced}
Let \(r_0\ge8\) be divisible by four. Choose distinct odd walking degrees at least three with the balance of Appendix~\ref{app:charts}. Choose \(1\le d\le r_0-1\) ordinary pairs and one live axis in each. For these fixed degrees and all sufficiently large powers of two \(s\) one can choose the walking primes, a frozen slice and a fixed odd refinement such that:
\begin{enumerate}
\item The \(d\) directional one-cocycles have degrees \((3-2\delta_{ij})e_j\). Their product has nonzero sum over the top-dimensional cubes when paired with a density of degree \(q_j-1-(3d-2)e_j\) on each codimension-one face in direction \(j\).
\item In live charts the density contains the frozen factors in Appendix~\ref{app:charts}, up to nonzero type scalars. The sections \(w_\pm\) of Lemma~\ref{l:B} are defined on this refinement and are nowhere zero.
\item The slice imposes only fixed open compact conditions away from its live places. The charts and all these data pull back at any disjoint good level.
\end{enumerate}
\end{theorem}

\paragraph{Proof of Theorem~\ref{th:sliced}.}
We first construct the transitions on the frozen slice for arbitrary distinct primes, next choose primes by a polynomial nonvanishing argument and finally choose an orbit of frozen flags.

\subsection{Moving frames and the two determinant identities}\label{sec:frame5}
Use the skew-polynomial order \(\mathcal O=\mathbb K[\tau;\sigma]\) of Appendix~\ref{s:ore}, where \(\tau a=a^Q\tau\), \(\tau^2=z\). The following argument concerns the original group before imposing the frozen flags, odd refinement or auxiliary level.

\begin{lemma}[The vertex action before slicing]\label{lem:vertex-action}
Localize \(\mathcal O\) by inverting \(z\) and all walking primes \(P_i\). In its projective unit group let \(\Gamma_0\) act trivially by conjugation on the cotangent line of the local division order at zero. Then \(\Gamma_0\) acts simply transitively on the product of the walking vertex sets. The kernel of the vector of reduced-norm valuation parities acts simply transitively on the vertices of each fixed type.
\end{lemma}
\begin{proof}
Write a local representative at zero as \(\tau^a u\) with \(u\) a unit of residue \(c\in\mathbb K^\times\). On \((\tau)/(\tau^2)\) the unit acts by \(c/c^Q\) and the uniformizer acts on coefficients by the nontrivial involution. Triviality forces \(a\) even, and after multiplying by \(z^{-a/2}\) the unit residue belongs to \(\F_Q^\times\). Conversely these conditions suffice.

Take the standard vertex tuple given by the local maximal orders. At a walking prime the action on \(\mathcal V_i=\ker P_i(\operatorname{Frob}_{Q^2})\) identifies the residue algebra with \(\operatorname{End}_{k_i}(\mathcal V_i)\), \(k_i=\F_{q_i}\). Indeed the additive polynomial is separable with \(Q^{2D_i}\) roots. The central action factors through \(k_i\), giving dimension two. Since \(D_i\) is odd the constants generate a quadratic field over \(k_i\), and \(\tau\) acts by an invertible semilinear map implementing its involution. The linear and semilinear parts span the four-dimensional matrix algebra.

For any residue line \(\ell\) let \(L_i\) be the monic subspace polynomial of its \(D_i\)-dimensional \(\F_Q\)-space. Its coefficients lie in \(\mathbb K\) by \(Q^2\)-stability. As a skew polynomial it has \(\tau\)-degree \(D_i\). For \(a(z)+b(z)\tau\) the reduced norm is \(a\bar a+zb\bar b\). The two degrees have different parities, so the norm has \(z\)-degree equal to the skew degree. Here the norm is monic and divisible by \(P_i\), since the residue operator kills \(\ell\). Hence it equals \(P_i\) and the residue kernel is exactly \(\ell\). The constant term has norm \(P_i(0)\). Scaling it to \(\sqrt{P_i(0)}\) uses a norm-one constant \(\rho_i\).

Set \(E_i=\rho_i L_i\), \(N_i=\operatorname{adj}(E_i)\). The reduced adjoint also has constant term \(\sqrt{P_i(0)}\) and norm \(P_i\). Thus \(N_i\) represents an element of \(\Gamma_0\) and fixes every other standard walking vertex. At \(P_i\) its image lattice has elementary divisors \(1,P_i\). Modulo \(P_i\) its image is the line \(\ell\), by \(E_iN_i=P_i\). These lattices exhaust the neighbors of the standard vertex. At a tuple reached by \(\gamma\), the tuples reached by \(\gamma N_i\) exhaust its neighbors. Connectedness now proves transitivity.

If a projective unit fixes the standard tuple, at each walking prime its local representative is scalar times an integral unit. Multiply by central powers of the \(P_i\)'s to remove these valuations, and by a power of \(z\) to normalize at zero. These scalings have no other finite poles or zeros. The representative is now integral at all finite places with norm a unit there. In the coordinates \(a+b\tau\) this means \(a,b\in\mathbb K[z]\) and constant nonzero norm. The degree calculation forces \(b=0\) and \(a\) constant. The cotangent condition then makes \(a\) central. This proves freeness. The parity of determinant valuation records the change of type in a tree, so the assertion about the typed subgroup follows.
\end{proof}

In particular the typed quotient has one vertex of each type, as in~\cite[Eq.~(4.2)]{lll}. Its top-dimensional cubes are indexed once by the choices of lines at the all-lower vertex, with parallel incidences counted separately. The refined lattice is still free and need not be transitive.

For the calculation choose \(n_i\) with \(n_i^{Q-1}=\sqrt{P_i(0)}\). Divide each based determinant \(D_A\) by \(\prod_{i\in A} n_i\), writing \(\Delta_A\) for this normalization. Then \(\Delta_A^{Q^2}=\Delta_A\) on physical flags, because the determinant of \(Q^2\)-Frobenius on each based line is \(P_i(0)\). Use \(\overline\Delta_A=\Delta_A^Q\) there, represented polynomially by coefficient involution. The extension may be chosen as in Appendix~\ref{s:reserve}. Put \(\delta=\Delta_{\{j\}}\) for the pivot line. The constant coefficient of its monic linearized annihilator, meaning the coefficient of \(T\), is \((n_j\delta)^{Q-1}\) by Moore expansion. Thus
\[
 \rho_j=\delta^{1-Q},\qquad \rho_j^{Q+1}=1.
\]
These normalizations change chart expressions only by constants.

At a positive crossing of axis \(j\), the next vertex is represented by \(gN_j\). A transverse vector thus changes coordinates by \(N_j^{-1}=P_j^{-1}E_j\). Taking the determinant-one representative gives the following rule. Transport a transverse vector at \(i\) by \(E_j/\sqrt{P_j(\theta_i)}\). At \(j\) choose \(w_j\) with fixed nonzero volume against \(y_j\), and take \(E_j w_j\) as the new vector of the reverse line. This vector is independent of the companion at that volume. Multiplying \(y_j\) by \(\lambda\in k_j^\times\) multiplies the new vector by \(\lambda^{-1}\). The two evaluations in degree \(d_j\) therefore agree as edge characters since \((1+u_j)d_j\equiv0\bmod(q_j-1)\). This congruence holds for every multiple of \(e_j\).

Choose the volume so that the full Moore determinant of the concatenated based lines of \(y_j,w_j\) is \(n_j^2\). The quotient by \(n_j^2\) lies in \(\F_Q^\times\) by the linear coefficient of the full annihilator \(P_j(\tau^2)\). Varying the volume scales this quotient by the surjective norm \(k_j^\times\to\F_Q^\times\). With
\[
 R_{Aj}=\prod_{i\in A}\operatorname{Nm}_{k_i/\F_Q}P_j(\theta_i),
 \qquad \epsilon_A=|A|\bmod2,
\]
the primed determinants at the next vertex satisfy, for \(j\notin A\),
\begin{align}
 \Delta'_A&=\rho_j^{\epsilon_A}R_{Aj}^{-1/2}\,\delta^{-1}\Delta_{A\cup\{j\}},\notag\\
 \Delta'_{A\cup\{j\}}&=\rho_j^{\epsilon_{A\cup\{j\}}}R_{Aj}^{1/2}\,\delta^{-1}\Delta_A .
 \label{eq:seed-cross}
\end{align}
For the first identity eliminate the original \(j\)-columns, applying \(L_j\) to the others. For the second eliminate those same columns from the full \(j\)-space together with the \(A\)-columns. Computing instead with the full \(j\)-space first applies \(P_j(\tau^2)\) to the latter columns and gives \(R_{Aj}\). The transverse determinant normalizations supply \(R_{Aj}^{-1/2}\) in both cases. Multiplication of all output vectors by \(\rho_j\) contributes the indicated parity power since the degrees are odd and \(Q\equiv-1\bmod Q+1\). Conjugation gives both barred identities.

This is also a construction of the edge line. Assign the value at a based vector at the lower endpoint and identify that frame with the upper one at the transported reverse vector. Replacing the lower vector by a scalar changes the two values by the same multiplier. At the upper endpoint the reverse vector spans the image of \(E_j\), which is the reverse line since \(E_jN_j=P_j\). The companion choice therefore fixes the edge identification at every label.

The frames commute around a positive square. The two composite annihilators have the same kernel, the sum of the two original lines, and the same constant coefficient \(\sqrt{P_i(0)P_j(0)}\), so they agree. The transverse square roots also agree. For a pivot vector one may transport its companion across the other edge before applying the pivot rule, because that transverse matrix has determinant one. Either path now gives the same composite applied to the companion divided by the other square root. This verifies the square also on based vectors.

\subsection{Propagation in the live directions}
A vertex with moving frame \(g\) has a well-defined leading coefficient \(A_g\) at infinity after making its norm the product of the primes at its upper endpoints. The choice is unique since \(\F_Q^\times\) has odd order. Along an increasing step with upper set \(O\),
\[
 A_{gN_j}/A_g=\rho_j^{(-1)^{|O|}}.
\]
Indeed the adjoint preserves the leading coefficient at odd skew degree, and multiplication conjugates it when the preceding degree is odd. If a factor has character exponent \(a'\), multiply its local expression by \(A_g^{a'}\). One may take the kernel of the leading character on the typed lattice to make these frames single-valued.

For a pair \(T\) use the corner with both pair labels taken at zero and propagate only across \(j\notin T\). In Eq.~\eqref{eq:seed-chart} the newly deleted determinants contribute the inverse pivot powers of total exponent \(a_D+Qa_C+(c-2)x_0\). The newly inserted barred factors under inverse \(s\)-Frobenius contribute \(scx_0\), since \((\delta^Q)^{1/s}=\delta^s\). Thus their combined pivot factor is
\[
 \delta^{-a_D-Qa_C-(c-2)x_0-scx_0}=\rho_j^{a_C+c}.
\]
All post-crossing determinant sets have parity \(|O|+1\) modulo two. When odd, the additional \(\rho_j\) exponent is \(cx_0-2a_C+scx_0\equiv-2(a_C+c)\bmod Q+1\). This proves that \(a'=a_C+c\) cancels all line dependence. Conjugating the whole expression reverses \(a'\). The same calculation with one lower factor \(\Delta_Z^{x_0}\) and one upper factor \((\overline\Delta_O^{1/s})^{x_0}\) gives \(a'=1\) for \(w_+\) and \(-1\) for \(w_-\).

For the complement take \(Z=I\setminus O\). Every live crossing is outside \(B_1\). Write any one of the three displayed factors in Appendix~\ref{app:charts} as
\[
 \Delta_Z^u\overline\Delta_Z^v
 \Delta_{Z\setminus B_1}^{b'}\,
 \overline\Delta_{B_1\cup O}^{sb'}\,
 \overline\Delta_O^{sc'}\Delta_O^{sd'},
 \qquad u+v+b'=b'+c'+d'=x_0 .
\]
The inverse pivot exponent is \(u+Qv+b'+sQ(b'+c')+sd'=(Q-1)(1+v+s(b'+c'))\). When the new sets are odd the additional exponent is \(u-v+b'+s(d'-b'-c')\equiv-2(1+v+s(b'+c'))\bmod Q+1\). Thus the three character exponents are \(3+s(b+2)\), \(4r_0-3+s(2+\ell)\), and \(1+2s\). In an upper variable a physical \(s\)-power of a determinant is the inverse \(s\)-power of its barred value. Hence these factors too have ordinary polynomial representatives in the twisted upper variables, of degree \(e_j\) per live direction per factor.

The remaining ratios in Eq.~\eqref{eq:seed-cross} are nonzero constants depending only on the sets and the crossing place. Their products agree around each square by the based-vector calculation, applied to any one nonvanishing flag. Starting with scalar one at the all-lower type, absorb each ratio by its inverse on the next type. Swaps of successive steps connect all increasing paths. Equality of evaluations is equality of polynomials on the transverse stalks by injectivity.

A pair with one live direction now gives a one-cocycle, since on any supported square the two nonzero restrictions agree. A fully frozen pair gives a section in the live directions. On the active line \(i\), scaling by \(\lambda\in k_i^\times\) gives \(\lambda^{(2+u_i)e_i}=\lambda^{e_i}\), the required edge multiplier. Indeed \(u_i=q_i/s\equiv-1\bmod s+1\) and \((s+1)e_i=q_i-1\).

The sum of the complement character exponents, including the \(r_0-3\) copies of \(W_*\), is \(Q-(r_0+1)s+5r_0-3\), and the pair exponents sum to \((r_0+1)s-5r_0+4\). Their total is \(Q+1\). At the lower corner the total scaling exponent on every line is zero modulo \(q_i-1\), so the product on each top-dimensional cube is a scalar independent of the chosen bases and the leading frame. On each codimension-one face in a live direction the unused factors have degree \(q_j-1-(3d-2)e_j\). The following calculation establishes nonvanishing before fixing the slice.

\subsection{Middle coefficient and the balanced specialization}\label{sec:middle5}
Write \(r=r_0\) in this calculation. In each direction the embedding columns are indexed by the \(D_i\) conjugate square roots \(\xi\) of \(\theta_i\). Use one pair \((U_\xi,V_\xi)\) of variables for each. Put
\[
 d_A=\det\bigl(\xi^m (U_\xi\ {\rm if}\ m\ {\rm even},\
                               V_\xi\ {\rm if}\ m\ {\rm odd})\bigr)_{m,\xi},
 \qquad c_A=d_A(V,U),
\]
with the columns over \(A\) and rows from zero to one less than their number. These are the row coordinates of~\cite[Eq.~(4.3)]{lll}. To verify the simultaneous coordinate choice, invert the embedding matrix of the basis of each \(k_i\) as in Appendix~\ref{sec:jets}. In a fixed embedding, rows two apart differ by the scalar \(\xi^2\), since \(\tau^2=z\).

Take the first row and the second row divided by \(\xi\) as the two forms in the corresponding conjugate of the physical vector. They are independent, since otherwise the full Moore matrix on two independent \(k_i\)-vectors would have two dependent columns after the same change. Applying the coefficient involution shifts the physical rows by an odd number \(l\) of \(Q\)-powers fixing the residue field. It interchanges the two forms with common factor \(\xi^l\). Thus all determinants in the two families are represented up to nonzero constants by \(d_A,c_A\) in the same coordinates.

Put \(A=d_I,\ A'=c_I,\ J_b=I\setminus B_b\) and
\[
 L=\prod_{b\in\mathcal D}d_{J_b}\prod_{b\in\mathcal C}c_{J_b},\qquad
 U=d_{J_1}c_{B_1},\qquad
 V=\prod_{b\in\mathcal D}d_{B_b}\prod_{b\in\mathcal C}c_{B_b}.
\]
Multiplication at the all-lower corner gives, up to a common nonzero constant,
\begin{equation}\label{eq:R5}
 \mathcal R=A^{s-r-1}(A')^{2r-2}L^{s-1}
       \bigl(A^{r-3}(A')^{2r}U^{s-4r+4}V^{s-1}\bigr)^s .
\end{equation}
Indeed the active inverse powers convert to conjugate \(s\)-powers. All ordinary inactive pairs supply the factors of \(L^{s-1}\). The excess power on \(d_{J_1}\) from the special pair is \((s-4r+4)(s-1)\), and the complement supplies another \(s-4r+4\) there and \(s(s-4r+4)\) on \(c_{B_1}\). The total powers on \(A,A'\) are \((r-2)s-r-1\) and \(2rs+2r-2\).

Write \(\operatorname{mid}_b\) for extraction of \(\prod_\xi U_\xi^b V_\xi^b\). Each pair in Eq.~\eqref{eq:R5} has degree \(2(Q-1)\). The projective sum on each physical line has degree \(2(q_i-1)\) and extracts its middle coefficient, since the pure last power cancels with the point at infinity. In the embedding substitution the first exponent must be \(Q-1\) modulo \(Q\). It is at most \(2(Q-1)\), so it equals \(Q-1\). Repeating on the other digits proves the separate middle extractions. A change of two forms multiplies this extraction by its determinant to the power \(Q-1\), by the action on the top degree of the quotient by \((U_\xi^Q,V_\xi^Q)\). The desired sum is therefore nonzero precisely when \(\operatorname{mid}_{Q-1}\mathcal R\ne0\).

We first treat the roots as independent indeterminates. In a product of factors of multidegree two in each pair, raised successively to powers \(1,2,\ldots,2^{k-1}\), the middle extraction at \(2^k-1\) is the product of the corresponding powers of their middle extractions at one. At the low bit only the odd exponent one is possible, so there is no carry. We use this fact twice.

Construct a bipartite multigraph between \(\mathcal D\) and \(\mathcal C\) with degree \(\sum_{i\in B_b}D_i\) at vertex \(b\). Start with a doubled perfect matching. The remaining demands are even with equal totals on the two sides, so adding parallel pairs completes the graph. Match the embedding columns at each vertex to its incident edges \(E_b\). On each edge \(e\) specialize its two roots to the same indeterminate \(x_e\), retaining distinct variables \(z_e=(U_e,V_e)\) and \(z'_e=(U'_e,V'_e)\) at the \(\mathcal D,\mathcal C\) ends. Write \(p_e=U_eV'_e+V_eU'_e\), \(P_F=\prod_{e\in F}p_e\), and \(E_*\) for all edges. Determinants \(d_b,c_b\) below have the columns of \(E_b\). Define
\[
 V_0=\prod_{b\in\mathcal D}d_b(z)\prod_{b\in\mathcal C}c_b(z'),\qquad
 L_0=V_0(z',z),\qquad
 H=\left[\prod_e U_e V_e\right]V_0(z,z).
\]
For a doubled matching edge with variables \(x_a,x_b\), the middle coefficient is \(x_a^2+x_b^2\). On adding a parallel pair, extract the highest power of the first new root and then of the second. At both endpoints this uses the last odd row and then the last even row, since the degrees are even. The two endpoint types give complementary variable choices, leaving the former middle coefficient. Induction proves \(H\ne0\).

In a determinant with two columns at the same root \(x_e\), subtract \(x_e^2\) times row \(i-2\) from row \(i\), working down from the largest index. The two columns factor out \(x_ep_e\) and each remaining column contributes its root square plus \(x_e^2\). Suppressing only nonzero root factors, this gives
\[
 A,A'\sim P_{E_*},\quad L\sim P_{E_*}^{r-2}L_0,\quad
 U\sim P_{E_*\setminus E_1}d_1(z')c_1(z),\quad V=V_0.
\]
In \(L\) each edge is doubled in precisely the \(r-2\) determinants omitting neither endpoint.

Put
\[
 F_0=P_{E_*}L_0,\qquad F_1=P_{E_*}V_0,\qquad
 F_2=P_{E_*\setminus E_1}d_1(z')c_1(z)V_0 .
\]
Collecting powers in Eq.~\eqref{eq:R5} gives
\[
 \mathcal R\sim F_0^{s-1} F_1^{s(4r-5)} F_2^{s(s-4r+4)} .
\]
The three exponents occupy disjoint binary digits and sum to \(Q-1\). Indeed \(4r-5\) and \(s-1-(4r-5)\) are complementary below \(s\). Each \(F_i\) has degree two in each endpoint pair. For the first two, contracting \(p_e\) identifies the two endpoints in the other factor, since that factor is linear at each end. Their middle coefficients are \(H\).

For the third, first extract the unprimed coefficients at \(E_1\). Only \(d_1(z)c_1(z)\) involves them. Complementary row choices give the sum of the squares of the coefficients of \(d_1\), namely
\[
 d_1(1,1)^2=\prod_{e<f\text{ in }E_1}(x_e^2+x_f^2)=:\Delta .
\]
The remaining \(d_1(z')\) plays the role of \(d_1\) on the identified variables. Contracting all other edges gives \(H\Delta\). Consequently the specialized middle coefficient is a nonzero root factor times \(H^{Q-1}\Delta^{s(s-4r+4)}\).

\paragraph{Choosing actual primes.}
The specialization proves that the middle coefficient is a nonzero polynomial. It remains to find a tuple of irreducible polynomials whose conjugate roots preserve nonvanishing. To control the degree before choosing primes fix a power of two \(b>4r-5\), \(s\ge2b\). Replace \(U^{s-4r+4}V^{s-1}\) in the parentheses of Eq.~\eqref{eq:R5} by \(U^{b-4r+4}V^{b-1}\) and call the resulting polynomial \(\mathcal R_0\). Then
\[
 \mathcal R=\mathcal R_0 (UV)^{Q-sb},\qquad
 \operatorname{mid}_{Q-1}\mathcal R=
 \operatorname{mid}_{sb-1}\mathcal R_0\,
    (\operatorname{mid}_1 UV)^{Q-sb}.
\]
Indeed the low part has degree \(2(sb-1)\) per pair so only \(sb-1\) can occur modulo \(sb\). Apply the binary argument above to the higher digits. The product of the two middle polynomials without their powers is nonzero and has root degree \(O(s)\) for fixed place degrees.

It is symmetric within each place, hence is a nonzero polynomial of degree \(O(s)\) in the monic root-polynomial coefficients by weighted homogeneity of the elementary symmetric functions. On the coefficient grid over \(\F_Q\) it vanishes at most \(O(s)Q^{\sum_iD_i-1}\) times, by induction on the variables using the univariate root bound. For fixed \(D_i\) the number of monic irreducibles is at least \(Q^{D_i}/(2D_i)\) for large \(Q\), by excluding elements of proper subfields. Since \(Q=s^2\), an irreducible tuple survives. Square its coefficients to obtain the primes \(P_i\) with the required square roots. The distinct degrees separate the primes.

\paragraph{Passage to the slice.}
Partition all top-dimensional cubes by the orbit of the frozen tuple. Some part has nonzero sum. The stabilizer acts freely on the live vertices, and the slice quotient counts each top-dimensional cube of this part once. Choose an orbit representative for which the frozen lower endpoints are standard, by starting with a top-dimensional cube at the standard all-lower vertex.

At each frozen place impose trivial action on its selected line in the determinant-one residue frame, and at infinity kill the leading character. The former images lie in \(k_i^\times\) and the latter in the norm-one constant group, so their joint index is odd. At the frozen places one can now fix based vectors consistently from vertex to vertex. The transported values in the earlier formulas descend, and the product of the factors is the pullback of the original scalar at the all-lower corner. Its sum is unchanged in characteristic two. The extra conditions are local open conditions, also in the projective description by taking preimages under reduction and using the unique determinant-one scalar normalization over the residue fields. This proves Theorem~\ref{th:sliced}.\hfill\(\square\)

\section{A nonvanishing section and the degree bound on a codimension-one face}\label{s:reserve}
The density \(\varrho\) in Eq.~\eqref{e:seed} has two jobs. It detects the marked classes on the base, and it must leave room in the degree bound on codimension-one faces for the weights that will be introduced on the covers. We exhibit a nowhere-zero section \(B\) such that \(\varrho/B^m\) is still polynomial on every codimension-one face for a prescribed range of \(m\). We call the number of powers available for this division the \emph{reserve}. Here \(B\) denotes a polynomial section, in contrast with the boundary space in the binary CSS notation.

We choose \(B\) of degree \(b_j=2e_j\) so as to preserve the nonzero period. Use the primary spaces \(\mathcal V_i=\ker P_i(\operatorname{Frob}_{Q^2})\), of dimension two over \(\F_{q_i}\). A residue scalar \(f(z)\) acts by \(f(\operatorname{Frob}_{Q^2})\). A physical walking line selects its \(\F_{q_i}\)-line in \(\mathcal V_i\).

For a set \(J\) let \(D_J\) be the based \(Q\)-Moore determinant of Ref.~\cite{lll} on the direct sum of those lines, and \(C_J\) its coefficient conjugate. On the chosen physical vectors every determinant is nonzero, and both have degree \(\Sigma_i\) in each \(i\in J\). An involution \(\iota\) fixes the residue fields and conjugates the constant quadratic field \(\mathbb K=\F_{Q^2}\). Coefficients of the determinants may be taken in \(\F_{Q^{2l}}\) with \(l\) odd divisible by all the required degrees and residual multiplicative orders, as in Eq.~(4.1) of Ref.~\cite{lll}.

At each vertex of a top-dimensional cube use the physical labels before any endpoint twist. All frozen edges are viewed from their endpoint zero. Write \(O\) for its live endpoint-one set, and \(Z=I\setminus O\) for its complement in the full set of original walking places, including the frozen ones. Thus, when a live \(j\) changes endpoint from zero to one, it moves from \(Z\) to \(O\). A \(1/s\) power below is inverse Frobenius on field values. At a type-one endpoint the actual polynomial variable is the physical residue vector raised to \(u_i\), so that the \(1/s\) power of a determinant in type-one variables is represented by taking the coefficientwise \(1/s\) power before evaluating in the twisted chart.

\begin{lemma}\label{l:B}
After a fixed odd-degree refinement \(Y\to Y_0\), there are normalized sections whose values on top-dimensional cubes are proportional in the vertex charts to
\[
 w_+=(D_Z C_O^{1/s})^{x_0},\qquad
 w_-=(C_Z D_O^{1/s})^{x_0}.
\]
The normalization scalars in these charts are built into the symbols \(w_\pm\). They have opposite character factors. Their product \(B=w_+w_-\) lies in the ordinary polynomial sheaf \(\B\) of degrees \(b_j=2e_j\), with trivial character, and never vanishes on a residue tuple.
\end{lemma}
\begin{proof}
Use the fixed based-line and leading-character refinement in Theorem~\ref{th:sliced}. The transition calculation there applies directly to the two displayed expressions. In the normalized notation of Eq.~\eqref{eq:seed-cross}, the ratio for \(w_+\) at a crossing of \(j\), apart from type constants, is \(\rho_j^{(-1)^{|O|+1}}\). The chart factor \(A_g\) cancels it. Coefficient conjugation gives the inverse character for \(w_-\). Each variable occurs in one of the two determinants and has degree \((s-1)\Sigma_j=e_j\), since the inverse Frobenius acts on coefficients in the upper chart. The factors never vanish by independence of the primary spaces. Equality of restrictions can be tested on the remaining grids by injectivity. Multiplication gives the assertion about \(B\), without introducing another walking place.
\end{proof}

\begin{lemma}\label{l:reserve}
Let \(m\ge1\) and assume Eq.~\eqref{eq:reserve-count} below. On every codimension-one face the density \(D=\varrho/B^m\) is represented by a homogeneous polynomial of degree \(q_j-1-D_j^*-mb_j\) retaining the special factor \(F^a\) of Sec.~\ref{sec:h-reserve}.
\end{lemma}
\begin{proof}
For a specified set of \(d\) live directions it suffices that the following two inequalities hold, with \(n_{\mathcal C}\) the number of fully frozen ordinary \(\mathcal C\)-pairs,

\begin{equation}\label{eq:reserve-count}
  (r_0-3)(s-3)\ge m(s-1),\qquad 2n_{\mathcal C}\ge m .
\end{equation}
In every vertex chart evaluate the frozen coordinates from their all-lower corner. By the determinant formulas of Appendix~\ref{app:charts}, each of the \(r_0-3\) copies of \(W_*\), denoted by \(W_{j',O}\) for \(2\le j'\le r_0-2\) in~\cite[Eq.~(4.6)]{lll}, contains
\[
                  (D_Z D_O^s)^{s-3}.
\]
On physical labels \(D_O^s\) is a fixed nonzero scalar times \(C_O^{1/s}\). To see this, applying \(Q^2\)-Frobenius to the columns of the Moore matrix multiplies the determinant by \(\det_{\F_Q}(z|_{\oplus_{i\in O}V_i})=\prod_{i\in O}P_i(0)\). Here \(V_i\) is the selected residue line. The scalar is independent of that line. Since \(\iota\) is an odd power of \(Q\)-Frobenius and fixes the actual physical residue coordinates, \(C_O\) is consequently a fixed scalar times \(D_O^Q\).

In the type-one charts the converted factor is an ordinary determinant with inverse-Frobenius coefficients. All the other endpoint-one factors of each such \(W_{j',O}\) arise inside an \(s\)th power with all its \(O\)-variables, so the same conversion, or the coordinate rule after Eq.~(4.6) of Ref.~\cite{lll}, gives ordinary polynomial factors. Thus \((r_0-3)(s-3)\ge m(s-1)\) for sufficiently large \(s\) supplies every factor in \(w_+^m\).

For a fully frozen \(\mathcal C\) pair \(B_b\), equation (4.4) with \(c=3\), conjugated as in (4.5), contains \(C_Z^{2x_0}D_O^{2x_0/s}\). Indeed the union of the active frozen pair with its inactive zero set is the full \(Z\). The other factors still have ordinary polynomial representatives after evaluating that pair. This supplies \(w_-^m\). Neither division uses the special pair \(B_1\). The quotient carries the dual frame determined by those of \(\varrho,B\), and its degrees follow by subtraction.

On a codimension-one face at which the live \(j\)-endpoint is zero, the special pair still supplies \(D_{Z\setminus B_1}^{n}\) with \(n=(s-4r_0+5)(s-1)\). At endpoint one the remaining factor is the inverse-coefficient-Frobenius form of \(C_O^{n}\) with \(n=(s-4r_0+6)(s-1)\). Both determinants have a representative \(F=X^{q_j/Q}L+Y^{q_j/Q}M'\) in the coordinates of that face: in equation (4.3) the last residue-embedding column is linear in its two inputs. Homogeneous changes of the two projective coordinates preserve this form. Thus \(D=F^nD'\) with \(Q-n=O(r_0s)>0\).
\end{proof}

\section{Transfer from a principal congruence cover}\label{s:ore}
Let \(p:X\to Y\) be a cover, and let \(p_*\) denote summation over a fiber in a common frame. If the degree is even, \(p_*p^*B=0\) in characteristic two. We seek a section \(S\) with \(p_*S=B\). The section must belong to the prescribed polynomial sheaf. Choosing one lift of each top-dimensional cube independently would generally violate the compatibility condition on codimension-one faces. The construction has two steps. We first match the local expressions across adjacent top-dimensional cubes and then evaluate their sum over a fiber.

Let \(p_0\) be a good prime of odd degree \(d\), away from the fixed places. Here \(d\) denotes the residue degree only. We use \(d=1\) for the initial section on \(Y_1\). Write \(k=\F_Q[z]/p_0\), \(R=|k|=Q^d\), \(\theta=z\bmod p_0\), \(\beta=\sqrt\theta\). The principal congruence cover \(X\to Y\) has deck group \(G=\SL_2(k)\) by strong approximation. Temporarily extend the coefficient field so it contains the genuine primary space at \(p_0\) and all the determinants. The involution conjugating \(\mathbb K\) can still fix \(k\) and all the original residue coordinates, because all the corresponding extension degrees over \(\F_Q\) are odd. Only at the end will the section be projected back to the fixed coefficient field.

Write \(\mathbb K[\tau;\sigma]\) for the Ore algebra with \(\tau a=a^Q\tau\), \(\tau^2=z\). It acts on the true primary spaces with \(\tau=\operatorname{Frob}_Q\). For based physical lines \(V_i\) put
\[
 L_J(T)=\prod_{v\in\oplus_{i\in J}V_i}(T-v).
\]
This monic additive polynomial belongs to the Ore algebra: its kernel is stable under \(Q^2\)-Frobenius, so its coefficients are in \(\mathbb K\). Its \(\tau\)-degree is \(\sum_{i\in J}D_i\). The reduced norm is the monic central polynomial \(\prod_{i\in J}P_i(z)\). Indeed its matrix mod \(P_i\) has a kernel at the corresponding line. The reduced norm has exactly that total degree (use the split two-by-two model and the monic leading term), so the divisibility by these distinct primes gives equality.

At \(p_0\) identify the two-dimensional \(k\)-space with \(\mathbb K\otimes_{\F_Q}k\), with \(a\in\mathbb K\) acting by multiplication and \(\tau\) represented by \(\beta\) times \(\mathbb K\)-conjugation. Let
\[
 \Phi_J=\frac{L_J|_{p_0}}{\sqrt{\prod_{i\in J}P_i(\theta)}}\in\SL_2(k).
\]
The scalar depends on \(J,p_0\) only.

Denote by \(d_p(y)\), \(c_p(y)\) the \(D\)- and \(C\)-determinants on the auxiliary line with vector representative \(y\). Here a fixed \(\F_Q\)-basis of \(k\) specifies the ordered basis of the line by multiplying \(y\). In particular
\begin{align}
 D_{J\cup p,y}&=D_J\,d_p(L_Jy),&
 C_{J\cup p,y}&=C_J\,c_p(L_Jy).\label{e:aug}
\end{align}
For the first identity perform Moore elimination with the fixed columns placed first. In rows after those pivots the remaining columns are the \(Q\)-power rows of \(L_Jy\) on that based line. For the second apply the coefficient involution to the first identity: the matrices \(L_J|_{p_0}\) in residue coordinates have entries in \(k\), fixed by the involution. Uniform basis constants can throughout be retained by this same convention. Scalar multiplication by \(t\in k^\times\) on \(y\) scales both determinants by \(\operatorname{Nm}_{k/\F_Q}(t)\).

Use horizontal residue frames on the principal cover. Two fixed independent parallel vectors at the level place have moving coordinates \(u,v\), a determinant-one frame. As the principal sheet varies at a fixed base cell, every determinant-one frame occurs once. Define
\begin{equation}\label{e:frame}
 U(u)=\big(d_p(\Phi_Z u)\,d_p(\Phi_O u)^{1/s}\big)^{x_0},\qquad
 V(v)=\big(c_p(\Phi_Z v)\,c_p(\Phi_O v)^{1/s}\big)^{x_0}.
\end{equation}
The following gluing check uses the same neighbor acting on the transverse primary spaces and on the level vectors.

One may use right multiplication to label the vertices. Then the change of coordinates acts by its inverse on \emph{all} transverse vectors. Equivalently work in the moving-coordinate direction in which the old \(j\)-line is the kernel of the forward linear operator \(E_{\rm raw}\). This operator is a constant multiple of \(L_{\{j\}}\). In the right-lattice convention, if the new lattice is \(hN\mathcal O^2\), its image line at the old lattice is killed by \(\operatorname{adj}(N)\), and the change from \(h\)-coordinates to \(hN\)-coordinates at the other places is \(N^{-1}\). These are the same projective operator. Use determinant normalization at \(p_0\) to write the change there as \(E\). Local frame choices at the finitely many vertex types only conjugate this description.

\begin{lemma}\label{l:glue}
The values on top-dimensional cubes of \(B\,U(u)V(v)\), defined in the vertex charts, give a zero-section of \(p^*\B\) over the temporary extension field.
\end{lemma}
\begin{proof}
At an edge in direction \(j:0\to1\), all lines in \(Z\setminus\{j\}\) and in \(O\) are transported by \(E_{\rm raw}\). The inserted type-one \(j\)-line is the image of its rank-one map on the \(j\)-primary two-space. This follows also by reversing the lattice inclusion. Write \(Z',O'\) for the resulting lists. With composition of additive polynomials there are constants \(c_Z,c_O\in\mathbb K^\times\) such that
\[
 L_{Z'}E_{\rm raw}=c_Z L_Z,\qquad
 L_{O'}E_{\rm raw}=c_O P_j(z)L_O .
\]
For the first, the preimage of the new sum of lines is the old sum including the one-dimensional \(j\)-kernel. For the second, taking the preimage includes the \emph{entire} \(j\)-primary space in addition to the old \(O\)-lines. The displayed right-hand operator has this kernel, as \(L_O\) is invertible on the disjoint \(j\)-primary space and commutes with the central \(P_j\). The separable additive polynomials compared in each identity have the same \(Q\)-degree and hence differ by their leading constants. In particular no factor at the varying place has been discarded. After evaluation at \(p_0\) and determinant normalization, the two identities are
\[
       \Phi_{Z'}E=t_Z\Phi_Z,\qquad \Phi_{O'}E=t_O\Phi_O,
       \qquad t_Z,t_O\in\mathbb K^1 .
\]
Indeed the central \(P_j(\theta)\) cancels under normalization and a \(\mathbb K\)-constant becomes \(c/\sqrt{c^{Q+1}}\). For \(t\in\mathbb K^1\), \(d_p(ty)=t^{\Sigma_p}d_p(y)\), \(\Sigma_p=(R-1)/(Q-1)\), by scaling the \(Q\)-Moore rows. The conjugate factor on any other vector is multiplied by \(t^{Q\Sigma_p}\). Their product is unchanged. Applying this separately to \(Z\) and \(O\) proves that \(U(u)V(v)\) is the same scalar viewed from either endpoint. It also depends only on the physical walking lines, since each \(L_J\) depends only on the underlying subspace. Thus multiplying the already glued \(B\) by this factor is consistent at every incidence with a top-dimensional cube.

For polynomiality, pair \eqref{e:aug} with the factors of \(B\). Up to chart scalars independent of the physical walking labels, the product just constructed equals
\[
 \big(D_{Z\cup p,u} C_{Z\cup p,v}\big)^{x_0}
 \big(D_{O\cup p,u} C_{O\cup p,v}\big)^{x_0/s}.
\]
The norm scalar in \(\Phi_J\) only rescales the auxiliary basis, by a factor independent of the walking lines. The auxiliary vectors are fixed at the vertex where the polynomial is specified. Each walking variable in \(Z\) has degree \(2x_0\Sigma_i\). For \(O\) the inverse Frobenius is a coefficient operation in the twisted variable and gives the same degree. Freeze the old fixed edge coordinates. These polynomials are honest vertex stalk elements. Opposite edge restrictions agree on every transverse residue tuple by the endpoint calculation, and evaluation there is injective in the indicated degrees. They therefore define a zero-section.
\end{proof}

\begin{lemma}\label{l:frame-trace}
For every fixed physical walking tuple, \(\sum_{(u,v):\det(u,v)=1}U(u)V(v)\) is a nonzero constant depending on the level but independent of the tuple and its endpoint type.
\end{lemma}
\begin{proof}
Write \(r=\log_2 R=2ad\), \(\beta_t=\beta^{Q^t}\), \(0\le t<d\). The embedding-column calculation in Appendix~\ref{sec:middle5}, applied at the auxiliary prime, shows that the determinant of \(d_p(y)\) has one column for each \(t\), linear in \(y^{[Q^t]}\). Its rows have entries \(\beta_t^j L_t\) at even \(j\) and \(\beta_t^j M_t\) at odd \(j\), where \(L_t,M_t\) are independent linear forms on that two-dimensional input. For \(c_p\) the two forms are exchanged with the same invertible change of coordinates, up to an overall nonzero scalar. These constants are the ones at the fixed auxiliary prime alone. Both determinants in the same band use precisely the same \(\Phi_J\).

Expand the exponent \(x_0=2^a-1\) in binary. For \(Z\) the slots on \(u\) are \(2at+k,\ 0\le k<a\). For \(O\) they are \(2at+k-a\) modulo \(r\). Reduction modulo \(r\) is valid on the level vector coordinates in \(k\). The coefficients of \(O\) retain their specified inverse Frobenius. Together these cover each of the \(r\) binary positions once. The same holds independently on \(v\). In particular \(U,V\) are ordinary homogeneous polynomials of degree \(2^r-1\) on the two entries of their respective vectors on \(k\)-points. They are constant on each nonzero projective line, and each separately sums to zero over the lines, by the finite-field projective moment of degree \(R-1\).

Any ordered pair of distinct lines has \(R-1\) determinant-one vector frames above it. Since the characteristic is two and \(R-1\) is odd, the desired sum therefore equals
\[
                  \sum_{\ell\in\mathbb P^1(k)} U(\ell)V(\ell).
\]
At homogeneous degree \(2(R-1)\) the projective sum extracts the middle coefficient \(X^{R-1}Y^{R-1}\). To contribute, exactly one \(X\) is chosen in each pair of slots of weight \(2^j\). This follows successively from the low binary digit of \(R-1\). There are two choices in the slot and there is no carry when the count is one.

Thus at each slot the contraction is the alternating pairing on its two-dimensional space of linear forms. It is invariant under the common determinant-one \(\Phi_J\), including at its Frobenius translates. The contraction can consequently be computed with \(\Phi_Z=\Phi_O=1\). The original slot partition proves that the contractions factor over the \(2a\) determinant pairs, with their stated Frobenius powers.

For one such pair the change of basis \(L_t,M_t\) contributes its nonzero determinant for each \(t\). In the basis of those forms, choosing \(L_t\) or \(M_t\) in the first determinant forces the complementary choice in the second. Because the two row patterns are opposite, the resulting minor determinants in the two factors are identical. The sum of their squares is the square of their sum. By multilinearity in every column that sum is \(\det(\beta_t^j)_{0\le j,t<d}\), the Vandermonde on the distinct conjugates of \(\beta\). It is nonzero. So is its product over all pairs, including the upper band's coefficient Frobenius. No coefficient in this calculation uses the walking tuple or the sizes of \(Z\) and \(O\). This proves the lemma.
\end{proof}

\begin{corollary}\label{c:fixed}
There is a nowhere-zero section \(S\) of the fixed-alphabet sheaf \(p^*\B\) with \(p_*S=B\).
\end{corollary}
\begin{proof}
Divide the section in Lemma~\ref{l:glue} by the nonzero level scalar in Lemma~\ref{l:frame-trace}. It has transfer \(B\). Its coefficients can in fact be descended without making a projection. For any nonzero \(y\) in the true auxiliary two-space the Moore determinant satisfies
\[
                 d_p(y)^{Q^2}=p_0(0)\,d_p(y).
\]
Indeed \(Q^2\)-Frobenius on a based auxiliary \(k\)-line is multiplication by \(\theta\) and has \(\F_Q\)-determinant \(p_0(0)\). Thus \(d_p(y)/d_p(y_0)\in\mathbb K^\times\) for any fixed nonzero \(y_0\). The same holds for the conjugate determinant.

Every \(U(u)V(v)\) is therefore in one fixed nonzero scalar multiple of \(\mathbb K^\times\), the multiple independent of the walking lines, the type sets and the frame. This also uses that inverse \(s\)-Frobenius preserves \(\mathbb K\). Its nonzero full sum lies in the same \(\mathbb K\)-line. After division, its normalized values belong to \(\mathbb K^\times\subset E^\times\). Multiplying by \(B\) gives nonzero \(E\)-valued evaluations in each vertex chart. The projective evaluation matrices are defined over \(E\) and injective in the indicated degrees. A linear left inverse over \(E\) consequently recovers vertex polynomials with coefficients in \(E\).
\end{proof}

\section{Transfer through powers of one arithmetic prime}\label{sec:jets}

To produce many independent phases, we also need a nonzero transfer to an intermediate cover whose degree over the base stays bounded. For this reason we now work at powers of a single linear prime. The intermediate cover is the one obtained by reduction modulo that prime. Theorem~\ref{th:jets} is the local identity that makes this choice work at every depth.

\subsection{The local trace identity}
We work with the two endpoint frames of a top-dimensional cube. They need not coincide, so the identity must hold for two independently chosen frames. The variable \(d\) in this calculation denotes the depth of the congruence quotient.

Put $Q=s^2$ for a power $s$ of two, $k=\F_Q$, $K=\F_{Q^2}$, and choose $\theta\in k^\times$. On the algebraic closure put $\pi(y)=y^{Q^2}-\theta y$,
$A_d=k[t]/t^d$, and $M_d=\ker\pi^d$, with $t$ acting as $\pi$. Choose $h_1\ne0$ in $M_1$ and $\pi h_{j+1}=h_j$. If $\omega_0\in K\setminus k$, the two vectors $h_d,\omega_0 h_d$ give an $A_d$-basis. Indeed $\pi$ is $K$-linear and separable and its first kernel has dimension one over $K$. In these bases the natural reduction $A_e^2\to A_d^2$ is $\pi^{e-d}$.

For a primitive vector $y$ define
\[
 D_d(y)=\gamma_d^{-1}\det\big((\pi^j y)^{Q^i}\big)_{0\le i,j<d},
 \qquad C_d(y)=D_d(y)^Q .
\]
Use $D_0=C_0=1$, $\gamma_0=1$, $\gamma_1=h_1$, and $\gamma_d=\gamma_{d-2}\operatorname{Moore}(h_1,\omega_0 h_1)$. The unnormalized determinant has $Q^2$-Frobenius multiplier $\theta^d$, since $Q^2$-Frobenius acts on the based $k$-line module $A_dy$ by $\theta+t$. The normalizer has the same multiplier. Hence $D_d,C_d\in K$, independent of the size of the splitting field.

Multiplication of $y$ by $v\in A_d^\times$ scales each determinant by $\bar v^d$, the determinant of multiplication by $v$ on $A_d$. Bars on ring elements denote residue. In particular projective scalar units congruent to one are harmless.

Let $G_d$ be the image of $\mathrm{SL}_2(A_d)$ in $\mathrm{PGL}_2(A_d)$ and let $H_d$ be its kernel of residue reduction to $\mathrm{SL}_2(k)$. Its elements have unique representatives
\begin{equation}\label{eq:jetsgroup}
         \begin{pmatrix}1&b\\c&u+bc\end{pmatrix},\qquad
         b,c\in t A_d,\quad u\in(1+t A_d)^2 .
\end{equation}
Indeed determinant being a square is necessary and sufficient for the class to have a determinant-one lift. Consequently
$|H_d|=Q^{2(d-1)+\lfloor(d-1)/2\rfloor}$, and $|G_d|/|H_d|=|\mathrm{SL}_2(k)|$ is fixed. The projective quotient matters because a truncated characteristic-two ring can contain nonidentity scalars of square one.

Use the two even-depth marks $u_1=(1,0)$ and $u_2=(0,1)$ and the three odd-depth marks $u_1,u_2,u_3=(1,1)$. Choose fixed residue companions $v_i$ with $\det(u_i,v_i)=1$. Let $a_d,b_d$ be the largest even and odd integers at most $d$, respectively, with the even depth allowed to be zero. For a matrix $P$ over $A_d$ with $\det\bar P=1$, define the following element of $K$ (arguments of $D_l,C_l$ are reduced to depth $l$):
\begin{align*}
 E(P)&=D_{a_d}(Pu_1)C_{a_d}(Pu_2),\\
 O_i(P)&=D_{b_d}(Pu_i) C_1(\bar P v_i)
              +C_{b_d}(Pu_i) D_1(\bar P v_i),\\
 J_d(P)&= E(P)\prod_{i=1}^3 O_i(P).
\end{align*}
The two frames $A,B$ below may be different and can have arbitrary higher digits. Inverse $s$-Frobenius is taken in $K$.
\begin{theorem}\label{th:jets}
For all $d\ge1$ and all such $A,B$,
\begin{equation}\label{eq:jets}
  \sum_{g\in H_d} J_d(Ag)^{s-1}\big(J_d(Bg)^{1/s}\big)^{s-1}=1 .
\end{equation}
The same formula holds after a common change of the input frame by any fixed determinant-one-residue matrix in $G_d$.
\end{theorem}
\begin{proof}
At depth $l\ge2$, replacing $y$ by $y+\delta$ with $\delta\in M_1$ changes only the first column of its Moore matrix. Move the columns $\pi^{l-1}y,\delta$ to the front of the difference determinant. If they are dependent the difference is zero. Otherwise their span is precisely $M_1$, whose monic subspace polynomial is $T^{Q^2}-\theta T$. Eliminating the first two Moore columns applies this polynomial to the other columns $\pi y,\ldots,\pi^{l-2}y$. The change of the normalized $D_l$ is therefore
\[
 \det_k(\bar y,\delta/h_1)\,D_{l-2}(\pi^2y).
\]
Here $M_1=h_1K$ uses basis $1,\omega_0$, and $\bar y$ denotes the two coordinates of $\pi^{l-1}y/h_1$. This computation also proves the formula for $l=2$ with the empty determinant. For $C_l$ conjugate the formula. Its tangent scalar is in $k$.

Write \(T_d(A,B;g)\) for the summand in Eq.~\eqref{eq:jets}. We prove the following identity on each fiber, with \(\rho\) denoting matrix reduction modulo \(t^{d-1}\):
\begin{equation}\label{eq:fiber-jet8}
 \sum_{g\mapsto g_0} T_d(A,B;g)
   =T_{d-1}(\rho A,\rho B;g_0),
 \qquad g_0\in H_{d-1},\quad d\ge2 .
\end{equation}
The normal form in Eq.~\eqref{eq:jetsgroup} is surjective on reduction: the unit square has free coefficients at positive even powers of \(t\) and zero coefficients at odd powers. Fix one lift \(\tilde g\). Every other lift is uniquely \(\tilde g(I+t^{d-1}M)\) in the projective group with
\[
 M=\begin{pmatrix}0&x\\y&z'\end{pmatrix},\quad x,y\in k,\qquad
 z'=0\ (d\text{ even}),\quad z'\in k\ (d\text{ odd}).
\]
Subtracting a scalar matrix sets the first entry to zero. The determinant condition is exactly the displayed constraint on \(z'\), since \(2(d-1)\ge d\). The displacements \(\det(u_i,Mu_i)\) are \(y,x\) at even depth and \(y,x,x+y+z'\) at odd depth. They run bijectively through \(k^2\) or \(k^3\), respectively. Both bands see the same displacements because both residue determinants are one.

For each moving mark, write \(\tau_i=\det(u_i,Mu_i)\). The determinant difference calculated above makes its factor \(a_i+b_i\tau_i\) in the first band, and \(a'_i+b'_i\tau_i\) before inverse Frobenius in the second. The slopes are its factors at depth \(d-2\). For an odd alternant this follows by linearity in the two moving determinants, since the depth-one companions do not move. The opposite-parity factors stay fixed. Thus the sum for this coordinate is
\[
 \sum_{\tau\in k}(a_i+b_i\tau)^{s-1}
 \big((a'_i)^{1/s}+(b'_i)^{1/s}\tau^s\big)^{s-1}
 = b_i^{s-1}\big((b'_i)^{1/s}\big)^{s-1}.
\]
Indeed on \(k=\F_{s^2}\) the inverse \(s\)-power is the \(s\)-power. The polynomial has degree at most \(Q-1\), its constant sums to zero, and only the leading term can survive. Its character sum is \(Q-1=1\) in characteristic two. This equality also holds for zero slopes. Multiplying the coordinate sums replaces the moving depth by \(d-2\) and leaves the depth \(d-1\) factors intact. These are exactly the two depths in \(J_{d-1}\), including the empty factor at \(d=2\). This proves Eq.~\eqref{eq:fiber-jet8}. Summing over \(g_0\) reduces the assertion by induction to depth one.

At $d=1$ the first factor is one. Each $O_i$ equals $\kappa=\omega_0+\omega_0^Q\in k^\times$ by the determinant-one condition on $\bar P$. Its contribution across both bands is $\kappa^{(s-1)(1+s)}=1$. This proves the identity. A different input frame either conjugates the last kernel or changes the two frames and reindexes $H_d$, since $H_d$ is normal in $G_d$.
\end{proof}

The dependence on the selected linear prime can be checked directly. Choose \(u^{Q^2-1}=\theta\) and use \(h_l^{(\theta)}=u\theta^{1-l}h_l^{(1)}\) to identify the two based primary modules. Then \(\pi_\theta(ux)=u\theta\pi_1(x)\). In ring coordinates \(z(t)\in A_l^2\) this gives
\[
  D_l^{(\theta)}(z(t))
   =\theta^{-\lfloor l/2\rfloor\lceil l/2\rceil}
                  D_l^{(1)}(z(\theta t)).
\]
Indeed the scaling factors of the unnormalized determinant and its normalizer are, respectively,
\[
 u^{\sum_{j<l}Q^j}\theta^{-l(l-1)/2}
 \quad\text{and}\quad u^{(Q+1)\lfloor l/2\rfloor+(l\bmod2)} .
\] Divide and use \(u^{Q^2-1}=\theta\), summing the even and odd powers separately. The factor lies in \(k\), so is identical for \(C_l\). Any such overall factor on \(J_d\) disappears upon multiplying the two bands, since its total exponent is \(Q-1\). We checked this identity by 384 direct comparisons in \(\F_{2^{48}}\) for both nontrivial linear-prime parameters over \(\F_4\), through depth four.

\subsection{The local lattice at the level prime}
There are two uses of the primary module here, as an additive group for Moore elimination and as a rank-two module for level transport. They give the same action. Indeed the order map
\[
 \mathbb K[\tau;\sigma]/(p^e)\longrightarrow
       \operatorname{End}_{A_e}(M_e),\qquad p=z-\theta ,
\]
sends \(p\) to \(\pi\). Both sides are free of rank four over \(A_e\). Modulo \(t\) it is the split representation on \(M_1\), since the quotient map is \(\pi^{e-1}\). Its determinant is therefore a unit at every depth. The reduced norm is the matrix determinant under this splitting. For an element \(a+b\tau\), the relation \(\tau^2=\theta+t\) and conjugation on \(\mathbb K\) give determinant \(a\bar a+(\theta+t)b\bar b\), with bars here denoting constant conjugation. The quotient maps between depths intertwine the order action. This verifies that the last-digit calculation is made in precisely the representations of the arithmetic levels.

\subsection{From the trace identity to a section of bounded degree}

Write $B_0$ for the nowhere-zero section $B$ of Lemma~\ref{l:B} of multidegree $b_j=2(s-1)\Sigma_j$, with $\Sigma_j=(q_j-1)/(Q-1)$. Fix a good prime $p=z-\theta$ disjoint from the old places. Strong approximation for the norm-one group with the original compact opens yields all of $\mathrm{SL}_2(A_e)$ on reduction (reduce the full local group, lifting unimodular matrices).

Use the \emph{projective} principal levels, so the deck groups over the fixed slice $Y$ are $G_e$. Write $Y_1$ for residue level and $X_e$ for depth $e$. At fixed walking tuple set $A=\Phi_Z,B=\Phi_O$ as in Appendix~\ref{s:ore}, now at $A_e$, normalizing each Ore operator $L_I$ by the square root in $k$ of its \emph{residue} determinant. Its residue determinant is then one. The character of a central unit on $D_d,C_d$ only uses its residue. In particular the factor $P_j(z)$ in the upper endpoint identity is removed up to a central unit with residue one.

On $X_e$ set $S_e=B_0^4 J_e(Ag)^{s-1} J_e(Bg)^{(s-1)/s}$ in each top-dimensional cube. A sheet frame here is normalized to residue determinant one and is defined up to residue-one central units. The former condition defines a consistent choice of charts for the projective image. The endpoint identities in the proof of Lemma~\ref{l:glue} change each frame by multiplication by a norm-one constant in $K$, times central residue-one units. A norm-one constant $t_0$ scales $D_l$ by $t_0^{1+Q+\cdots+Q^{l-1}}$, and $C_l$ by the conjugate power. This exponent is zero modulo $Q+1$ for even $l$ and one for odd $l$. Consequently the even factors and every paired odd alternant are invariant at each endpoint.

For the vertex polynomial, distribute one walking determinant or its coefficient conjugate from $B_0^4$ to each auxiliary determinant. Each expanded product has four factors of each kind in each band before the exponent $s-1$: one of each in the even pair and one of each in each odd alternant. The Moore augmentation identity $D_{I\cup A_l y}=D_I\operatorname{Moore}(L_Iy,\pi L_Iy,\ldots)$ is elimination with the walking columns first. The auxiliary columns in the \emph{augmented} determinant are fixed at the vertex.

To check the walking degree when their number grows, fix a direction with residue field \(k_j/\F_Q\) of degree \(D_j\), a basis \(c_1,\dots,c_{D_j}\), and walking vector coordinates \((x,y)\in k_j^2\). In any Moore row \(s\), its entry in the walking column indexed by \(c_l\) is an \(\F_Q\)-linear function of \(c_l x,c_l y\). Over the splitting field it has the form
\[
 \sum_{t=0}^{D_j-1}c_l^{Q^t}
             (a_{st}x^{Q^t}+b_{st}y^{Q^t}).
\]
Multiply these columns by the inverse of the fixed embedding matrix \((c_l^{Q^t})\). There is now one column of degree \(Q^t\) in \((x,y)\) for each \(t\), regardless of the number of Moore rows. Multilinearity gives the same total degree \(\Sigma_j\) for every auxiliary depth. For depth zero use the unaugmented factor.

A coefficient automorphism given by an odd power of $Q$ fixes the physical walking coordinates (of fixed odd residue degrees) and acts as $Q$ on $K$. Apply it to the walking polynomial with the auxiliary columns held as numerical coefficients. On the normalized auxiliary \emph{values} this gives exactly $C_l$, since they belong to $K$. No condition on its action on auxiliary roots before normalization is required. In the upper band use the original inverse-Frobenius variable chart. We obtain the fixed multidegrees $4 b_j$, independent of $e$.

All scalar normalizations for these polynomial identities depend only on the type lists, chosen auxiliary bases and depth: the reduced norm of $L_I$ at $p$ is $\prod_{i\in I}P_i(\theta)$. Since the values on top-dimensional cubes divided by $B_0^4$ are in $K$ and the vertex evaluation maps are injective in these degrees for sufficiently large $s$, linear interpolation descends the coefficients to the original field $E$. The endpoint identities prove equality of restrictions at intermediate faces by the same injectivity. Zeros of $S_e$ are allowed.

By Theorem~\ref{th:jets} this gives the two transfers
\begin{equation}\label{eq:twotraces}
   (X_e\to Y_1)_*S_e=B_0^4,\qquad
   (X_e\to Y)_*(S_e\, S_1^*)=B_0^5 ,
\end{equation}
where $S_1^*$ denotes the pullback of the degree-one specialization of Corollary~\ref{c:fixed} on $Y_1$ with trace $B_0$. The second equality is the projection formula. Explicitly, in the frame of one top-dimensional cube over \(Y_1\) every lift has the same \(B_0\) and its two matrices are \(A g_0 g,B g_0 g\) with \(g\in H_e\) and \(g_0\) a fixed lift of the residue frame. Theorem~\ref{th:jets} sums the two bands to one. On that fiber \(S_1^*\) is constant. The remaining sum over \(Y_1/Y\) is therefore \(B_0^4\) times the transfer of \(S_1^*\), equal to \(B_0^5\). These are identities of sections by injectivity of evaluation on every transverse grid. Including \(S_1^*\) is essential since the residue cover has even degree, and pulling back the period without a weight would kill it.

\section{The finite cocycle and its parity expansion}\label{s:cert}
\begin{proof}[Proof of Theorem~\ref{th:seed}]
Use the product of the cyclic free resolutions in the $h$ base coordinates and in the $|D|$ binary fiber coordinates. Geometrically this is a product of universal covers of infinite lens spaces and real projective spaces, with sheet permutations acting by permutation of the fiber factors. The action of $J$ on the total space is free and the total space is contractible. Quotient cells are $(b,f,s)$, where $b$ is the vector of nonnegative base dimensions, $f:D\to\mathbb N$ is the vector of fiber dimensions, and $s\in\{0,1\}$ is the parity of the sheet labels. Give $D$ its lexicographic order. In direction $i$ the horizontal chain boundary is $T_i-1$ in odd base dimension and $1+\cdots+T_i^{m-1}$ in even positive dimension, with the usual preceding-degree sign. Fix conventions so that $T_i$ translates the fiber indices by $+e_i$ with its Koszul sign. Reversing a base generator changes the corresponding character sign.

For a cochain $w$ of fiber degree $q-1$, its unsigned-by-base vertical differential is
\[
 (\partial_v^* w)(f,s)=
 \sum_{u:f(u)>0}(-1)^{\sum_{v<u}f(v)}
 \{w(f-e_u,1-s)+(-1)^{f(u)}w(f-e_u,s)\}.
\]
Here $e_u$ decrements the multiplicity at $u$. This differential squares to zero and commutes with the signed translations. At fiber degree $q$, put $W_h=w_q$ at the single base index $b_q=(0^q,1^{h-q})$ and zero at other indices. Set $w_0(0,s)=s$. For $1\le q\le h$, define
\begin{align*}
 a_q&=(-1)^{h-q}\partial_v^*w_{q-1},\\
 t_q(f)&=\left(\sum_{u\in D}f(u)u_q\right)\bmod m,\\
 \lambda_q(f)&=(q/2^v)^{-1}\left\lfloor t_q(f)/2^v\right\rfloor
                      \pmod {2^{h-v}},\qquad v=v_2(q),\\
 w_q(f,s)&=\lambda_q(f)a_q(f,s).
\end{align*}
Use the least nonnegative residue for $t_q$ and invert the odd number in the displayed ring. We claim
\begin{equation}\label{eq:h-div}
 2^{\max(0,q-1)}\mid w_q(f,s),\qquad
 2^q\mid w_q(f,1)-w_q(f,0).
\end{equation}
Indeed an odd $f(u)$ in the vertical differential takes a sheet difference and an even $f(u)$ gives twice one sheet value plus a difference. Taking the difference of the two output sheets doubles every odd-slot difference and kills the even slots. This proves the same bounds for $a_q$ by induction, including $q=1$ directly. Since $q-1\ge v_2(q)$, the product defining $w_q$ is independent of the representative of $\lambda_q$ and satisfies \eqref{eq:h-div}.

Inductively $a_q$ is invariant under every signed translation. For $q=1$ this follows from $w_0$. Thereafter it follows by applying $\partial_v^*$ to the preceding translation equations and using $(\partial_v^*)^2=0$. Translating $f$ by $d\in D$ adds $q d_q$ to $t_q$, hence adds $d_q$ to $\lambda_q$ modulo $2^{h-v}$. Consequently
\[
 (T_i-1)w_q=\delta_{iq}a_q .
\]
In base index $b_{q-1}$ this is exactly the required cancellation with the vertical term $(-1)^{h-q+1}\partial_v^*w_{q-1}$. The other odd horizontal boundaries vanish. Every norm boundary in the support is in a direction $i>q$, where $w_q$ is invariant, and is zero modulo $m$. The last vertical differential is divisible by $2^h$ by \eqref{eq:h-div}. This proves closedness on every cell. The two fixed fiber vertices have sheet parity 0 and 1. Their section difference is the unit cochain at base index $(1,\ldots,1)$, the cellular external product of the coordinate characters. Restriction along $\Z^h\to G$ evaluates it to one.

It remains to pass from cellular cochains to bar cochains while retaining the parity representation. For a cyclic factor of order \(m\), write \((j,a)\) for the \(j\)-cell at sheet \(0\le a<m\) in the universal cover. Use the contraction

\[
 H(j,a)=
 \begin{cases}
  \sum_{r=0}^{a-1}(j+1,r),& j\text{ even},\\
  {\bf1}_{a=m-1}(j+1,0),& j\text{ odd}.
 \end{cases}
\]
The differential alternates between generator minus identity and the norm. Telescoping gives \(\partial H+H\partial=1-P\), where \(P\) augments onto the reference vertex. Also \(H^2=HP=PH=0\). On the product use the sum \(\mathscr H\) applying \(P\) on preceding factors, \(H\) on the indicated factor and identity afterwards. The preceding surviving factors have dimension zero. The same identities hold with product projection, since the cross terms in \(\mathscr H^2\) contain \(HP\) or \(PH\).

For an inhomogeneous bar generator \([a_1|\cdots|a_j]\) start at the reference vertex \(\Psi_0\). Extend by equivariance from the chosen generators, setting
\begin{equation}\label{eq:comparison-recursion}
 \Psi_j[a_1|\cdots|a_j]=
 \mathscr H\big(a_1\Psi_{j-1}[a_2|\cdots|a_j]\big).
\end{equation}
Indeed the usual comparison \(\mathscr H\Psi_{j-1}\partial_{\rm bar}\) is a chain map by induction, since the mapped boundary is a cycle of zero augmentation in degree zero. All its faces except the leading translated one vanish after \(\mathscr H\), by \(\mathscr H^2=0\) or \(\mathscr H\Psi_0=0\). The same argument kills a degenerate generator. This proves Eq.~\eqref{eq:comparison-recursion} with the bar differential that includes all merged faces.

Fix the base increments in \(a_i=(x_i,g_i)\), leaving each even binary translation \(x_i\) arbitrary. In one branch of Eq.~\eqref{eq:comparison-recursion} keep a formal bit for each fiber sheet. Translation permutes the bits according to \(g_i\) and adds \(x_i\). Projection resets a bit to zero or kills the branch if its dimension is positive.

At a binary contraction in either parity of the cell dimension, the branch survives precisely when its sheet bit equals one, and the outgoing sheet is zero. Thus each sheet remains affine linear in the input translations. To avoid conditioning on the data, sum over every possible contraction position, multiplying each branch by the bit testing its survival. Its sign depends only on the permutation of the graded cells. On passing to the quotient the remaining sheet parity \(\sigma\) is also affine linear. No step requires the \(a_i\)'s to commute or their translations to arise from a section.

A branch with \(q\) fiber steps therefore contributes, up to sign,
\[
 \left(\prod_{j=1}^q \epsilon(\ell_j)\right)
 \left(W_0+\epsilon(\sigma)(W_1-W_0)\right)
\]
with \(\ell_j\) affine and \(W_s=w_q(f,s)\) at the final cell. The two divisibilities in Eq.~\eqref{eq:h-div} give \(2^{r-1}\) for each coefficient multiplying \(r\ge1\) bits. Apply Eq.~\eqref{eq:xor} to these \(r\) bits. A complemented parity is one minus a parity. Subtracting the zero-data value leaves precisely a sum of weighted binary linear readouts modulo \(2^h\).
\end{proof}

\section{Comparison of cubical and simplicial representatives}\label{s:cube}
The physical code uses cubes, whereas the bar cocycle and cup product use simplices. We compare the two descriptions under subdivision, evaluate the product on the marked classes and check compatibility with a change of representative.

Use the staircase triangulation of each ordered cube. Its signed shuffle \(S_{\#}\) maps a cubical chain to the triangulation. Iterated Alexander--Whitney \(A_{\#}\) maps back to the tensor of the interval chain complexes. On a full cubical face the shuffle contains all orderings of its active directions. Only the increasing ordering survives all the interval cuts in \(A_{\#}\). Hence \(A_{\#}S_{\#}=1\). On a simplex \(\sigma\) the other composition is homotopic to the identity within its smallest cubical face. Recursively cone the cycle
\[
               (1-S_{\#}A_{\#})\sigma-K\partial\sigma
\]
to its first vertex, and call the resulting chain \(K\sigma\). In degree zero the difference is zero. Every vertex of the displayed chain is above the first vertex in the cubical coordinate order. Coning is therefore an ordered simplicial chain, and the boundary formula gives \(\partial K+K\partial=1-S_{\#}A_{\#}\). A simplex in a face is treated inside that same face, including for upper endpoints. This proves the comparison with any sheaf evaluated in the common face frame.

Form the two connecting cochains on simplices first, cup them there, and define the physical cubical mark by \(S^{\#}\) of their cup. Applying \(A^{\#}\) to the cubical mark returns a representative differing from the original by the coboundary of \(K^{\#}\) on the simplex mark. The side restrictions of this primitive use only the backgrounds and polynomials of the face supporting it. Thus the degree estimates on codimension-one faces apply.

For a cubical word \(x\) and a one-cochain \(u\), use the cochain homotopy of Sec.~\ref{par:homotopy} on \(X\times I\). Applying \(A^{\#}\) to the interpolating cocycle gives a simplicial cocycle with endpoint values \(A^{\#}x\) and \(A^{\#}(x+du)\), as required in Appendix~\ref{sec:descent5}.

\section{Polynomial projection and descent}\label{app:project}
\subsection{Controlling the scale exponents}
\begin{proof}[Proof of Lemma~\ref{lem:h-window}]
At a fixed finite background, a readout of an independent input slot is a sum of binary masses of sheet points satisfying specified trace-digit conditions. Expand the indicators over \(E\). For a conjugate of digit \(a\) in position \(\nu\) the scale factor is \(z_i^{2^{\nu+a}}\), paired with the digit power \(2^\nu\), with cyclic positions modulo \(a_E\). The pointwise product of the two packet indicators uses disjoint axes. The width of the digit expansions is bounded since the polynomial computing digit \(a\) of a sum has weight \(2^a\). A finite background indicator is expanded separately with the same rule. The common-origin convention makes the remaining finite permutations fixed once these background digits are specified.

\emph{Counting factors.}
Condition on the complete finite background as in Eq.~\eqref{eq:finite-normal}. Each term is the product of a background indicator, a scalar coefficient and a \emph{single} bit readout of the independent based slots. A trace digit in position \(a\) is a polynomial of weight \(2^a\) in conjugate digits by Witt addition. In one monomial it uses at most \(2^a\) conjugate factors. A conjugate of a digit in position \(a\) raised to \(2^u\) carries scale exponent \(2^{u+a}\), with positions initially read modulo \(a_E\). A point indicator uses at most \(\sum_{a<h}2^a=2^h-1\) such factors per axis. For the background there are at most \(d+1\) increments. The readout uses one further sheet indicator on each axis, since the two packets occupy disjoint axes. The field trace on the scalar supplies one \(t\)-power per field summand of the readout.

Lift each bit expression and raise it to \(T_0\). This gives its integer bit modulo \(2^h\), independently of the lift, since squaring increases the precision of agreement by at least one digit. Thus each expanded monomial has at most \(J_h\) powers of two on each packet axis. For the extra \(t\)-axis it has \(T_0\) powers, all in one lifted readout. The same packet bound applies to a finite background cochain without a readout.

\emph{Ordinary exponents.}
Character orthogonality requires the exponents to be \(P\) or \(H\), respectively, modulo \(2^{a_E}-1\). Merge pairs of equal powers into the next power cyclically. Each merge shortens the list. The resulting distinct powers form the unique binary representative of the specified nonzero residue. Thus there is one final digit. A tree with \(J\) leaves has depth at most \(J-1\). Every packet position lies between \(L-J_h+1\) and \(L\), and even subtracting a digit offset \(a<h\) causes no wrap. On the extra axis the crude interval is \([M_*-T_0+1,M_*]\). It too has no wrap. Consequently the scale sums are equalities of ordinary integers.

\emph{Why \(H/P=2^{h-1}\) suffices.}
Before lifting the readout bit, sum over \(l\) in the field at fixed sheet monomial, based slot and scalar digit, keeping all scale powers separate from their coefficients. A surviving mixed summand has the form
\[
 z^{\mathbf v(f')}t^{2^\nu}\,\kappa
 \sum_l\beta_l^{2^\nu} X_{f'}(v_l),\qquad
       f'=f^{2^u},\quad f\text{ primitive},
\]
with a fixed field coefficient \(\kappa\). Pure one-packet terms vanish by the zero marginals. In the \(T_0\)-th power let \(n_j>0\) be the multiplicities of the distinct formal summands used. They sum to \(T_0\). With \(s_2\) the binary digit sum, the coefficient has valuation
\[
 v_2\binom{T_0}{(n_j)_j}=\sum_j s_2(n_j)-1 .
\]
This follows from \(v_2(n!)=n-s_2(n)\). For a contribution nonzero modulo \(2^h\), we therefore have \(\sum_j s_2(n_j)\le h\).

Expand every \(n_j\) in binary in the extra-axis equality \(\sum_j n_j2^{\nu_j}=H\). There are now at most \(h\) leaves. If \(a_j=v_2(n_j)\), one leaf of summand \(j\) is at \(\nu_j+a_j\), so \(\nu_j+a_j\ge M_*-(h-1)=L\). The \emph{same} multiplicity occurs in its packet weights. All other contributions there are nonnegative. Hence
\begin{equation}\label{eq:h-multiplicity}
 2^{a_j+u_j}w_\infty(f_j)\le n_j2^{u_j}w_\infty(f_j)\le P
        \le 2^{\nu_j+a_j}.
\end{equation}
Cancel \(2^{a_j}\). Since \(w_\infty(f_j)\ge1\), we obtain \(0\le \nu_j-u_j\le M_*\) and \(w_\infty(f_j)\le\min(P,2^{\nu_j-u_j})\). In particular, one need not assume that the original uncompressed positions \(\nu_j\) are all at least \(L\).

The coefficient of the summand is recovered by
\[
 \sum_l\beta_l^{2^{\nu_j}}X_{f_j^{2^{u_j}}}(v_l)
          =Y_{\nu_j-u_j,f_j}(y)^{2^{u_j}} .
\]
Choose this power of the corresponding lift before taking the \(T_0\)-th power whenever the indices satisfy Eq.~\eqref{eq:h-list}. For other indices choose arbitrary lifts. This prescription depends only on the individual summand, and is possible before the character sums. Every term containing an excluded summand is killed by a character sum or by its multinomial coefficient. This proves descent with arbitrary lifts.

For \(U_P\) without the extra axis the same argument stops after the ordinary packet bounds. Every surviving mixed moment is a Frobenius power of a retained packet moment, since its weight on each axis is at most \(P\). The background primitive uses only the packet calculation. On a pure-axis ordered staircase its comparison term is \((\prod_\alpha a_\alpha)^P\) by the unique trace digit \(L\), and it vanishes on the other orders.
\end{proof}

\subsection{Descent on faces and compatibility with the cochain homotopy}\label{sec:descent5}

\paragraph{Flat frames.}
For a face \(f\), work at its lower corner, evaluating all directions active in \(f\). A change of origin along an oriented edge of type \(i\) adds the background increment \([a_i]\), with the negative used on reversing the edge. For a square, the two restrictions of \(a_i\) agree in the square stalk. Their Teichm\"uller images therefore agree after evaluation. In a polynomial chart these increments have digit zero equal to the corresponding homogeneous polynomial and all higher Witt digits zero. The identity around a square holds in each remaining inactive variable, since the two paths use the same ordered-axis entries up to commutation. In particular no additivity of the Teichm\"uller map is needed.

For a monomial \(f_0\) of weight vector \(v\), translate its argument by a background tuple \(c\). Witt addition is homogeneous, and every term has the form \(q(c)g^{2^u}\) with \(g\) primitive, or has only one packet and vanishes after integration against a distribution with zero marginals. Here
\[
 \deg_{\rm wt}q+2^u\deg_{\rm wt}g=v .
\]
The induced term on a moment is \(q(c)X_g^{2^u}\), a binary-linear map in that input. At an inactive direction \(j\) it has degree \(\sum_i v_i d_{ij}\) and the corresponding product of characters. Composition on the truncated list follows from the full translation action at a top-dimensional cube because the projection on each top-dimensional cube is surjective. To lift equality to a proper face, evaluate on all its transverse grids. Invert the triangular frame change in each top-dimensional cube and use injectivity of multivariate evaluation, one variable at a time. This proves the coface identities on the full polynomial spaces. In particular the graded quotients use ordinary polynomial restriction maps.

\paragraph{Lifting a closed simplex.}

After flat transport to its first vertex, a degree-two simplex cocycle is specified freely by the values on \([0,i,j]\). The other faces are their signed sums by the relations on \([0,i,j,k]\). Lift each independent value separately through a surjective binary map of coefficient spaces on a top-dimensional cube, then extend by these relations. Hence a cochain formula that is constant on these fibers descends along with its cocycle identity. Lifts used on two different simplices need not agree, since the descended cochain value is independent of the lifts on each face.

\begin{proof}[Proof of Lemma~\ref{lem:h-faces}]
The mixed primitive moments are independent field coordinates on binary distributions with both marginals zero. Indeed a binary relation is the trace of a field linear combination. Its Frobenius expansion could annihilate such distributions only by being a sum of one-packet functions. The exponent vectors of the mixed primitive monomials have full disjoint simultaneous Frobenius orbits.

Each vector has a bit at position zero and all bits in \([0,L]\). A rotation carrying one such vector to another must send some occupied bit to zero and also the bit at zero into that same interval, impossible for a nonzero rotation since \(a_E>2L+1\). These are distinct ordinary polynomial functions on the field grid, after cyclic rotation of positive exponents and retaining zero exponents. Mixed monomials are independent modulo one-packet functions. This proves the assertion by trace duality. On each scalar tensor with one such coordinate, \(\beta\otimes x\mapsto(\beta^{2^i}x)_{0\le i<a_E}\) is an isomorphism by the Moore matrix of a binary basis of \(E\). Retaining a sublist therefore gives surjectivity on each top-dimensional cube.

The packet moment sheaf \(\J\) uses the weight box \(w_\infty\le P\). Under a translation by the background, any non-leading mixed term of \(f\) has the form \(q(c)g^{2^u}\) with \(g\) primitive and \(2^u v_\alpha(g)\le v_\alpha(f)\) in every axis. Thus \(u\le i\) and \(w_\infty(g)\le\min(P,2^{i-u})\) whenever \((i,f)\) is retained. The new term uses \(q(c)Y_{i-u,g}^{2^u}\). It strictly lowers \(w_1\), since every non-leading term of Witt translation consumes positive weight in the translation variables. The filtration by total weight therefore has ordinary polynomial quotients.

On a proper face take the full polynomial spaces for these degrees in each inactive direction, with character lines induced by the axes. The contribution to the degree in direction \(j\) is
\[
 (d_{fj}-2^u d_{gj})+2^u(2^{i-u}c_j+d_{gj})=2^ic_j+d_{fj}.
\]
For the morphism use products of the scalar polynomial raised to \(2^i\) and the moment polynomial on the same face. This gives the indicated maps also on intermediate faces. Restrictions compose by the translation rule on top-dimensional cubes and grid injectivity, since
\[
 0<2^ic_j+d_{fj}\le Hc_j+P D_j^*<q_j
\]
by the size conditions in Sec.~\ref{sec:h-reserve}.

To descend a simplex identity, lift the independent based slots in a top-dimensional cube and extend by the cocycle equations. The values on all faces are independent of the lift by Lemma~\ref{lem:h-window}. The same argument applies to simplices in the subdivision of \(T\times I\). At fixed background a binary-linear section of the slot projection preserves the representation as a sum of weighted parity readouts.

For a codimension-one face, substitute its polynomial entries directly into the homogeneous formula of Lemma~\ref{lem:h-window}. The degree just computed and the flat frames of Appendix~\ref{sec:descent5} give one common polynomial of degree \(P D_j^*+Hc_j\) over the incident top-dimensional cubes. No polynomial lift through the projection on that face is required.
\end{proof}

\paragraph{Cochain homotopy on \(X\times[0,1]\).}

For each codimension-one face \(f\), every simplex in the subdivision of \(f\times I\) is evaluated in its own initial frame. Converting the data from the origin of the codimension-one face to that frame uses paths within that face. All summands from top-dimensional cubes incident to the same typed codimension-one face therefore use one polynomial, with a common boundary sign. Multiplying by the remaining section powers brings it to the degree in Eq.~\eqref{eq:h-face}. The sum vanishes for every side simplex. This proves the gauge comparison for arbitrary primitives on proper faces, including primitives with no lift in a smaller polynomial sheaf. The same reasoning in characteristic two applies to the finite background primitive comparing the marked residue with the ordered cup. The conversion of the simplicial mark to the cubical representative is justified in Appendix~\ref{s:cube}.

\section{Expansion and the two CSS distances}\label{s:metric}
The transfer controls a phase on a chosen class. Distance requires a bound on \emph{every} nonzero logical class, both in cohomology and in homology. The coefficient system has a finite filtration. We first establish the required estimates on its successive quotients, then lift them through the filtration. We keep track of the dependence on the local degrees because they must also satisfy the degree inequalities on codimension-one faces of Appendix~\ref{s:reserve}.

Write \(n=|G_e|\) in this appendix. The base is fixed, so the block length is proportional to \(n\). Binary Hamming weight and the number of occupied cell blocks differ by bounded factors.

\subsection{Distance and repair on the graded pieces}

We use the distance estimates of \cite[Theorems 8.2 and 9.1]{gj} for ordinary grades in degree two and the associated repair estimates in cochain degree one and chain degree three. The local expansion input is \cite[Theorem 13.1]{gj}. First we bound the mixing loss independently of the minimum walking degree.

\begin{parameterbound}
Let \(t\ge4\) be the fixed number of live directions, and suppose the ratio of the largest to smallest \(q_i\) is at most \(\tau=O(s^\alpha)\), \(\tau\ge1\). Suppose each local rate and its complementary rate are at least \(c/s\), with \(c>0\) fixed. For the distinct norm-one grids of \cite[Sec.~12]{gj} define
\[
 p_0=0,\quad p_j=jp_{j-1}+1,\quad
 A=2+(t-2)p_{t-2},\quad b_t=\binom{t-1}{\lfloor(t-1)/2\rfloor}.
\]
One may take
\[
 \rho^{-1}=O(s^{R}),\qquad L_{\rm mix}=O(s^{E_{\rm mix}}),\qquad
 R=t(1+A\alpha),\quad E_{\rm mix}=t b_t(\alpha+R).
\]
Here \(L_{\rm mix}\) is the \(L\) preceding Theorem 8.2 of \cite{gj}. Neither exponent depends on the minimum walking degree when \(\alpha\) is fixed.
\end{parameterbound}
\begin{proof}
In the proof of Theorem 12.2 of \cite{gj}, put \(a=\lceil t\tau\rceil\). The expression for \(B\) is a sum of a linear term in \(a\) and fixed multiples of \(a^j\), \(1\le j\le t-2\). Hence \(B=O_t(\tau^{t-2})\) and the interpolation constant \(C=taB^{p_{t-2}}\) is \(O_t(\tau^{A-1})\). Equation (13.1) there gives \(\rho^{-1}=t(2^t C\tau/\epsilon)^t\) with \(\epsilon=c/s\). This proves the first bound.

Their recurrence (6.1) has the exact solution
\[
 \kappa_{r,u}=\rho^{b}(1+\tau)^{1-b},\qquad b=\binom{r-1}{u}.
\]
Both endpoint values equal \(\rho\). For an interior entry, the two exponents of \(\rho\) add by Pascal's identity and division by \(1+\tau\) gives the stated remaining exponent. Put \(\kappa=\min_{r\le t,u}\kappa_{r,u}\). Then \(\tau/\kappa\le ((1+\tau)/\rho)^{b_t}\). In the expression preceding Theorem~8.2 of Ref.~\cite{gj} the coefficients depend only on \(t,j,\ell\), since \(c_{j\ell}=2^{j-\ell}\binom j\ell\). The powers of \(\tau/\kappa\) are \(j-\ell+1\le t\). The second bound follows. Theorem~9.1 of Ref.~\cite{gj} uses the same mixing condition. Its extra conversion constant may depend on the largest local length, which is fixed when the cover grows.
\end{proof}

\begin{lemma}\label{l:metric}
For the binary sheaf \(\mathcal M_h\) on the projective principal covers, each degree-two cocycle of weight \(w<\delta n\) is a coboundary with a primitive of weight at most \(Cw\). The same holds for dual two-cycles with boundary in place of coboundary. The constants are independent of depth.
\end{lemma}
\begin{proof}
We verify the geometry, the local codes and the spectral estimate separately, and then pass to the filtered coefficient system.

\subsection{Local evaluation codes and parallel faces}
Work on a sufficiently deep cover. In the notation of Gay and Jeronimo~\cite[Definitions 4.1 and 4.2]{gj}, label each inactive direction by its endpoint type and each active direction by a star. For \(t\) live directions it suffices to have embedded combinatorial neighborhoods of radius \(2t\), including their cubical incidences. Two faces with a common vertex then lift together through any chosen lift of that vertex. Their intersection is a face by the product description, and their lower intervals are the ordinary cube intervals. Each collection of edges in distinct directions through a vertex has exactly one completion. There are \(n_i=q_i+1\) edges in direction \(i\). The level argument below ensures this neighborhood condition. We do not need it on the initial small quotient.

Fix one ordinary graded polynomial sheaf and a face \(f\). Choose one vertex \(x_f\) of \(f\) and lift its star. In the notation of~\cite[Definition 4.8]{gj}, for \(i\in J_f=\operatorname{codir}(f)\) use
\[
 \Omega_{f,i}=E_i(x_f),\qquad U_{f,i}=E[X,Y]_{d_i},\qquad
   G_{f,i}(p)=\bigl(p(y_{i,\omega})\bigr)_{\omega\in\Omega_{f,i}} ,
\]
where \(E_i(x_f)\) is the set of \(i\)-edges, the subscript \(d_i\) denotes homogeneous degree, and the vector \(y_{i,\omega}\) uses the corresponding based endpoint chart, including the upper twist. These maps are injective since \(d_i<q_i\).

For each coface \(g\ge f\) keep the remaining inactive factors in these same frames, trivialize every active line at its chosen label and trivialize the character line over the lifted star. This gives one isomorphism \(\Psi_{f,g}\) to the tensor product over \(\operatorname{codir}(g)\). The square identity in Appendix~\ref{sec:frame5} makes these choices independent of activation order.

For every \(T\subseteq J_f\), every choice of the labels on \(T\) and every additional \(j\in J_f\setminus T\) with label \(\omega_j\), the corresponding incidence \(g\le h\) satisfies
\[
 \Psi_{f,h}R_{hg}\Psi_{f,g}^{-1}
 =(\operatorname{ev}_{\omega_j}\circ G_{f,j})\otimes
  \bigotimes_{i\in J_f\setminus(T\cup\{j\})}\mathrm{id}_{U_{f,i}} .
\]
This is Eq.~(4.4) of~\cite{gj} with the same \(\Psi_{f,g}\) for all incidences above \(f\). We use it only on the graded quotients.

Both endpoint codes are projective Reed--Solomon codes up to permutation and diagonal multipliers. The exponents \(\log_2 q_i\) are distinct and \(E\) contains the \(\F_{q_i^2}\). Taking the ratio of two conjugate independent linear forms identifies each residue projective line with the norm-one grid. For a form of degree \(d_i\), dividing by the denominator to that degree leaves a polynomial of degree at most \(d_i\) in the ratio. This gives a monomial equivalence. Theorem 13.1 of~\cite{gj} gives uniform product expansion for every subtuple, including the coordinate duals.

Once parallel-face mixing holds, Theorem 8.2 of Ref.~\cite{gj} gives a linear lower bound on the block weight of nonzero locally minimal two-cocycles. A smaller closed cochain reduces to zero by strictly weight-decreasing star corrections of bounded cost. For the transpose, Theorem 9.1 of Ref.~\cite{gj} makes a sufficiently small two-cycle a boundary \(\partial_3 v\). Its repair bound in degree three bounds the distance of \(v\) to \(\ker\partial_3\) by a constant times the weight of this cycle. Subtracting that kernel element gives the required linear-cost primitive.

To verify mixing, fix one walk direction \(j\), a set of transverse active directions and the endpoint types of the other transverse directions. In the universal product these data specify a tuple of transverse edges and vertices, together with the frozen flags used for the slice. Over the local field, \(\mathrm{SL}_2\) acts transitively on vertices of either fixed type and on edges oriented from type zero to type one. Thus the local norm-one groups can carry any transverse tuple of the specified types to any other such tuple. To pass from these local elements to a single element of the lattice, we use strong approximation.

Consider the restricted product of the local norm-one groups away from \(j\). Each transverse transporter is a coset of a compact open stabilizer. At a frozen place the stabilizer of the based flag is an open subgroup containing the identity, and the same flag occurs on source and target. At the congruence place \(p_0\), which is distinct from all these places and from the ramified ones, impose principal reduction. At zero take the kernel of the specified finite action, at infinity the kernel of the fixed leading character in the norm-one compact group, and elsewhere the integral subgroups. This product is open and nonempty.

Over \(\F_Q(z)\), the group \(\mathrm{SL}_1(\mathscr A)\) is a simply connected, absolutely almost simple inner form of \(\mathrm{SL}_2\). Its omitted factor \(\mathrm{SL}_2(F_j)\) is split and noncompact. Strong approximation~\cite{prasad} therefore gives density of the rational points in the restricted product outside \(j\). We apply this theorem before projectivizing, taking the inverse image of each projective level in the norm-one group. The open set just constructed contains a rational element, integral at the other finite places. It belongs to the typed slice lattice, since it has norm one and satisfies all its defining congruences. Hence all the transverse tuples of those types are in one orbit.

In the notation of~\cite[Definition 4.5]{gj} let \(I\) be the transverse active set, \(c\) the other transverse vertex types, and \(\xi\) a fixed transverse tuple. For the group \(\Gamma\) at this level the graph on \(C_{I,j,c}\) is
\[
  \operatorname{Stab}_{\Gamma}(\xi)\backslash T_j .
\]
Indeed a vertex \(v\) represents the face \((\xi,v)\). The orbit assertion gives surjectivity, and any element relating two such representatives fixes \(\xi\). Applying the same argument to a \(j\)-edge identifies all incidences, so this identification preserves normalized adjacency. The graph is connected, \((q_j+1)\)-regular and bipartite, with parts given by the \(j\)-endpoint type. The same strong approximation argument gives full principal reduction before imposing the new level. For surjectivity at a level place replace its kernel by the coset of any desired local lift and repeat. Over a local ring a unimodular first column has a unit entry, so elimination lifts determinant-one matrices from each finite quotient. For a projective level take their images as in Appendix~\ref{sec:jets}.

\subsection{The spectral estimate in one direction}
We give details because Theorem 6.12 of~\cite{rsv} is stated in characteristic different from two. We use the positive-characteristic transfer~\cite[Theorem 3.2]{br} directly. Let \(F=\F_Q(z)\), \(\mathscr A\) be the quaternion algebra above, \(\mathbf H=\mathscr A^\times/\mathbb G_m\), and \(K^j\) the following product of subgroups in \(\mathbf H(\mathbb A_F^j)\), with the split walking place \(j\) omitted.
\begin{enumerate}
\item At the other walking places use the stabilizers of the specified vertices or ordered edges. At a frozen flag include the fixed based-line condition of Appendix~\ref{app:balance}, imposed in the residue projective group by identifying it with \(\mathrm{SL}_2(k_i)\). This identification is over the finite field only.
\item At zero and infinity require even valuation of the reduced norm. Impose the cotangent condition at zero and the fixed leading-character kernel at infinity. In the even subgroup, scaling to valuation zero leaves a residue in \(\mathbb K^\times/\F_Q^\times\), identified with the norm-one constants by \(a\mapsto a/\sqrt{a^{Q+1}}\). Thus the character kernel is open.
\item At the auxiliary place take the kernel of projective reduction modulo the chosen prime or prime power. Elsewhere take projective integral subgroups.
\end{enumerate}
All these groups are open compact. Write \(\Lambda=\mathbf H(F)\cap(\mathbf H(F_j)K^j)\), viewed at \(j\). If \(x\in\Lambda\), the reduced norm of a rational lift has even valuation away from \(j\) because each split condition fixes a vertex and the ramified conditions prescribe that parity. The degree formula and odd \(D_j\) force even valuation also at \(j\).

On the projective line the half-divisor has degree zero and is principal. The remaining constant is a square in \(\F_Q\), so \(x\) has a unique rational norm-one lift. This lift belongs to the original lattice with the imposed flags. In fact it is integral in the maximal orders outside the walking and ramified places, and satisfies the stated unit conditions. Conversely the transverse stabilizer in the slice lattice satisfies every factor of \(K^j\). This proves the equality of the two groups defining the graph. At depth \(e>1\) its level condition on the norm-one lift is scalar reduction, with all square-one scalars allowed. No openness of the local image of the norm-one group in the adjoint group is assumed.

Let \(K_j\) be the standard vertex stabilizer. The map induced by \(g\mapsto(g,1)\) embeds
\[
 \Lambda\backslash\mathbf H(F_j)/K_j\ \longrightarrow\
 \mathbf H(F)\backslash\mathbf H(\mathbb A_F)/(K_jK^j).
\]
Indeed an identifying rational element has outside component in \(K^j\). The image is invariant under the spherical Hecke operator at \(j\), which sums over the \(q_j+1\) neighbors with multiplicities. Functions on this component extend by zero, so its adjacency eigenvalues occur in the adelic spectrum.

The group is anisotropic modulo center. On lifting to the multiplicative group of the division algebra, the spectrum has trivial central character, and we apply the inverse of the bijection in~\cite[Theorem 3.2]{br} from compatible discrete representations of \(\mathrm{GL}_2\) to the discrete spectrum of the division algebra. At every split place, in particular \(j\), the local representations agree. The central character is trivial, hence of finite order, so the central normalization in that correspondence and the cuspidal bound below apply.

For \(\mathrm{GL}_2\) the noncuspidal discrete representations are determinant characters. Their unramified local factors with trivial central character give normalized eigenvalues \(1\) or \(-1\). For the cuspidal spectrum, the function-field Ramanujan theorem~\cite[Theorem VI.10(i), pp.~158--159]{laff} puts both normalized Satake parameters on the unit circle. Hence the absolute normalized eigenvalue is at most \(2\sqrt{q_j}/(q_j+1)\). On a connected regular bipartite graph each endpoint eigenvalue is simple. Removing constants and the bipartition sign therefore gives exactly the estimate required in~\cite[Definition 4.5]{gj} for every transverse type.

\subsection{Choosing the local degrees}

The order in which we choose the local parameters matters. We must allow Theorem~\ref{th:sliced} to take \(s\) large \emph{after} fixing the prime degrees. First choose \(P,H,m_0,r_0\) as in the preceding sections. Take the \(2r_0\) consecutive odd degrees with offsets \(0,2,\ldots,4r_0-2\) from \(D_{\min}\). The aspect ratio \(\tau\) is at most \(2s^{8r_0-4}\), independently of \(D_{\min}\). For the grades of Lemma~\ref{lem:h-faces}, the smaller primal or dual endpoint fraction is at least \(c_1/s\) for sufficiently large \(s\). At fixed dimension, the inverse product expansion and the mixing loss in Ref.~\cite{gj} are polynomial in \(s\), with exponents independent of \(D_{\min}\).

Choose \(D_{\min}\) larger than the mixing exponent. Then for sufficiently large \(s\) the Ramanujan estimate \(\lambda\le2s^{-D_{\min}}\) gives the bound \(\lambda L<1/2\) in Theorems~8.2 and~9.1 of Ref.~\cite{gj}. Also take \(s\) large enough for the integral moment reserve, the dimension estimate and the finite determinant seed at the chosen degrees. Enlarge \(E\) as required by the Fourier bounds, taking an odd multiple of the coefficient extension over the quadratic constant field when needed for \(\iota\).

Only now do we increase the exponent \(e\). A nonidentity element of the projective group cannot be scalar modulo every power of \(p\). The fixed fundamental neighborhood contains only finitely many possible identifications of bounded displacement. Each is excluded at sufficiently large depth, so the required local cubical balls embed.

Finally filter \(\mathcal M_h\) by its finitely many moment grades. In the first remaining grade a closed word is closed in the graded sheaf. Fill it there, lift the primitive, and subtract the full differential. Its grade clears with support growth by at most a fixed factor because the incidence maps have bounded column weight. Iterate over the fixed filtration, taking the starting threshold smaller by the product of these factors. For a dual cycle use the reverse filtration and the graded dual fillings. This proves both claims for every binary word.
\end{proof}

\section{Weight reduction and the rotation circuit}\label{app:low}
\begin{proof}[Proof of Theorem~\ref{th:low-finite}]
We construct a linear map on computational words, and at each step verify that it induces an isomorphism on the logical quotient. A diagonal operator preserving a CSS code has constant phase on each legal coset. It therefore suffices to compute a representative of the image coset on the designated sites, apply the rotations and reverse the computation.

\paragraph{Splitting the \(X\) checks.}
Replace each site \(i\) by \(q_X\) bits \(u_{ia}\). Assign its incidences with \(X\) rows to distinct copies. Include an \(X\) check on each consecutive pair of copies of a site. For an old row of weight \(r\ge2\), make a private rooted binary tree with \(r\) leaves and height at most \(\lceil\log_2 r\rceil\), by splitting the leaves as evenly as possible. Identify the leaves with the \emph{incidences} of that row. Give each tree edge \(e\) a new bit \(t_e\). At each vertex put an \(X\) check on its incident tree edges, including also the assigned copy at a leaf. For \(r=1\) use just the assigned copy. All rows have weight at most three. A copy meets at most two path checks and one leaf check, and a tree edge meets two vertex checks.

For an assigned copy, let \(p_{ia}\) be the sum of the \(t_e\)'s on its root-to-leaf path. Set \(p_{ia}=0\) for unassigned copies. The projection is
\[
       A(u,t)_i=\bigoplus_{a=1}^{q_X}(u_{ia}+p_{ia}).
\]
Use \(H_Z A\) as the \(Z\)-check matrix. A nonroot vertex flip leaves \(A\) unchanged, since every path through that vertex uses two flipped bits, counting the leaf copy as one bit. A root flip projects to the original \(X\) row. The consecutive pairs also project to zero. These rows generate \(A^{-1}B\). Indeed, after subtracting root flips to make the image zero, eliminate all tree-edge bits from the leaves upwards by nonroot flips. The remaining copies have even parity at each site and are generated by consecutive pairs. Choosing just the first copy gives a section of \(A\). This proves the quotient claim, including when the old rows have relations.

Write \(n_1,d_{X,1},d_{Z,1}\) for the new parameters. The number of tree edges is at most twice the number of incidences, so \(n_1\le3nq_X\). A column of \(A\) has weight at most \(w_X\), and a row has weight at most \(q_X(1+\ell)\). Thus \(H_Z A\) has row and column bounds \(R,Q\). A nontrivial computational word projects to a nontrivial word, giving \(d_{X,1}\ge d_X/w_X\). A dual word annihilating \(A^{-1}B\) vanishes on \(\ker A\) and hence has the form \(A^{\mathsf T}z\), with \(z\in B^\perp\). It is trivial exactly when \(z\in V^\perp\). Its restriction to the first copies is \(z\), proving \(d_{Z,1}\ge d_Z\).

To compute \(A\) reversibly, propagate the path sums down the trees. Starting at depth two, add the bit on each parent edge to those on its two child edges in two successive layers. The leaf edges now hold the path sums. Add them into their distinct copies in one layer, omitted when \(\ell=0\). This takes at most \(2\ell\) layers. A binary reduction within each set of copies puts their parity on its first wire in \(\lceil\log_2 q_X\rceil\) more layers. Retain all other wires. This is the circuit \(P\) on one slice. Its inverse will undo the whole computation after the rotations.

\paragraph{Separating the \(Z\) rows.}
Write \(G=H_{X,1}^{\mathsf T}\) for the matrix with the new \(X\) generators as columns, and \(J=H_Z A\). Color the rows of \(J\) so that intersecting supports have different colors. Each row meets at most \(R(Q-1)\) others, so greedy coloring uses at most \(L\) colors. Use \(L\) slices \(u_j\) of length \(n_1\) and, between consecutive slices, a vector \(y_j\) with one bit per column of \(G\). Impose the \(Z\) checks
\[
 u_j+u_{j+1}+G y_j=0\quad(1\le j<L),\qquad
 z u_{c(z)}=0\quad(z\text{ a row of }J),
\]
where \(c(z)\) is its color. The first checks have weight at most five. Call the second checks the assigned rows. They have pairwise disjoint supports over all slices. Because \(JG=0\), every slice belongs to \(\ker J\).

For each slice \(j\) and column \(b\) of \(G\), flip \(b\) on that slice and the corresponding bit of each adjacent \(y\) vector. These \(X\) rows preserve the equations and have weight at most five. Projection to the first slice induces the desired isomorphism. To see this, use the flips on slices \(L,L-1,\ldots,2\) to clear the intervening \(y\)'s in order. All slices then agree, and the sum of the flips for a fixed column over all slices changes their common value by that column. This also proves that every slice of a nontrivial word is nontrivial. Thus
\[
            d_{X,2}\ge Ld_{X,1},\qquad d_{Z,2}\ge d_{Z,1}.
\]
For the dual inequality, restrict a dual logical functional to the section \(u_j=u,\ y_j=0\). It stays nontrivial and sums its slice coefficients without increasing weight. There are at most \(3n_1\) columns of \(G\), so the length is at most \(4Ln_1\). We apply \(P\) only to the first slice. One can replace \(L\) throughout by the actual number of colors, using at least one slice.

\paragraph{Replacing each assigned row by vertex checks.}
We give the details of this step to bound both row and column weights by absolute constants. For an assigned row on \(t\le R\) sites make one marked vertex for each site. A slice \(X\) row meets the marked set evenly and on at most three sites, hence on zero or two. For each pair put a distinct edge between its vertices, labeled by that \(X\) row. The resulting multigraph has degree at most three, since the slice bits have \(X\) participation at most three. Keep parallel edges. An \(X\) row can make a pair for at most one assigned row, by disjointness and the bound of three on its slice support.

We need a connected complex with these vertices and pair edges, in which every binary cycle is a sum of short face boundaries. For each connected component \(D\) of the multigraph, choose a spanning tree. Let \(b\) count the edges outside that tree. Take copies of \(D\) at heights \(0,\ldots,b\), the original being the bottom copy. Join corresponding vertices of consecutive copies and include a square over each edge in each interval. At each positive height fill one of the \(b\) fundamental cycles, using each exactly once. The cycles are simple, allowing a digon for parallel edges.

A digon or triangle uses one face. For a cycle of length \(2a\ge4\), arrange the vertices along the two sides of a ladder with \(a\) vertices on each side, so that the two end rungs are cycle edges. Insert the interior rungs and fill the squares. For length \(2a+1\ge5\), first cut off a triangle and use its new base as an end rung of the even polygon. Each vertex meets at most one new chord. Finally connect the components at height zero by attaching one chosen vertex of each to a distinct vertex of a new path in component order. These connecting edges and the path are bridges. Omit the path for a single component.

The boundaries of the faces span the cycle space. Indeed the sum of the faces filling a polygon is its peripheral cycle. In an arbitrary cycle, first remove new chords by adding polygon faces, starting at an end of each ladder. Project horizontal edges down by the squares. After this, no vertical edge can survive the cycle condition, starting at the highest vertices. The remaining bottom cycles are sums of fundamental cycles, each homologous by the squares to its filled copy. The bridges contribute no cycles. For a component on \(v\) vertices we have \(b\le v\), by the degree bound (and \(b=0\) for a single isolated vertex). There are at most \(3v(b+1)/2\) horizontal edges, \(vb\) vertical edges and \(vb/2\) chords. Summing over components and counting at most \(2t\) connecting edges gives at most \(7t^2\) edges.

Put a qubit on each edge of this complex. Let \(\partial\) denote its vertex-edge incidence matrix and let \(J_0 u\) put the marked bits of the slice word at their vertices and zero elsewhere. Replace the assigned row by the vertex equations
\[
                         \partial e=J_0u ,
\]
where \(e\) lists the new edge bits. Retain the equations between slices. Extend each slice \(X\) row by its pair edge, if present, and add the \(X\) boundary of every face. They obey the vertex equations. Summing those equations recovers the assigned row. Conversely, any even marked word has a solution on the edges by connectedness. Any two solutions differ by face boundaries. Hence forgetting the edges induces an isomorphism on logical quotients. In particular, a word projecting to a boundary can be cleared first with the extended rows and then with the faces, regardless of dependencies among the generators.

Projection gives \(d'_X\ge d_{X,2}\). For the dual bound, a dual logical must vanish on the face boundaries. Its edge coefficients on each complex are therefore the coboundary of a vertex potential. Adding the vertex checks with this potential removes these coefficients at the cost of changing at most \(t\) marked bits. Use zero potential whenever the edge coefficients vanish. The remaining functional is nontrivial on the preceding quotient and has weight at most \(R\) times its original weight. This proves \(d'_Z\ge d_{Z,2}/R\). The total number of marked sites is at most \(Ln_1\), so the complexes add at most \(7RLn_1\) qubits. Thus \(n'\le (4+7R)Ln_1\le33nq_XLR\).

\paragraph{Counting checks and incidences.}
At a bottom vertex there are at most three original edges, one vertical edge, one bridge to the path and one marked bit. At a higher vertex there are at most three horizontal edges, two vertical edges and one chord. Path vertices have degree at most three. Thus the \(Z\) checks have weight at most six. The slice \(X\) rows have weight at most \(3+2+1=6\), and the faces have length at most four. For completeness the incidence counts are
\begin{center}
\begin{tabular}{@{}lcc@{}}
\toprule
Qubit & \(X\) checks & \(Z\) checks\\
\midrule
Slice bit & \(\le3\) & \(\le2+1\)\\
Bit between slices & \(\le2\) & \(\le3\)\\
Horizontal edge & \(\le3\) & \(2\)\\
Vertical edge & \(\le3\) & \(2\)\\
Chord or connecting edge & \(\le2\) & \(2\)\\
\bottomrule
\end{tabular}
\end{center}
A horizontal edge belongs to at most two cylinder squares. At positive height it belongs to at most one polygon face, and at height zero it can extend one slice row. A vertical edge meets at most three squares. These counts prove the uniform participation bound.

\paragraph{The logical phase.}
The composite projection first forgets the edges, then takes the first slice and applies \(A\). In particular the designated outputs of \(P\) carry exactly \(A u_1\) on every legal computational word, even though the other wires can be correlated with those outputs. If the original phase is \(f(x)\in U(1)\), the new circuit multiplies the word by \(f(Au_1)\) and restores all wires. This phase is constant on each new coset and equals the old phase on its image. The induced map on normalized coset states is therefore the claimed logical identification. No ancilla initialization or measurement is required during the gate.
\end{proof}

\clearpage
\section{Constant soundness of the transversal codes}\label{app:soundness}

The distance proof in Appendix~\ref{s:metric} controls closed words in
degree two. Local testability requires a different estimate. Given a
syndrome, we must produce an error with the same syndrome and weight
at most a constant times the number of violated checks. We prove this
for the checks used in the transversal construction, including those
on the parity and subset registers.

\begin{corollary}[Quantum local testability]\label{cor:h-sound}
Fix \(h\ge3\). Let \(\mathcal Q\) be the \(N\)-qubit CSS code of
Theorem~\ref{th:all-linear}, with the check lists constructed in
Theorems~\ref{th:h-weak} and~\ref{th:finite-h}. There exists \(c_h>0\),
independent of \(N\), such that for all \(x,z\in\F_2^N\),
\begin{equation}\label{eq:sound-syndromes}
 \begin{aligned}
 |H_Zx|&\ge c_h\,\operatorname{dist}(x,\ker H_Z),\\
 |H_Xz|&\ge c_h\,\operatorname{dist}(z,\ker H_X).
 \end{aligned}
\end{equation}
For the list \(S_1,\ldots,S_r\) of these stabilizer generators, the
average check Hamiltonian satisfies
\begin{equation}\label{eq:sound-operator}
 \mathcal H_{\rm check}=\frac1r\sum_{j=1}^r\frac{I-S_j}{2}
 \ \succeq\ \frac{\sigma_h}{N}\,\mathcal D_{\mathcal Q},
 \qquad \sigma_h>0 ,
\end{equation}
where \(\mathcal D_{\mathcal Q}\) is the quantum Hamming-distance
operator and \(\sigma_h\) is independent of \(N\).
In particular, the \(h=3\) family of Theorem~\ref{th:linear-address}
has constant soundness.
\end{corollary}

\begin{proof}
For any binary matrix \(H\),
\(\operatorname{dist}(x,\ker H)=\min_{Hy=Hx}|y|\).
We first bound this minimum on the degree-two memory, then follow the
changes to its checks. Throughout the proof the local parameters are
fixed and only the cover depth grows.

\paragraph{Syndromes on the graded pieces.}
Our convention is \(H_Z=\delta^2\) and
\(H_X=(\delta^1)^{\mathsf T}=\partial_2\).
Thus \(H_Zx\) is a degree-three cocycle and \(H_Xz\) is a degree-one
cycle. Let \(n_0\) denote the number of binary field qubits before
adding the parity registers. The geometry, product expansion and mixing
estimates in Appendix~\ref{s:metric} apply to each ordinary grade of
\(\mathcal M_h\) and its coordinate dual.

On a grade, the degree-three distance estimate of
Ref.~\cite[Theorem~8.2]{gj} gives a degree-two primitive for every
sufficiently small degree-three cocycle. Applying the degree-two repair
inequality of the same theorem to any such primitive gives one of
weight at most a constant times the syndrome weight. For the transpose,
use the degree-one homology distance and degree-two chain repair
inequality of Ref.~\cite[Theorem~9.1]{gj}. Both ranges apply since
\(d=2h\ge6\). The distinction matters in the induction below. Each residual
projects to a closed word, and the distance bound ensures that a small
such word is exact, so that the repair inequality applies.

The number of face blocks in each relevant degree is proportional to
\(n_0\), and the binary dimensions of the blocks are bounded at fixed
\(h\). Converting block weights to binary weights and taking common
bounds over the finitely many grades gives constants
\(\epsilon>0\) and \(A\ge1\). In either complex, every closed syndrome
of weight at most \(\epsilon n_0\) on a grade has a degree-two preimage
of weight at most \(A\) times its weight.

\paragraph{Lifting through the filtration.}
Use the filtration of \(\mathcal M_h\) for cochains and its reversed
dual filtration for chains. In either case write \(D\) for the
differential out of degree two. Starting with a syndrome \(s_0\),
project the current closed residual \(s_i\) to the next quotient.
Fill the projection there and lift its primitive by a linear section
on each face block. The projection and section have bounded binary
weight expansion. Hence for uniform constants \(A'\) and \(B\ge1\)
the lifted word \(u_i\) and the next residual satisfy
\[
 |u_i|\le A'|s_i|,\qquad s_{i+1}=s_i-Du_i,\qquad
 |s_{i+1}|\le B|s_i|.
\]
The last bound uses the bounded column weight of \(D\).
The residual is closed and its projection vanishes, so it belongs to
the next filtration piece. With \(t\) grades and projection weight
expansion at most \(b\ge1\), the threshold
\(\epsilon'=\epsilon/(bB^t)\) suffices for every step. If
\(|s_0|\le\epsilon'n_0\), then \(s_t=0\) and
\(\sum_{i=0}^{t-1}u_i\) has syndrome \(s_0\) and weight at most
\(A'\sum_{i=0}^{t-1}B^i|s_0|\). For larger attainable syndromes any
preimage has weight at most \(n_0<|s_0|/\epsilon'\). This proves both
bounds in Eq.~\eqref{eq:sound-syndromes} for the field qubits.

\paragraph{Parity registers and auxiliary memories.}
For a binary matrix \(A_{\rm p}\), append \(y=A_{\rm p}x\) to a CSS
word \(x\). The check lists of the resulting graph code are
\[
 H'_Z=\begin{pmatrix}H_Z&0\\ A_{\rm p}&I\end{pmatrix},
 \qquad H'_X=\begin{pmatrix}H_X&H_X A_{\rm p}^{\mathsf T}\end{pmatrix}.
\]
Let \(q\) be the maximum column weight of \(A_{\rm p}\). Correcting \(u\)
to a nearest word in \(\ker H_Z\) and updating the readouts gives
\[
 \operatorname{dist}((u,v),\ker H'_Z)
 \le (1+q)\operatorname{dist}(u,\ker H_Z)+|v+A_{\rm p}u|.
\]
For the other syndrome, \(H'_X(z,w)=H_X(z+A_{\rm p}^{\mathsf T}w)\),
so a repair on the original coordinates suffices.
Hence a common soundness constant \(0<c\le1\) for the original checks
gives a constant of at least \(c/(1+q)\) for the new checks. The local readouts in Sec.~\ref{sec:h-orbit} have
\(q=O_h(1)\) by bounded incidence. For the nonsingleton subsets in
Theorem~\ref{th:finite-h} we have \(q=2^{h-1}-1\).
Direct sums preserve the minimum soundness constant because both
syndrome weights and distances to the kernels add. This covers the
independent auxiliary memories and proves Eq.~\eqref{eq:sound-syndromes}
on the entire block.

\paragraph{Arbitrary quantum states.}
As in Ref.~\cite[Proposition~10.3]{gj}, decompose the Hilbert space into
simultaneous syndrome spaces. On the space labeled by \((s_Z,s_X)\),
the eigenvalue of \(\mathcal D_{\mathcal Q}\) is
\[
 w(s_Z,s_X)=\min_{H_Zx=s_Z,\,H_Xz=s_X}
                |\supp x\cup\supp z|.
\]
Indeed, any Pauli with this syndrome maps the code onto that space.
The span of errors of weight at most \(j\) acting on the code is therefore
the sum of the spaces with \(w\le j\). Repairing the two syndromes
separately gives \(c_hw\le |s_Z|+|s_X|\). The energy on the same space is
\((|s_Z|+|s_X|)/r\). Since bounded participation gives \(r\le b_h^{\rm chk} N\)
for the listed nonzero checks, Eq.~\eqref{eq:sound-operator} follows
with \(\sigma_h=c_h/b_h^{\rm chk}\).
\end{proof}

This conclusion concerns the transversal check lists before the
weight reduction of Theorem~\ref{th:low-main}. The soundness constants
may depend on \(h\).

\clearpage
\phantomsection
\end{document}